\pdfoutput=1
\documentclass[11pt]{article}
\usepackage[margin=1in]{geometry}
\usepackage[T1]{fontenc}
\usepackage{lmodern}
\usepackage{amsmath,amssymb,amsthm}
\usepackage{enumitem}
\usepackage{microtype}
\usepackage{xcolor}
\usepackage{booktabs}
\usepackage{array}
\usepackage{upquote}
\usepackage{listings}
\usepackage{tikz}
\usetikzlibrary{arrows.meta,decorations.pathreplacing,patterns,calc,positioning}
\usepackage[font=small]{caption}
\usepackage[numbers,sort&compress]{natbib}
\usepackage[colorlinks=true,linkcolor=blue!50!black,citecolor=blue!50!black,urlcolor=blue!50!black]{hyperref}
\usepackage[capitalize,nameinlink,nosort]{cleveref}

\setlist{itemsep=2pt,topsep=3pt}
\makeatletter
\renewcommand\paragraph{\@startsection{paragraph}{4}{\z@}%
  {1.8ex \@plus0.5ex \@minus.2ex}%
  {-1em}%
  {\normalfont\normalsize\bfseries}}
\makeatother

\definecolor{accent}{RGB}{32,74,135}
\definecolor{accentbg}{RGB}{242,246,252}
\definecolor{alertred}{RGB}{164,32,32}
\definecolor{mutedgray}{RGB}{95,102,110}

\newcommand{\problembox}[2]{%
  \begin{center}
  \setlength{\fboxsep}{8pt}%
  \setlength{\fboxrule}{0.7pt}%
  \fcolorbox{accent!55}{accentbg}{%
    \begin{minipage}{0.93\linewidth}
      \textbf{\color{accent}#1}\par\smallskip
      #2
    \end{minipage}}%
  \end{center}}

\newtheorem{theorem}{Theorem}[section]
\newtheorem{lemma}[theorem]{Lemma}
\newtheorem{proposition}[theorem]{Proposition}
\newtheorem{corollary}[theorem]{Corollary}
\newtheorem{claim}[theorem]{Claim}
\newtheorem{fact}[theorem]{Fact}
\newtheorem{observation}[theorem]{Observation}
\theoremstyle{definition}
\newtheorem{definition}[theorem]{Definition}
\theoremstyle{remark}

\crefname{claim}{Claim}{Claims}
\crefname{fact}{Fact}{Facts}
\crefname{observation}{Observation}{Observations}
\crefname{appendix}{Appendix}{Appendices}
\Crefname{appendix}{Appendix}{Appendices}

\newcommand{\N}{\mathbb{N}}
\newcommand{\proc}[1]{\textnormal{\textsc{#1}}}   
\newcommand{\op}[1]{\textit{#1}}               
\newcommand{\obj}[1]{\mathsf{#1}}              
\newcommand{\var}[1]{\mathit{#1}}              
\newcommand{\defn}[1]{\textbf{\emph{#1}}}      
\newcommand{\Enq}{\proc{Enqueue}}
\newcommand{\Deq}{\proc{Dequeue}}
\newcommand{\Publish}{\proc{Publish}}
\newcommand{\OpenCut}{\proc{OpenCut}}
\newcommand{\Closed}{\proc{Closed}}
\newcommand{\DecHead}{\op{DecHead}}
\newcommand{\FAI}{\op{FAI}}
\newcommand{\EMPTY}{\textup{\textsf{EMPTY}}}
\newcommand{\OK}{\textup{\textsf{OK}}}
\newcommand{\REAL}{\textup{\textsf{real}}}
\newcommand{\DUMMY}{\textup{\textsf{dummy}}}

\newcommand{\items}{\mathrm{items}}
\newcommand{\inv}{\mathrm{inv}}
\newcommand{\ret}{\mathrm{ret}}
\newcommand{\val}{\mathrm{val}}
\newcommand{\rt}{\prec_{\mathrm{rt}}}
\newcommand{\Kst}{\mathcal{K}}                  
\newcommand{\cU}{c_U}                           
\newcommand{\cS}{c_S}                           
\newcommand{\li}[1]{\textup{\textsf{#1}}}       
\newcommand{\lbl}[1]{\makebox[2.2em][l]{\textsf{\footnotesize #1}}}
\newcommand{\cmt}[1]{\qquad{\itshape\footnotesize\color{mutedgray}\textup{//} #1}}

\lstdefinestyle{ovcode}{%
  basicstyle=\footnotesize\ttfamily,
  keywordstyle=\bfseries,
  commentstyle=\itshape\color{mutedgray},
  morekeywords={if,else,then,while,for,each,in,loop,return},
  morecomment=[l]{//},
  tabsize=2,
  columns=flexible,
  keepspaces=true,
  escapeinside={@}{@},
  frame=single,
  framerule=0.45pt,
  rulecolor=\color{black!65},
  framesep=4pt,
  numbers=left,
  numberstyle=\scriptsize\color{black!55},
  numbersep=6pt,
  numberblanklines=false,
  xleftmargin=2.4ex,
  xrightmargin=0.4ex,
  aboveskip=0pt,
  belowskip=0pt,
  showstringspaces=false
}
\makeatletter
\lst@AddToHook{OnEmptyLine}{%
  \lst@ifnumberblanklines\else\advance\c@lstnumber-\@ne\relax\fi
  \vspace{-0.35\baselineskip}}
\makeatother

\newcounter{algo}
\crefname{algo}{Algorithm}{Algorithms}
\Crefname{algo}{Algorithm}{Algorithms}
\newenvironment{code}[3][!tb]{%
  \begin{figure}[#1]\centering
  \begin{minipage}{0.97\linewidth}\hrule\smallskip
  \noindent\refstepcounter{algo}\label{#2}\textbf{Algorithm~\thealgo.} #3\smallskip\hrule\smallskip\small}{%
  \smallskip\hrule\end{minipage}\end{figure}}

\title{\vspace{-2.2em}The FIFO Queue Is in Common2}
\author{%
  Laxman Dhulipala\thanks{Google Research, and University of Maryland, College Park. \texttt{laxmand@google.com}}\qquad
  Mat\v{e}j Kripner\thanks{Google Research, and Charles University, Faculty of Mathematics and Physics. \texttt{kripner@google.com}}\qquad
  Goran \v{Z}u\v{z}i\'c\thanks{Google Research. \texttt{goranzuzic@google.com}}}
\date{\vspace{-0.6em}%
  \parbox{0.95\textwidth}{\centering\footnotesize\itshape
    The mathematical argument in this paper was discovered by an internal harness on top of Gemini, an AI developed by Google.
    The listed authors verified the proof and take responsibility for its content.}\vspace{-0.8em}}

\begin{document}
\maketitle

\begin{abstract}
We show that the FIFO queue is in Common2, answering a question open since Afek, Weisberger and Weisman defined the class in 1993.
For every $n\ge 2$, we construct a deterministic, wait-free, linearizable $n$-process FIFO queue from registers and test-and-set bits in which every operation takes $O(n)$ steps.
This step complexity is optimal, since \Deq{} requires at least $n-1$ steps from any historyless base objects.
Rather than agreeing on an order for their items, enqueuers publish nested prefixes of a counter vector, and dequeuers match numbered tickets to items from these prefixes using test-and-set bits.
We also show that the queue remains in Common2 under unbounded concurrency, and that deferring the order of concurrent enqueues is unavoidable for queues built from registers, test-and-set bits, swap objects and fetch-and-increment objects.
\end{abstract}

\section{Introduction}\label{sec:intro}

Herlihy's consensus hierarchy~\cite{Herlihy1991} classifies shared-memory object types by their \emph{consensus number}, the largest number of processes that can solve wait-free consensus using registers and objects of that type.
Read/write registers have consensus number~$1$, whereas test-and-set, fetch-and-add, swap, stacks, and FIFO queues all have consensus number~$2$.
Together with registers, each of these level-$2$ primitives is universal for two processes, yet none can solve three-process consensus.
For three or more processes, however, having consensus number~$2$ does not guarantee that one primitive can implement another.

To classify which objects can be built from arbitrary level-$2$ primitives, Afek, Weisberger and Weisman~\cite{AWW1993} defined \emph{Common2} as the class of types that, for every $n\ge 2$ and every deterministic type $\mathcal{T}$ of consensus number~$2$, admit a wait-free linearizable $n$-process implementation from registers and~$\mathcal{T}$ (equivalently, from registers and test-and-set bits).
Every type in Common2 has consensus number at most~$2$, and test-and-set, fetch-and-add, swap, and stacks were all shown to belong to Common2~\cite{AWW1993,AGM2007}.
The FIFO queue, however, resisted every attempt for over three decades.
Wait-free Common2 constructions of FIFO queues stalled at two enqueuers or two dequeuers~\cite{Li2001,David2004,Eisenstat2009}, and Afek, Ellen and Gafni~\cite{AEG2016} proved that some deterministic consensus-number-$2$ types do not belong to Common2, leaving the FIFO queue widely conjectured to lie outside the class.

\problembox{Open problem (since 1993).}{%
Does the FIFO queue belong to Common2?
Attiya, Casta\~neda and Hendler~\cite{ACH2015} write: ``The question whether queues belong to Common2 has been open for many years and has received a considerable amount of attention [\dots]. It essentially asks if there is an $n$-process linearizable wait-free implementation of a queue from Test\&Set, for every $n\ge 3$.''}

In this paper, we answer this question affirmatively and determine the exact step complexity of the FIFO queue from registers and test-and-set bits.
All implementations considered in this paper are deterministic and linearizable~\cite{HW1990}, and all implementations we construct are wait-free.
A \emph{queue} is an initially empty, unbounded FIFO queue over $\{0,1\}^*$ where every process may call \Enq{} and \Deq{}.
The \emph{step complexity} of an implementation is the worst-case number of base-object steps per operation, and the step complexity of a type is the minimum over all implementations.

\begin{theorem}[Optimal queue from test-and-set]\label{thm:main}
The step complexity of an $n$-process FIFO queue from registers and test-and-set bits is $\Theta(n)$.
\end{theorem}

In our construction, enqueuers never agree on an order for their items, and in fact \Enq{} accesses registers alone.
Earlier arbitrary-valued Common2 queues~\cite{Li2001,David2004,Eisenstat2009} required either the enqueuers or the dequeuers to agree on a total order, capping one side at two processes or fewer, and relied on richer level-$2$ base objects such as fetch-and-add and swap.
By contrast, our \Deq{} uses only test-and-set bits that are never reset or read.
Avoiding fetch-and-add, swap, and resettable test-and-set as base objects lets us replace each bit directly in \cref{cor:common2} below, yielding our step bounds for arbitrary consensus-number-$2$ types without an extra simulation layer.

Our matching $n-1$ step lower bound (\cref{prop:optimal}) applies to \Deq{} from any historyless base objects, including registers, test-and-set bits and swap objects, assuming only solo termination.

While \cref{thm:main} uses test-and-set bits, membership in Common2 requires an implementation from registers and \emph{any} deterministic type of consensus number at least~$2$.
Any such type implements two-process consensus in a constant number of steps (depending only on the type), and combining these protocols in a balanced binary tournament~\cite{AGTV1992,AWW1993} implements each $n$-process test-and-set bit in $O(\log n)$ steps.
Replacing every test-and-set bit in \cref{thm:main} by this tournament multiplies the $O(n)$ step bound by $O(\log n)$ and places the FIFO queue in Common2.

\begin{corollary}\label{cor:common2}
The FIFO queue is in Common2.
Its step complexity from registers and objects of any deterministic type of consensus number at least two is $O(n\log n)$ (for caller-dependent types, under the per-execution port-ownership convention of \cref{app:tournament}; caller-oblivious types need no ports).
\end{corollary}

For standard level-$2$ primitives such as fetch-and-add, swap, and stacks, each object simulates a test-and-set bit in a single step without a tournament.
From registers and any of these types, our queue therefore retains $O(n)$ step complexity, which is optimal for swap objects.

\paragraph{Key idea.}
We now outline the main ideas behind our $O(n)$-step FIFO queue from registers and test-and-set bits.
Each process owns an append-only column array for its enqueued items, and a shared atomic snapshot object records the current length of every column.
To enqueue an item, a process appends it to its column, increments its snapshot entry by~$1$, and scans the snapshot to obtain a vector of column heights (a \emph{histogram}) with sum~$k$.
It then records this histogram in a shared register indexed by key~$k$ and updates a shared max register to at least~$k$.
Because items are written before their column counts are incremented by~$1$, these register-only scans form a nested chain of histograms defining hole-free item prefixes $I_1\subset I_2\subset\cdots$ with $|I_k|=k$.
Dequeuers draw sequential \emph{tickets} $h=0,1,2,\dots$ and claim items via per-item test-and-set bits so that tickets $0,\dots,k-1$ exhaust every prefix $I_k$ whose key is held by the max register, enforcing FIFO order.

Because concurrent enqueuers can write a key's histogram after the max register has already jumped past that key, each key carries a monotone bit that a dequeuer marks \emph{open} if it finds the key's register unwritten.
A dequeuer with ticket~$h$ finds the tightest window of still-closed keys $k_{\mathrm{lo}}\le h<k_{\mathrm{hi}}$ and tries to claim an item in $I_{k_{\mathrm{hi}}}\setminus I_{k_{\mathrm{lo}}}$ via test-and-set.
If every item in the window is already taken, a counting argument guarantees that one of the boundary keys is already open, so re-scanning strictly widens the window.
Because consecutive keys held by the max register differ by at most~$n$, the window stays within width~$n$ and matching finishes in $O(n)$ steps.

Another challenge arises when dequeuers draw tickets beyond the number of items published so far, which can happen whenever the queue runs empty if tickets come from a separate counter.
Our simple queue handles such overshot tickets by padding the histogram with dummy items and retrying whenever a dequeuer claims a stale dummy (at most $n$ attempts), giving $O(n^2)$ steps.
To reach $O(n)$ steps, we fuse ticket dispensing with the published count into a \emph{bounded fetch-and-increment} (BFI) object maintaining $0\le H\le T$.
Enqueuers raise $T$ via max-writes, while dequeuers either receive the next ticket $H<T$ or return \EMPTY{} without advancing $H$.
Building BFI from registers and test-and-set is challenging because empty-returning calls must stop $H$ without letting concurrent callers on higher slots leave holes below them, while later calls cannot re-scan from~$0$.
We build BFI in $O(n)$ steps using epochs with per-slot test-and-set deduplication and a jumpable counter that skips past completed slots.
We walk through these constructions in detail in \cref{sec:tech-overview}.

\paragraph{Further results.}
In the \emph{unbounded-concurrency} model of Gafni, Merritt and Taubenfeld~\cite{GMT2001}, infinitely many processes $p_1,p_2,\dots$ may participate over time with no fixed bound~$n$ known to the algorithm.
Without a known~$n$, algorithms cannot scan a fixed-size array of $n$ processes, bound contention windows by~$n$, or build balanced depth-$\log n$ tournaments.
Afek, Gafni and Morrison~\cite{AGM2007} extended Common2 to this model, placing fetch-and-add, test-and-set and stacks in unbounded Common2 (with swap added later~\cite{AMW2011}), and raised the queue question hoping an impossibility proof would be easier there.
Although our optimal queue uses $n$-sized epoch blocks, it builds on a simpler queue whose code never mentions~$n$, since lazy window widening and ticket-tagged dummy items require neither fixed-width windows nor per-process announcement arrays.
Instantiating its sub-objects under unbounded concurrency  settles the question of~\cite{AGM2007} affirmatively.

\begin{theorem}[Unbounded concurrency]\label{thm:uc}
Under unbounded concurrency, the FIFO queue is in Common2: there is a wait-free linearizable queue from registers and two-process consensus objects.
\Enq{} uses registers only and performs $5$ operations on its sub-objects, and \Deq{} performs $O(k^2)$ operations on its sub-objects, where $k$ is the total contention (the number of processes that take a step before the operation returns).
\end{theorem}

In the $n$-process model, the simpler queue used in \cref{thm:uc} already takes $O(n)$ steps for \Enq{} and $O(n^2)$ steps for \Deq{} (\cref{thm:simple}), and suffices on its own to place the FIFO queue in Common2 without the BFI construction.

Both of our queues determine the relative order of concurrent \Enq{} operations only after they return, when dequeuers claim their items.
We show that this deferral is unavoidable over standard level-$2$ primitives.
Call an implementation \emph{strongly linearizable from some point on} if there exist a linearization map $\mathcal{L}$ on finite executions and a function $B\colon\N\to\N$ such that, for every $r$, every finite execution $E$ with at least $B(r)$ completed operations, and every finite extension $E'$ of $E$, the first $r$ operations of $\mathcal{L}(E')$ agree with those of $\mathcal{L}(E)$.
A strongly linearizable implementation~\cite{GHW2011}, where linearizations of prefixes must be prefixes of linearizations of extensions, satisfies this property with $B(r)=r$.
Unlike eventual linearizability~\cite{SDMBS2010}, which relaxes linearizability on a finite prefix of an execution, every finite execution here remains linearizable, and every prefix of its linearization becomes fixed once enough operations complete.

\begin{samepage}
\begin{theorem}[Limits on early ordering]\label{thm:limits}
\leavevmode
\begin{enumerate}[label=(\alph*)]
\item A FIFO queue whose \Enq{} returns its index (the number of earlier \Enq{} operations) has consensus number exactly~$3$.
\item Let $n\ge 3$. Every lock-free linearizable $n$-process queue from registers, test-and-set bits, swap objects and fetch-and-increment objects has an infinite execution, containing only \Enq{} operations, in which no finite prefix fixes what a solo \Deq{} returns (\cref{def:determines}).
In particular, no such queue is strongly linearizable from some point on.
\end{enumerate}
\end{theorem}
\end{samepage}

Part~(a) shows that \Enq{} cannot return its position in Common2, whereas in our construction \Deq{} can return its \emph{index} (the number of earlier item-returning \Deq{} operations) at no extra cost.
We are not aware of an earlier statement of part~(a).
Together with \cref{thm:main}, the impossibility of Attiya, Casta\~neda and Enea~\cite{ACE2024,ACE2025} separates linearizability from strong linearizability for wait-free queues when $n\ge 3$ over registers, test-and-set, swap and fetch-and-increment, and part~(b) extends that separation to implementations that are strongly linearizable only from some point on.

Finally, we also prove a space lower bound (\cref{prop:space}) showing that any lock-free queue, stack or bag from registers and base objects whose state changes at most once must alter $\Omega(m)$ such objects in an execution of $m$ enqueues and $2m$ dequeues whose occupancy never exceeds~$1$.
Bounded space therefore requires reusable base objects, such as resettable test-and-set bits.

\paragraph{Formal verification.}
All main results of this paper have been formally verified in Lean~4, including our optimal and simple queues (\cref{thm:main,thm:simple}), Common2 membership under both fixed-$n$ and unbounded concurrency (\cref{cor:common2,thm:uc}), and our step, early-ordering, and space lower bounds (\cref{prop:optimal,thm:limits,prop:space}).
All $9$ verified theorems pass six kernel checks, including Lean's default and paranoid modes alongside four external checkers (\texttt{lean4lean}, \texttt{nanoda}, \texttt{con-leche}, and \texttt{con-ron}), using only the standard axioms (\texttt{propext}, \texttt{Classical.choice}, and \texttt{Quot.sound}).
\Cref{app:formal} gives the full coverage table, documents the remaining minor modeling deviations, and lists the verbatim Lean statements for \cref{thm:main}.

\paragraph{AI disclosure.}
The constructions and proofs were found by an AI system.
The Lean formalization and the text of this paper were also produced by AI systems, under human direction.
After obtaining the results, the authors worked interactively with Gemini (Google)
to improve and simplify the algorithm, improve the presentation, and obtain some of the follow-up results.

\paragraph{Organization.}
\Cref{sec:tech-overview} gives the historical background and a self-contained technical overview.
\Cref{sec:model,sec:fai,sec:core,sec:simple} present the model and a self-contained proof that the FIFO queue is in Common2 under both fixed-$n$ and unbounded concurrency.
\Cref{sec:optimal} tightens the step complexity to $O(n)$ via bounded fetch-and-increment, \cref{sec:limits} presents our lower bounds, and \cref{sec:open} lists open problems.
Deferred proofs, the BFI construction, and the formal-verification summary (\cref{app:formal}) appear in the appendices.

\section{Technical overview}\label{sec:tech-overview}

We now expand on the ideas sketched in the introduction with a self-contained walkthrough of our constructions and proofs.
\Cref{sec:ov-history} reviews the history of the Common2 queue problem and explains why earlier approaches stalled at three enqueuers and three dequeuers.
\Cref{sec:ov-core} develops our register-only histogram publication and deferred matching subroutine, \cref{sec:ov-simple} adds empty-queue handling to complete our simple queue, and \cref{sec:ov-correctness} analyzes its step complexity, unbounded-concurrency extension, and linearizability.
Finally, \cref{sec:ov-optimal} outlines how bounded fetch-and-increment tightens the step complexity to optimal $\Theta(n)$ and summarizes our lower bounds.

\subsection{Historical background}\label{sec:ov-history}

Afek, Weisberger and Weisman~\cite{AWW1993} introduced Common2 and placed every commuting or overwriting read-modify-write type (including test-and-set, fetch-and-add, and swap) inside the class.
David, Brodsky and Fich~\cite{DBF2005} later added the single-valued queue (a semaphore) and the two-pusher stack, and Afek, Gafni and Morrison~\cite{AGM2007} placed the general stack in Common2.
Combined with the separation of Afek, Ellen and Gafni~\cite{AEG2016} noted in \cref{sec:intro}, these results left the FIFO queue as the sole classical level-$2$ primitive whose membership in Common2 remained open.

For arbitrary-valued FIFO queues, all earlier wait-free Common2 constructions restricted concurrency on one side (\cref{tab:landscape}), alongside an $n$-process lock-free queue~\cite{Li2001} adapted from Herlihy and Wing's partial queue~\cite{HW1990}.
Li~\cite{Li2001} constructed a wait-free queue for $n$ enqueuers and $2$ dequeuers and conjectured that $3$ dequeuers are impossible.
David~\cite{David2004} refuted that conjecture with a construction for $1$ enqueuer and $n$ dequeuers, and Eisenstat~\cite{Eisenstat2009} extended David's algorithm to $2$ enqueuers by serializing them through two-process consensus.
Even the $3$-enqueuer, $3$-dequeuer case remained open, motivating the unbounded-concurrency extension of Common2~\cite{AGM2007} discussed in \cref{sec:intro}.
Without a Common2 solution, general wait-free queues relied on stronger primitives such as compare-and-swap~\cite{KP2011,JKM2022,NR2023} or relaxed specifications such as multiplicity and weak emptiness~\cite{CRR2020,CRR2023}.

\begin{table}[!tb]
\centering
\small
\begin{tabular}{@{}cccll@{}}
\toprule
\textbf{Enqueuers} & \textbf{Dequeuers} & \textbf{Values} & \textbf{Progress} & \textbf{Reference} \\
\midrule
$n$ & $n$ & any & lock-free & Li~\cite{Li2001} (see~\cite{ACH2015}) \\
$n$ & $2$ & any & wait-free & Li~\cite{Li2001} \\
$1$ & $n$ & any & wait-free & David~\cite{David2004} \\
$n$ & $n$ & one & wait-free & David, Brodsky and Fich~\cite{DBF2005} \\
$2$ & $n$ & any & wait-free & Eisenstat~\cite{Eisenstat2009} \\
\addlinespace[2pt]
$\boldsymbol{n}$ & $\boldsymbol{n}$ & \textbf{any} & \textbf{wait-free} & \textbf{\cref{thm:main}} \\
\bottomrule
\end{tabular}
\caption{Linearizable $n$-process queues built from registers and Common2 primitives. The four restricted wait-free rows follow Table~1 of~\cite{Eisenstat2009}.}
\label{tab:landscape}
\end{table}

\paragraph{Why prior approaches stalled at three processes.}
With at least three enqueuers and three dequeuers, both standard implementation templates break down.
First, consensus number~$2$ cannot serialize three concurrent enqueuers.
Our enqueue-index lower bound (\cref{thm:limits}(a)) shows that merely returning each enqueue's position already has consensus number~$3$.
Under strong linearizability~\cite{GHW2011,HHW2012,DW2015}, Attiya, Casta\~neda and Enea~\cite{ACE2024,ACE2025} proved that no lock-free queue exists from registers, test-and-set, fetch-and-add, and swap for $n\ge 3$.
They later extended that impossibility for $n\ge 4$ to atomic stacks and $(n-2)$-window registers~\cite{ACE2026}, in contrast to strongly linearizable bags~\cite{ES2025}.
Over registers, test-and-set, swap, and fetch-and-increment, our lower bound in \cref{thm:limits}(b) strengthens this barrier by showing that no lock-free queue can even fix its front element eventually during an enqueue-only execution.

Second, the natural alternative to serializing enqueuers is a shared slot array, as in Herlihy and Wing's partial queue over fetch-and-increment and swap~\cite{HW1990} and Li's total lock-free adaptation~\cite{Li2001}.
Each enqueuer reserves an index $i$ via fetch-and-increment and writes its element to $A[i]$, already deferring concurrent enqueue order to dequeuers, which skip an unfilled $A[i]$ and remove $A[i+1]$.
For stacks, Afek, Gafni and Morrison~\cite{AGM2007} made that slot-array design wait-free because LIFO allows \proc{Pop} to walk downward from the top and take the first filled slot.
In a FIFO queue, however, a stalled enqueuer leaves a hole near the front that a dequeuer cannot distinguish from an empty suffix, giving only lock-freedom (cited by~\cite{ACHP2018} as a canonical lock-free versus wait-free gap).
Meanwhile, Attiya, Casta\~neda and Hendler~\cite{ACH2015,ACH2018} proved that any wait-free queue from registers and test-and-set requires \emph{nontrivial helping} across operations, whereas \emph{universal helping} is too strong because it solves $n$-process consensus.

\begin{figure}[!tb]
\centering
\begin{minipage}[t]{0.455\linewidth}
\begin{lstlisting}[style=ovcode,firstnumber=1]
// Shared state (registers + one-shot TAS)
ItemData[p, c]      // element payloads
EnqCount            // atomic snapshot (@$\vec 0$@)
PubSnap[k] = @$\bot$@      // vector of sum @$k$@
MaxPub = 0          // max register
Open[k] = 0         // monotone bit
Claim[e] = 0        // one-shot TAS bit

// Enqueue(v) calls Publish(v), returns OK
Publish(data):      // process @$p$@
  c = ++eseq        // next cell in col @$p$@
  ItemData[p, c] = data
  EnqCount.Update(p, c)
  S = EnqCount.Scan();  k = |S|
  PubSnap[k] = S
  MaxPub.MaxWrite(k)
\end{lstlisting}
\vspace{3pt}
\centering{\footnotesize\textbf{(a) Shared state and \Publish{}}}
\end{minipage}\hfill
\begin{minipage}[t]{0.495\linewidth}
\begin{lstlisting}[style=ovcode,firstnumber=16]
Closed(k):          // @$S^*_k$@ if closed, else @$\bot$@
  if k == 0 return @$\vec 0$@
  S = PubSnap[k]
  if S == @$\bot$@:
    Open[k] = 1;  return @$\bot$@
  if Open[k] == 1 return @$\bot$@
  return S

OpenCut(h):         // given MaxPub @$\ge h{+}1$@
  (@$k_{\mathrm{lo}}, k_{\mathrm{hi}}$@) = (h, h + 1);  tried = @$\emptyset$@
  loop:
    while (A = Closed(@$k_{\mathrm{lo}}$@)) == @$\bot$@: @$k_{\mathrm{lo}}$@--
    while (B = Closed(@$k_{\mathrm{hi}}$@)) == @$\bot$@: @$k_{\mathrm{hi}}$@++
    for each e in items(B) @$\setminus$@ items(A) @$\setminus$@ tried:
      tried.add(e)  // lexicographic order
      if Claim[e].TAS() == 0 return e
\end{lstlisting}
\vspace{3pt}
\centering{\footnotesize\textbf{(b) \Closed{} and \OpenCut{}}}
\end{minipage}
\caption{Simplified pseudocode for the core enqueue and matching procedures (formalized in \cref{alg:core}). \Publish{} uses read/write registers alone, and \OpenCut{} matches each ticket $h$ to a unique element $e=(q,c)$ using registers and per-element one-shot test-and-set bits $\obj{Claim}[e]$.}
\label{fig:ov-core-code}
\end{figure}

\paragraph{Our approach and notation.}
Our construction sidesteps both failure modes from above.
By storing each process's enqueued elements in its own column array and publishing register-only snapshots of all column heights, enqueuers avoid both serialization and array holes, since every published histogram defines a \emph{hole-free} unordered prefix of elements.
Dequeuers draw sequential tickets $h=0,1,2,\dots$ and run our matching subroutine \OpenCut{}, built from registers and test-and-set bits, to match tickets to elements across these nested prefixes.
Throughout the overview, we illustrate the construction on $n=3$ processes ($p_1,p_2,p_3$), the smallest previously open case and the threshold where strong linearizability fails.
To keep roles visually distinct, we denote queue \emph{elements} by $x,y,z$ (generic $e$), prefix sizes (\emph{keys}) by $k$, the $k$-element prefix under key $k$ by $I_k$, and dequeue \emph{tickets} by $h$.

\subsection{The core FIFO queue construction}\label{sec:ov-core}

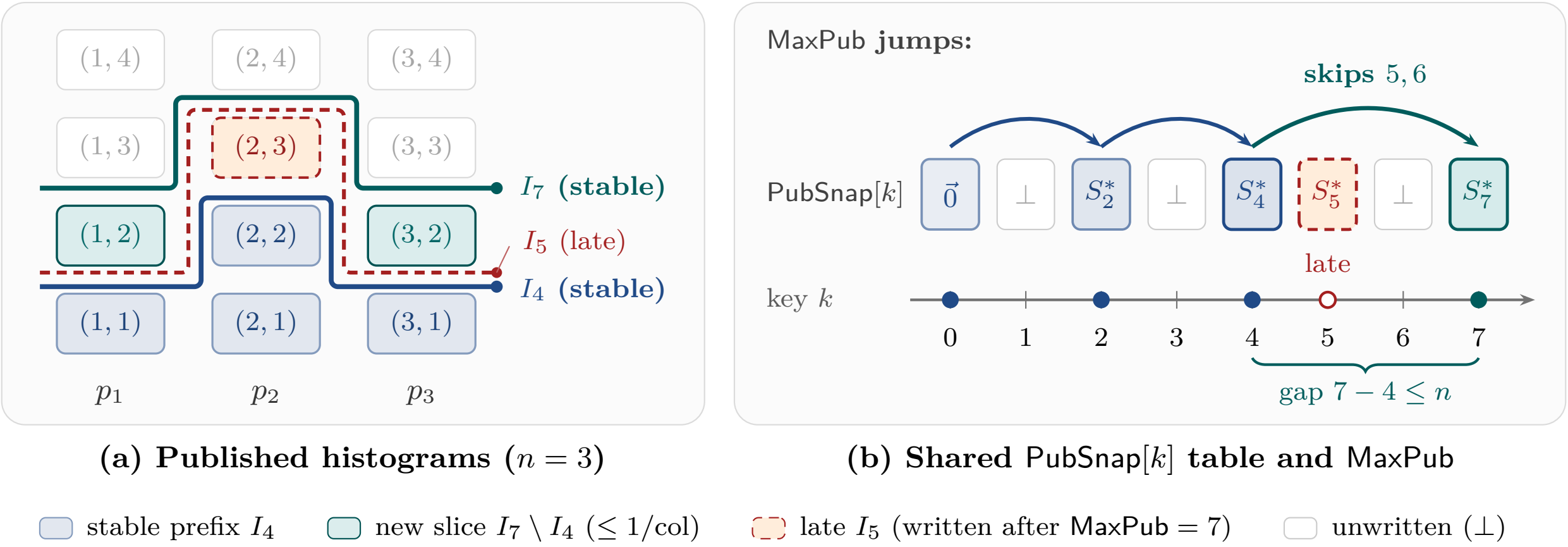
\begin{figure}[!tb]
\centering
\begin{tikzpicture}[font=\footnotesize, >={Stealth[length=4.5pt]}]
  \begin{scope}[x=1.48cm, y=0.92cm]
    \draw[rounded corners=7pt, draw=black!14, fill=gray!3]
      (-0.35,-0.65) rectangle (4.62,4.15);

    \foreach \q/\cx in {1/0.42, 2/1.52, 3/2.62} {
      \foreach \c in {1,2,3,4} {
        \pgfmathsetmacro{\yb}{(\c-1)+0.16}
        \pgfmathsetmacro{\yt}{(\c-1)+0.84}
        \draw[rounded corners=2.6pt, draw=black!15, fill=white]
          (\cx-0.38,\yb) rectangle (\cx+0.38,\yt);
        \node[font=\scriptsize, text=black!35] at (\cx, \c-0.5) {$(\q,\c)$};
      }
      \node[font=\footnotesize\bfseries, text=black!80] at (\cx, -0.32) {$p_\q$};
    }

    \foreach \cx/\c/\lab in {0.42/1/{(1,1)}, 1.52/1/{(2,1)}, 1.52/2/{(2,2)}, 2.62/1/{(3,1)}} {
      \pgfmathsetmacro{\yb}{(\c-1)+0.16}
      \pgfmathsetmacro{\yt}{(\c-1)+0.84}
      \draw[rounded corners=2.6pt, draw=accent!55, fill=accent!13, line width=0.6pt]
        (\cx-0.38,\yb) rectangle (\cx+0.38,\yt);
      \node[font=\scriptsize, text=accent!90!black] at (\cx, \c-0.5) {$\lab$};
    }

    \foreach \cx/\c/\lab in {0.42/2/{(1,2)}, 2.62/2/{(3,2)}} {
      \pgfmathsetmacro{\yb}{(\c-1)+0.16}
      \pgfmathsetmacro{\yt}{(\c-1)+0.84}
      \draw[rounded corners=2.6pt, draw=teal!65!black, fill=teal!14, line width=0.65pt]
        (\cx-0.38,\yb) rectangle (\cx+0.38,\yt);
      \node[font=\scriptsize, text=teal!80!black] at (\cx, \c-0.5) {$\lab$};
    }
    \draw[rounded corners=2.6pt, draw=alertred, densely dashed, fill=orange!14, line width=0.75pt]
      (1.52-0.38,2.16) rectangle (1.52+0.38,2.84);
    \node[font=\scriptsize, text=alertred!90!black] at (1.52, 2.5) {$(2,3)$};

    \draw[line width=1.45pt, accent, rounded corners=2pt]
      (-0.08,0.92) -- (1.06,0.92) -- (1.06,1.93) -- (1.98,1.93) -- (1.98,0.92) -- (3.15,0.92);
    \fill[accent] (3.15,0.92) circle (1.8pt);
    \node[right=3pt, font=\scriptsize\bfseries, text=accent] at (3.15,0.88) {$I_4$ (stable)};

    \draw[line width=1.15pt, densely dashed, alertred, rounded corners=2pt]
      (-0.08,1.08) -- (0.97,1.08) -- (0.97,2.93) -- (2.07,2.93) -- (2.07,1.08) -- (3.15,1.08);
    \fill[alertred] (3.15,1.08) circle (1.6pt);
    \draw[thin, alertred!70] (3.15,1.08) -- (3.24,1.38);
    \node[right=1pt, font=\scriptsize, text=alertred] at (3.22,1.42) {$I_5$ (late)};

    \draw[line width=1.45pt, teal!72!black, rounded corners=2pt]
      (-0.08,2.04) -- (0.88,2.04) -- (0.88,3.07) -- (2.16,3.07) -- (2.16,2.04) -- (3.15,2.04);
    \fill[teal!72!black] (3.15,2.04) circle (1.8pt);
    \node[right=3pt, font=\scriptsize\bfseries, text=teal!72!black] at (3.15,2.04) {$I_7$ (stable)};

    \node[font=\footnotesize\bfseries] at (2.13,-1.05) {(a) Published histograms ($n=3$)};
  \end{scope}

  \begin{scope}[xshift=7.15cm, yshift=-0.598cm, x=1.0cm, y=0.92cm]
    \draw[rounded corners=7pt, draw=black!14, fill=gray!3]
      (0.0,0.0) rectangle (8.70,4.80);

    \node[anchor=west, font=\scriptsize\bfseries, text=black!75] at (0.20, 4.35) {$\obj{MaxPub}$ jumps:};
    \node[anchor=west, font=\scriptsize, text=black!75] at (0.20, 2.62) {$\obj{PubSnap}[k]$};
    \node[anchor=west, font=\scriptsize, text=black!65] at (0.20, 1.42) {key $k$};

    \draw[->, line width=1.15pt, accent] (2.26, 3.16) to[bend left=38] (3.84, 3.16);
    \draw[->, line width=1.15pt, accent] (3.84, 3.16) to[bend left=38] (5.42, 3.16);
    \draw[->, line width=1.25pt, teal!72!black] (5.42, 3.16) to[bend left=35]
      node[above=2pt, font=\scriptsize\bfseries, text=teal!72!black] {skips $5,6$} (7.79, 3.16);

    \draw[rounded corners=2.4pt, draw=accent!60, fill=accent!10, line width=0.7pt] (2.26-0.30,2.22) rectangle (2.26+0.30,3.02);
    \node[font=\scriptsize, text=accent] at (2.26,2.62) {$\vec 0$};
    \draw[rounded corners=2.4pt, draw=black!20, fill=white] (3.05-0.30,2.22) rectangle (3.05+0.30,3.02);
    \node[font=\scriptsize, text=black!35] at (3.05,2.62) {$\bot$};
    \draw[rounded corners=2.4pt, draw=accent!65, fill=accent!14, line width=0.7pt] (3.84-0.30,2.22) rectangle (3.84+0.30,3.02);
    \node[font=\scriptsize, text=accent!90!black] at (3.84,2.62) {$S^*_2$};
    \draw[rounded corners=2.4pt, draw=black!20, fill=white] (4.63-0.30,2.22) rectangle (4.63+0.30,3.02);
    \node[font=\scriptsize, text=black!35] at (4.63,2.62) {$\bot$};
    \draw[rounded corners=2.4pt, draw=accent, fill=accent!16, line width=0.9pt] (5.42-0.30,2.22) rectangle (5.42+0.30,3.02);
    \node[font=\scriptsize\bfseries, text=accent] at (5.42,2.62) {$S^*_4$};
    \draw[rounded corners=2.4pt, draw=alertred, densely dashed, fill=orange!14, line width=0.9pt] (6.21-0.30,2.22) rectangle (6.21+0.30,3.02);
    \node[font=\scriptsize, text=alertred] at (6.21,2.62) {$S^*_5$};
    \draw[rounded corners=2.4pt, draw=black!20, fill=white] (7.00-0.30,2.22) rectangle (7.00+0.30,3.02);
    \node[font=\scriptsize, text=black!35] at (7.00,2.62) {$\bot$};
    \draw[rounded corners=2.4pt, draw=teal!72!black, fill=teal!16, line width=0.9pt] (7.79-0.30,2.22) rectangle (7.79+0.30,3.02);
    \node[font=\scriptsize\bfseries, text=teal!72!black] at (7.79,2.62) {$S^*_7$};

    \draw[->, black!55, thick] (1.84, 1.42) -- (8.38, 1.42);
    \foreach \k in {0,...,7} {
      \pgfmathsetmacro{\xp}{2.26 + 0.79*\k}
      \draw[black!55] (\xp, 1.32) -- (\xp, 1.52);
      \node[below=2pt, font=\scriptsize] at (\xp, 1.32) {$\k$};
    }
    \foreach \k in {0,2,4} {
      \pgfmathsetmacro{\xp}{2.26 + 0.79*\k}
      \fill[accent] (\xp, 1.42) circle (2.5pt);
    }
    \fill[teal!72!black] (7.79, 1.42) circle (2.5pt);
    \draw[alertred, thick, fill=white] (6.21, 1.42) circle (2.3pt);

    \node[font=\scriptsize, text=alertred] at (6.21, 1.84) {late};

    \draw[decorate, decoration={brace, amplitude=4pt, mirror}, teal!72!black, thick]
      (5.42, 0.76) -- (7.79, 0.76)
      node[midway, below=3pt, font=\scriptsize, text=teal!72!black] {gap $7-4 \le n$};

    \node[font=\footnotesize\bfseries] at (4.35,-0.40) {(b) Shared $\obj{PubSnap}[k]$ table and $\obj{MaxPub}$};
  \end{scope}

  \begin{scope}[yshift=-1.68cm]
    \node[rounded corners=1.8pt, draw=accent!55, fill=accent!13, minimum width=0.34cm, minimum height=0.22cm, inner sep=0pt] (l1) at (0.05,0) {};
    \node[right=3pt of l1, font=\scriptsize, inner sep=1pt] (t1) {stable prefix $I_4$};

    \node[right=14pt of t1, rounded corners=1.8pt, draw=teal!65!black, fill=teal!14, minimum width=0.34cm, minimum height=0.22cm, inner sep=0pt] (l2) {};
    \node[right=3pt of l2, font=\scriptsize, inner sep=1pt] (t2) {new slice $I_7\setminus I_4$ ($\le 1$/col)};

    \node[right=14pt of t2, rounded corners=1.8pt, draw=alertred, densely dashed, fill=orange!14, minimum width=0.34cm, minimum height=0.22cm, inner sep=0pt] (l3) {};
    \node[right=3pt of l3, font=\scriptsize, inner sep=1pt] (t3) {late $I_5$ (written after $\obj{MaxPub}=7$)};

    \node[right=14pt of t3, rounded corners=1.8pt, draw=black!20, fill=white, minimum width=0.34cm, minimum height=0.22cm, inner sep=0pt] (l4) {};
    \node[right=3pt of l4, font=\scriptsize, inner sep=1pt] (t4) {unwritten ($\bot$)};
  \end{scope}
\end{tikzpicture}
\caption{(a)~Nested published histograms for $n=3$. Each column $p_q$ holds the elements published by $p_q$ from bottom to top, and each histogram $I_k=\items(S^*_k)$ encloses $k$ cells so that $I_4\subset I_5\subset I_7$. Consecutive stable histograms $I_4$ and $I_7$ differ by at most one cell per column (the teal cells and dashed orange cell). (b)~The shared table $\obj{PubSnap}[k]$ (starting from the empty baseline $S^*_0=\vec 0$ at $k=0$) and the jumps of $\obj{MaxPub}$. Filled dots mark $0$ and the stable keys $2,4,7$, each written to $\obj{PubSnap}$ before $\obj{MaxPub}$ reaches it and spaced at most $n$ apart. The hollow dot at key $5$ marks a late histogram $S^*_5$ written only after $\obj{MaxPub}$ has already jumped from $4$ to $7$.}
\label{fig:ov-hist}
\end{figure}

\paragraph{Setup and shared state.}
We organize enqueued elements into $n$ growing columns, one per process (\cref{fig:ov-hist}(a)).
Each process $p$ owns a single-writer column of write-once registers $\obj{ItemData}[p,1]$, $\obj{ItemData}[p,2]$, $\dots$, filled from the bottom up using a local counter $\var{eseq}$.
To publish elements without agreeing on an order, processes also share an atomic snapshot $\obj{EnqCount}$, an array of registers $\obj{PubSnap}[k]$, and a max register $\obj{MaxPub}$ (\cref{fig:ov-core-code}(a)), all built from read/write registers alone.
The atomic snapshot $\obj{EnqCount}$~\cite{ICMT1994} stores the $n$-vector of current column heights (initially $\vec 0$) and supports $\op{Update}(p,c)$ and atomic $\op{Scan}()$ in $O(n)$ steps.
For each positive key $k$, $\obj{PubSnap}[k]$ (initially $\bot$) is an ordinary shared read/write register that stores the scanned height vector of sum $k$, rather than a snapshot object itself.
The folklore max register $\obj{MaxPub}$ (initially $0$, \cref{lem:maxreg}) stores the largest published key via one single-writer register per process, supporting $\op{MaxWrite}(k)$, which updates the value to $\max(\text{old},k)$, and $\op{ReadMax}()$ in $n$ steps.
On the dequeue side, \cref{fig:ov-core-code}(a) also includes one monotone bit $\obj{Open}[k]$ per key and a one-shot test-and-set bit $\obj{Claim}[e]$ per element, which we introduce when we describe matching below.

\paragraph{Enqueuing via published histograms.}
To execute $\Enq(v)$, process $p$ calls a register-only helper $\Publish(v)$ (\cref{fig:ov-core-code}(a), formalized in \cref{alg:core}) and returns \OK{} (we factor out \Publish{} so \cref{sec:ov-simple} can reuse it for dummy entries).
Inside $\Publish(\var{data})$, process $p$ increments $\var{eseq}$ to $c$ and writes $\var{data}$ to $\obj{ItemData}[p,c]$, updates $\obj{EnqCount}[p]$ to $c$, and scans $\obj{EnqCount}$ to obtain a height vector $S$ of sum $k=|S|=\sum_{q=1}^n S[q]$.
It then writes $S$ into $\obj{PubSnap}[k]$ and calls $\obj{MaxPub}.\op{MaxWrite}(k)$ to announce key $k$.

As illustrated in \cref{fig:ov-hist}(a), each scanned vector $S=(c_1,\dots,c_n)$ defines a \emph{histogram} over the $n$ columns, naming the $k=|S|$ cells
\[
\items(S) = \{(q,c) : 1\le q\le n,\ 1\le c\le S[q]\}.
\]
We write $S^*_0=\vec 0$ and $I_0=\emptyset$, and for each scanned sum $k\ge 1$ we write $S^*_k$ for the scanned vector of sum $k$ (which is unique, as shown below) and $I_k=\items(S^*_k)$.
For a concrete $n=3$ trace (identifying each element with its cell $(q,c)$), suppose $p_1$ publishes $x=(1,1)$, scans $(1,0,0)$ of sum $k=1$, writes $\obj{PubSnap}[1]$, and sets $\obj{MaxPub}=1$.
Next, $p_2$ writes $y=(2,1)$, updates $\obj{EnqCount}$ to $(1,1,0)$, scans key $k=2$, and pauses right before writing $\obj{PubSnap}[2]$.
While $p_2$ is paused, $p_3$ writes $z=(3,1)$, updates $\obj{EnqCount}$ to $(1,1,1)$, scans key $k=3$, writes $\obj{PubSnap}[3]$, and sets $\obj{MaxPub}=3$.
When $p_2$ later resumes, it writes $\obj{PubSnap}[2]$ late and its $\op{MaxWrite}(2)$ is a no-op.
Here $I_1=\{x\}$ and $I_3=\{x,y,z\}$ record that $x$ preceded $\{y,z\}$ while leaving the order of $y$ and $z$ undecided, and $\obj{MaxPub}$ jumped directly from $1$ to $3$.

\medskip\noindent\emph{Properties of published histograms.}
The following properties follow directly from this histogram representation (formalized in \cref{sec:publish}):
\begin{itemize}
\item \defn{Unique nested prefixes.}
Because $\obj{EnqCount}.\op{Scan}()$ is atomic and coordinates never decrease, any two scans are ordered componentwise.
Every scan of sum $k$ therefore returns the exact same vector $S^*_k$, so concurrent writes to $\obj{PubSnap}[k]$ always agree.
Whenever $k<k'$ are both scanned (or $k=0$), the resulting prefixes nest as $I_k\subset I_{k'}$ with $|I_{k'}\setminus I_k|=k'-k$.

\item \defn{Hole-free prefixes.}
Process $q$ writes $\obj{ItemData}[q,c]$ before updating $\obj{EnqCount}[q]$ to $c$, so every cell in $I_k$ already has its payload written before $S^*_k$ is scanned.

\item \defn{Stable keys.}
A positive integer $K$ is a \emph{stable key} ($K\in\Kst$) if $\obj{MaxPub}$ holds $K$ at some instant, with $t_K$ denoting the first time $\obj{MaxPub}=K$.
Because whoever first raised $\obj{MaxPub}$ to $K$ wrote $\obj{PubSnap}[K]\gets S^*_K$ immediately beforehand, $\obj{PubSnap}[K]$ is filled from $t_K$ onward, while key $0$ serves as the baseline sentinel for $I_0=\emptyset$.

\item \defn{Bounded gaps.}
Consecutive elements $k_1<k_2$ of $\{0\}\cup\Kst$ satisfy $S^*_{k_2}[q]\le S^*_{k_1}[q]+1$ for every $q$, and hence $k_2-k_1\le n$.
To see why, observe that once a process $q$ adds a single cell beyond $I_{k_1}$, it must finish its current \Publish{} before starting another.
Finishing that \Publish{} scans a histogram $S'$ with $S'[q]>S^*_{k_1}[q]$, which forces $|S'|>k_1$ and raises $\obj{MaxPub}$ strictly above $k_1$.
Because the first scan returning $S^*_{k_2}$ occurs before $t_{k_2}$, while $\obj{MaxPub}\le k_1$ still holds, it can see at most one new cell per process beyond $I_{k_1}$ (\cref{fig:ov-hist}).
\end{itemize}

\paragraph{Dequeuing via tickets.}
To build intuition for \Deq{}, we temporarily assume that the queue never runs empty and defer empty-queue handling to \cref{sec:ov-simple}.
At a high level, a \Deq{} operation increments a shared counter to draw a unique sequential ticket $h\in\{0,1,2,\dots\}$ (with $\obj{MaxPub}\ge h+1$ under our nonempty assumption), and must then decide which published element $e$ to claim.
Once it selects a candidate element $e$, it attempts to claim $e$ by winning its one-shot test-and-set bit $\obj{Claim}[e]$, returning $\obj{ItemData}[e]$ upon success.
Because enqueuers never agreed on a total order for their elements, the main challenge for \Deq{} is choosing which elements ticket $h$ may claim so that ticket order respects FIFO order.

Enforcing FIFO order reduces to a single invariant called \emph{prefix exhaustion}.
For every stable key $K\in\Kst$, every dequeuer with ticket $h<K$ must claim an element inside $I_K$, and every dequeuer with ticket $h\ge K$ must claim an element outside $I_K$.
To see why prefix exhaustion guarantees FIFO order, suppose $\Enq(x)$ finishes before $\Enq(y)$ begins.
Before returning, $\Enq(x)$ leaves $\obj{MaxPub}$ at some stable key $K$ whose prefix $I_K$ already contains $x$, whereas $\Enq(y)$ starts later and therefore lies outside $I_K$.
Because tickets $0,\dots,K-1$ claim $K$ distinct elements inside the size-$K$ set $I_K$, those tickets claim every element of $I_K$.
Element $x$ is therefore returned by some ticket below $K$, while $y$ is returned by some ticket at or above $K$, making ticket order a legal FIFO order.

\paragraph{Challenges in enforcing prefix exhaustion.}
For any fixed ticket $h$, prefix exhaustion determines the exact set of elements that ticket $h$ is allowed to claim.
Let $k^*_{\mathrm{lo}}(h)\le h < k^*_{\mathrm{hi}}(h)$ be the two consecutive elements of $\{0\}\cup\Kst$ bracketing $h$, which we call the \emph{stable cut} around $h$.
Because $h\ge k^*_{\mathrm{lo}}(h)$, prefix exhaustion requires ticket $h$ to claim an element outside $I_{k^*_{\mathrm{lo}}(h)}$, and because $h<k^*_{\mathrm{hi}}(h)$, it requires ticket $h$ to claim an element inside $I_{k^*_{\mathrm{hi}}(h)}$.
Prefix exhaustion therefore holds if and only if every ticket $h$ claims an element from the slice $I_{k^*_{\mathrm{hi}}(h)}\setminus I_{k^*_{\mathrm{lo}}(h)}$.

The difficulty is that $\obj{MaxPub}$ stores only its current maximum rather than the full set $\Kst$ of past stable keys, so ticket $h$ cannot read off $k^*_{\mathrm{lo}}(h)$ and $k^*_{\mathrm{hi}}(h)$ directly.
Instead, ticket $h$ searches outward in $\obj{PubSnap}$ to find two bracketing histograms around $h$.
Specifically, starting from $k_{\mathrm{lo}}=h$ and $k_{\mathrm{hi}}=h+1$, it decrements $k_{\mathrm{lo}}$ one key at a time until $\obj{PubSnap}[k_{\mathrm{lo}}]$ is written (or $k_{\mathrm{lo}}=0$) and increments $k_{\mathrm{hi}}$ one key at a time until $\obj{PubSnap}[k_{\mathrm{hi}}]$ is written, then probes the elements of $I_{k_{\mathrm{hi}}}\setminus I_{k_{\mathrm{lo}}}$ via $\obj{Claim}[e].\op{TAS}()$.
If $\obj{PubSnap}$ held histograms only for stable keys, every ticket in $[k^*_{\mathrm{lo}}(h),k^*_{\mathrm{hi}}(h))$ would land on the exact same endpoints $(k^*_{\mathrm{lo}}(h),k^*_{\mathrm{hi}}(h))$.
Because that slice contains $k^*_{\mathrm{hi}}(h)-k^*_{\mathrm{lo}}(h)$ elements for equally many tickets, every ticket would win an element in a single pass without ever widening past a written key.

Under concurrency, however, delayed enqueuers also write non-stable entries into $\obj{PubSnap}$ after $\obj{MaxPub}$ has already jumped past them.
Stopping early at such a non-stable key does not by itself violate prefix exhaustion, since the narrower slice $I_{k_{\mathrm{hi}}}\setminus I_{k_{\mathrm{lo}}}$ still lies inside $I_{k^*_{\mathrm{hi}}(h)}\setminus I_{k^*_{\mathrm{lo}}(h)}$.
The real problem arises when a delayed enqueuer writes a non-stable entry $\obj{PubSnap}[k]$ \emph{late}, after an earlier dequeuer already saw $\obj{PubSnap}[k]=\bot$ and stepped past key $k$.
A later dequeuer can then stop at this late key and lose every test-and-set probe in its narrower slice (because earlier tickets from outside the slice already claimed those elements).
To keep going, it must widen its window past one of its two written endpoints, stepping either $k_{\mathrm{lo}}$ downward or $k_{\mathrm{hi}}$ upward, yet it cannot tell which endpoint is a non-stable key and which is a boundary imposed by a stable key.

\begin{figure}[!tb]
\centering
\begin{tikzpicture}[font=\footnotesize, >={Stealth[length=4.5pt]},
  keyst/.style={line width=1.4pt, draw=accent},
  keylate/.style={line width=1.15pt, densely dashed, draw=alertred},
  itm/.style={draw=accent!55, fill=accent!10, rounded corners=2.8pt, minimum width=1.52cm, minimum height=0.50cm, font=\scriptsize},
  tkt/.style={circle, draw=accent, fill=accent!14, inner sep=1.7pt, font=\scriptsize\bfseries}]

  \begin{scope}[x=1.0cm, y=1.0cm]
    \draw[rounded corners=7pt, draw=black!14, fill=gray!3]
      (0.0,0.0) rectangle (6.10,3.85);

    \fill[accent!5, rounded corners=2pt] (0.73,1.76) rectangle (3.00,3.22);
    \fill[teal!5, rounded corners=2pt]   (3.10,1.76) rectangle (5.37,3.22);

    \draw[keyst]   (0.68,1.62) -- (0.68,3.24);
    \draw[keylate] (3.05,1.62) -- (3.05,3.24);
    \draw[keyst]   (5.42,1.62) -- (5.42,3.24);

    \node[above=2pt, font=\scriptsize\bfseries, text=accent] at (0.68,3.24) {$k=0$};
    \node[above=2pt, font=\scriptsize, text=alertred] at (3.05,3.24) {$k=1$ (open)};
    \node[above=2pt, font=\scriptsize\bfseries, text=accent] at (5.42,3.24) {$k=2$};

    \node[font=\tiny, text=black!55] at (1.865,3.04) {$I_1\setminus I_0$};
    \node[font=\tiny, text=black!55] at (4.235,3.04) {$I_2\setminus I_1$};
    \node[itm] (X1) at (1.865,2.50) {$x=(2,1)$};
    \node[itm, draw=teal!65!black, fill=teal!12] (Y1) at (4.235,2.50) {$y=(1,1)$};

    \draw[line width=0.7pt, black!45] (0.38,1.74) -- (5.72,1.74);
    \fill[accent] (0.68,1.74) circle (2.4pt);
    \draw[alertred, thick, fill=white] (3.05,1.74) circle (2.3pt);
    \fill[accent] (5.42,1.74) circle (2.4pt);

    \node[tkt] (T0) at (1.865,0.66) {$0$};
    \node[tkt, draw=alertred, fill=alertred!12, text=alertred] (T1) at (4.235,0.66) {$1$};
    \node[left=4pt, font=\scriptsize, text=black!65] at (T0.west) {ticket};

    \draw[->, line width=1.1pt, accent, shorten >=2pt, shorten <=2pt]
      (T0.east) to[out=12, in=-112] (Y1.south);
    \draw[->, line width=1.1pt, densely dashed, alertred, shorten >=2pt, shorten <=2pt]
      (T1.west) to[out=168, in=-68] (X1.south);

    \node[font=\tiny, text=accent] at (1.865,0.24) {widens $(0,1)\to(0,2)$};
    \node[font=\tiny, text=alertred] at (4.235,0.24) {lowers $k_{\mathrm{lo}}\colon 1\to 0$};

    \node[font=\footnotesize\bfseries] at (3.05,-0.38) {(a) Late key $k=1$: lowering $k_{\mathrm{lo}}$};
  \end{scope}

  \begin{scope}[xshift=6.40cm, x=1.0cm, y=1.0cm]
    \draw[rounded corners=7pt, draw=black!14, fill=gray!3]
      (0.0,0.0) rectangle (9.65,3.85);

    \fill[accent!6] (2.90,1.24) rectangle (4.76,3.52);
    \draw[accent!45, densely dotted, line width=0.9pt] (2.90,1.24) -- (2.90,3.52);
    \draw[accent!45, densely dotted, line width=0.9pt] (4.76,1.24) -- (4.76,3.52);

    \node[rounded corners=3pt, draw=accent!65, fill=accent!12, inner xsep=4pt, inner ysep=1.5pt, font=\scriptsize\bfseries, text=accent] at (3.83,3.42) {ticket $h=5$};

    \draw[->, black!55, thick] (0.24,1.24) -- (5.14,1.24) node[right=2pt, font=\scriptsize] {$k$};
    \foreach \k in {0,...,7} {
      \pgfmathsetmacro{\xp}{0.42 + 0.62*\k}
      \draw[black!55] (\xp, 1.15) -- (\xp, 1.33);
    }
    \foreach \k in {0,2,4} {
      \pgfmathsetmacro{\xp}{0.42 + 0.62*\k}
      \fill[accent] (\xp, 1.24) circle (2.5pt);
      \node[below=2pt, font=\scriptsize\bfseries, text=accent] at (\xp, 1.15) {$\k$};
    }
    \fill[teal!72!black] (4.76, 1.24) circle (2.5pt);
    \node[below=2pt, font=\scriptsize\bfseries, text=teal!72!black] at (4.76, 1.15) {$7$};
    \foreach \k in {1,3} {
      \pgfmathsetmacro{\xp}{0.42 + 0.62*\k}
      \node[below=2pt, font=\scriptsize, text=black!40] at (\xp, 1.15) {$\k$};
    }
    \foreach \k in {5,6} {
      \pgfmathsetmacro{\xp}{0.42 + 0.62*\k}
      \draw[alertred, thick, fill=white] (\xp, 1.24) circle (2.3pt);
      \node[below=2pt, font=\scriptsize, text=alertred] at (\xp, 1.15) {$\k$};
    }

    \draw[decorate, decoration={brace, amplitude=3.8pt, mirror}, accent, thick]
      (2.90, 0.72) -- (4.76, 0.72)
      node[midway, below=3pt, font=\scriptsize, text=accent] {stable cut $[k^*_{\mathrm{lo}}(5),k^*_{\mathrm{hi}}(5)]=[4,7]$, gap $\le n$};

    \draw[line width=1.5pt, teal!75!black, |-|] (3.52,2.88) -- (4.14,2.88);
    \draw[black!22, densely dotted] (4.22,2.88) -- (5.38,2.88);
    \node[anchor=west, font=\scriptsize, text=teal!75!black] at (5.40,2.88) {Iter.~1: $(5,6)$, all taken};

    \draw[line width=1.5pt, teal!75!black, |-|] (2.90,2.30) -- (4.14,2.30);
    \draw[alertred, line width=1.15pt] (3.52-0.10,2.30-0.10) -- (3.52+0.10,2.30+0.10)
                                       (3.52-0.10,2.30+0.10) -- (3.52+0.10,2.30-0.10);
    \draw[black!22, densely dotted] (4.22,2.30) -- (5.38,2.30);
    \node[anchor=west, font=\scriptsize, text=teal!75!black] at (5.40,2.30) {Iter.~2: $5$ open, $(4,6)$, all taken};

    \draw[line width=1.5pt, accent, |-|] (2.90,1.72) -- (4.76,1.72);
    \draw[alertred, line width=1.15pt] (4.14-0.10,1.72-0.10) -- (4.14+0.10,1.72+0.10)
                                       (4.14-0.10,1.72+0.10) -- (4.14+0.10,1.72-0.10);
    \draw[black!22, densely dotted] (4.84,1.72) -- (5.38,1.72);
    \node[anchor=west, font=\scriptsize\bfseries, text=accent] at (5.40,1.72) {Iter.~3: $6$ open, $(4,7)$, wins};

    \node[font=\footnotesize\bfseries] at (4.825,-0.38) {(b) Two-sided widening of $\OpenCut(5)$ ($n=3$)};
  \end{scope}

  \begin{scope}[yshift=-0.95cm]
    \node[circle, fill=accent, inner sep=1.9pt] (l1) at (1.05,0) {};
    \node[right=4pt of l1, font=\scriptsize, inner sep=1pt] (t1) {stable key (closed)};

    \node[right=18pt of t1, circle, draw=alertred, thick, fill=white, inner sep=1.8pt] (l2) {};
    \node[right=4pt of l2, font=\scriptsize, inner sep=1pt] (t2) {late/open key ($\obj{Open}[k]=1$)};

    \node[right=18pt of t2, inner sep=0pt, minimum width=0.28cm, minimum height=0.22cm] (l3) {};
    \draw[alertred, line width=1.1pt] (l3.south west) -- (l3.north east) (l3.north west) -- (l3.south east);
    \node[right=4pt of l3, font=\scriptsize, inner sep=1pt] (t3) {endpoint found open};

    \node[right=18pt of t3, rounded corners=1.8pt, draw=accent!45, densely dotted, fill=accent!8, minimum width=0.34cm, minimum height=0.22cm, inner sep=0pt] (l4) {};
    \node[right=4pt of l4, font=\scriptsize, inner sep=1pt] (t4) {stable cut $[k^*_{\mathrm{lo}},k^*_{\mathrm{hi}}]$};
  \end{scope}
\end{tikzpicture}
\caption{Deferred matching with \OpenCut{}. (a)~With baseline key $0$, stable key $2$, and late key $k=1$, ticket $h=0$ sees $\obj{PubSnap}[1]=\bot$, writes $\obj{Open}[1]\gets 1$, widens $(0,1)$ to $(0,2)$, and claims $y=(1,1)$ (solid arrow). Ticket $h=1$ loses $y$, reads $\obj{Open}[1]=1$, lowers $k_{\mathrm{lo}}$ from $1$ to $0$, and claims $x=(2,1)$ (dashed arrow). (b)~Two-sided widening of $\OpenCut(5)$ inside the width-$3$ stable cut $[k^*_{\mathrm{lo}}(5),k^*_{\mathrm{hi}}(5)]=[4,7]$ from \cref{fig:ov-hist}(b), read top to bottom. Losing every element of an iteration guarantees that at least one endpoint is already open (crosses), widening $(k_{\mathrm{lo}},k_{\mathrm{hi}})$ without ever crossing the stable keys $4$ or $7$.}
\label{fig:ov-opencut}
\end{figure}
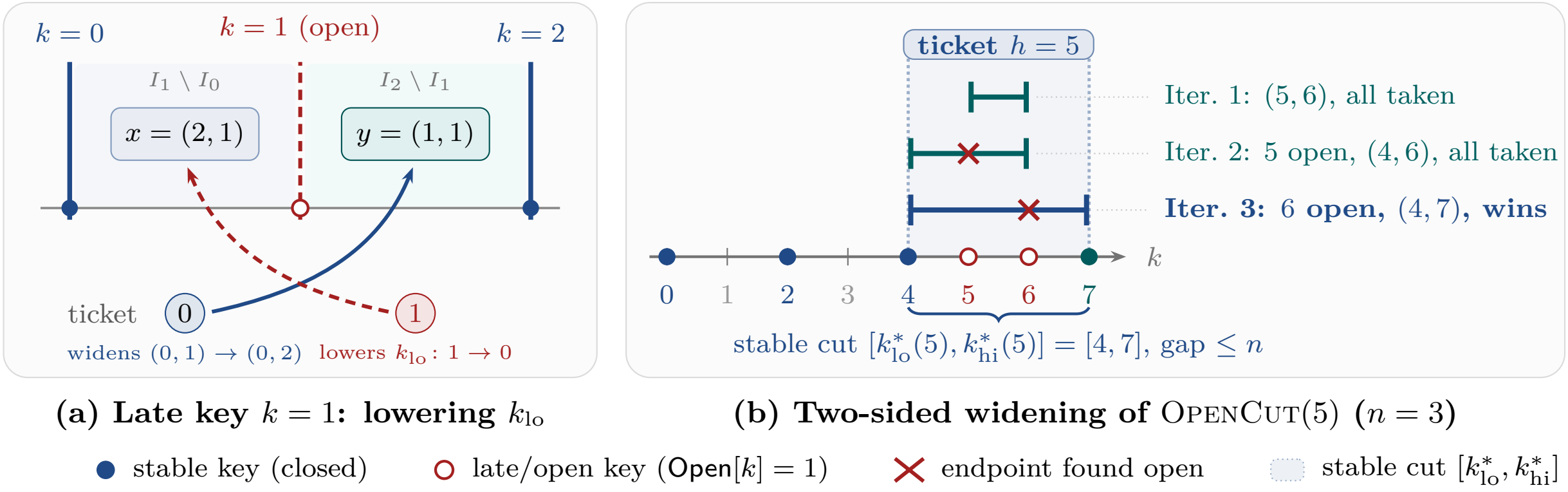

\Cref{fig:ov-opencut}(a) illustrates this race.
Suppose $p_2$ writes $x=(2,1)$, scans $I_1=\{x\}$, and pauses before writing $\obj{PubSnap}[1]$.
While $p_2$ is paused, $p_1$ writes $y=(1,1)$, scans $I_2=\{x,y\}$, writes $\obj{PubSnap}[2]$, and sets $\obj{MaxPub}=2$.
Next, ticket $h=0$ starts at $(k_{\mathrm{lo}},k_{\mathrm{hi}})=(0,1)$, sees $\obj{PubSnap}[1]=\bot$, and steps $k_{\mathrm{hi}}$ up from $1$ to $2$ so it can search $I_2\setminus I_0=\{x,y\}$.
Probing in lexicographic order, ticket $h=0$ tries $y=(1,1)$ first and wins $\obj{Claim}[y]$.
Suppose $p_2$ now resumes and writes the non-stable entry $\obj{PubSnap}[1]$ late, after which ticket $h=1$ arrives at $(1,2)$, probes $I_2\setminus I_1=\{y\}$, and loses $\obj{Claim}[y]$.
Now ticket $h=1$ must widen its window by stepping either $k_{\mathrm{lo}}$ down from $1$ to $0$ (to include $I_1\setminus I_0=\{x\}$) or $k_{\mathrm{hi}}$ up from $2$ to $3$ (to include $I_3\setminus I_2$).
Losing $\obj{Claim}[y]$ does not reveal who won $y$, and $\obj{MaxPub}$ stores only its current maximum rather than whether $k=1$ was stable.
Ticket $h=1$ therefore cannot tell from $\obj{PubSnap}[1]$ alone whether to lower $k_{\mathrm{lo}}$ to $0$ (as in \cref{fig:ov-opencut}(a)) or raise $k_{\mathrm{hi}}$ to $3$ (as in the symmetric case where key $2$ is late and ticket $h=2$ takes $y$).
Guessing the wrong direction could cross a boundary imposed by a stable key and violate prefix exhaustion.

\paragraph{Deferred matching with \OpenCut{}.}
When an earlier dequeuer skips past a missing histogram $\obj{PubSnap}[k]$, later dequeuers need a reliable way to see that key $k$ has already been bypassed.
We therefore read $\obj{PubSnap}[k]$ only through a helper $\Closed(k)$ (\cref{fig:ov-core-code}(b)), which returns key $k$'s histogram if it is still \emph{closed} (written and never bypassed), and otherwise marks key $k$ permanently \emph{open} and returns $\bot$.
To implement $\Closed(k)$, we treat baseline key $0$ as always closed (returning $\vec 0$) and attach one monotone bit $\obj{Open}[k]$ (initially $0$, only ever set to $1$) to each positive key $k$.
For $k\ge 1$, if $\Closed(k)$ reads $\obj{PubSnap}[k]=\bot$, it sets $\obj{Open}[k]\gets 1$ and returns $\bot$, keeping key $k$ open even after a delayed enqueuer writes $\obj{PubSnap}[k]$.
Otherwise it checks $\obj{Open}[k]$, returning $\bot$ if $\obj{Open}[k]=1$ and returning $\obj{PubSnap}[k]$ otherwise.

Using $\Closed$ in the outward search yields our matching subroutine $\OpenCut(h)$ (\cref{fig:ov-core-code}(b), formalized in \cref{alg:core}).
Starting from $(k_{\mathrm{lo}},k_{\mathrm{hi}})=(h,h+1)$, each iteration of the loop in $\OpenCut(h)$ calls $\Closed$ to step $k_{\mathrm{lo}}$ downward and $k_{\mathrm{hi}}$ upward past any open keys, obtaining two closed histograms $I_{k_{\mathrm{lo}}}$ and $I_{k_{\mathrm{hi}}}$.
It then probes every untried element $e\in I_{k_{\mathrm{hi}}}\setminus I_{k_{\mathrm{lo}}}$ in lexicographic order via $\obj{Claim}[e].\op{TAS}()$, returning $e$ as soon as it wins~$0$.
If every element in the current slice is already taken, $\OpenCut(h)$ proceeds to the next iteration of the loop and re-checks $\Closed(k_{\mathrm{lo}})$ and $\Closed(k_{\mathrm{hi}})$ to widen past whichever endpoint has been opened.
In the race of \cref{fig:ov-opencut}(a), ticket $h=0$ sets $\obj{Open}[1]\gets 1$ inside $\Closed(1)$ before stepping $k_{\mathrm{hi}}$ to $2$ and claiming $y$.
When ticket $h=1$ checks $\Closed(1)$ (either right away, or when re-checking in the second iteration after losing $y$ if the two calls overlapped), it sees $\obj{Open}[1]=1$, steps $k_{\mathrm{lo}}$ down from $1$ to $0$, and claims $x$.

\paragraph{Why \OpenCut{} is safe and wait-free.}
To verify safety (prefix exhaustion), we show that no stable key $K\in\Kst$ is ever marked open (\cref{lem:opencut}), trapping every call $\OpenCut(h)$ inside its surrounding stable cut $[k^*_{\mathrm{lo}}(h),k^*_{\mathrm{hi}}(h)]$.
Because $\obj{MaxPub}$ already reached at least $h+1$ before $\OpenCut(h)$ began, both endpoints $k^*_{\mathrm{lo}}(h)$ and $k^*_{\mathrm{hi}}(h)$ are already fixed and have written $\obj{PubSnap}$ entries (with baseline key~$0$ always closed).
Suppose for contradiction that some call ever marks a stable key open, and consider the very first write $\obj{Open}[K]\gets 1$ to a stable key $K\in\Kst$, performed by some call $\OpenCut(h')$ after reading $\obj{PubSnap}[K]=\bot$.
Until that write, both surrounding endpoints $k^*_{\mathrm{lo}}(h')$ and $k^*_{\mathrm{hi}}(h')$ remain closed.
Because $\OpenCut(h')$ steps $k_{\mathrm{lo}}$ downward and $k_{\mathrm{hi}}$ upward one key at a time only past open keys, it cannot step past either endpoint.
Since no stable key lies strictly between $k^*_{\mathrm{lo}}(h')$ and $k^*_{\mathrm{hi}}(h')$, the key $K$ must equal one of those two endpoints, contradicting $\obj{PubSnap}[K]=\bot$.
No stable key is therefore ever opened, so every call $\OpenCut(h)$ stays inside $[k^*_{\mathrm{lo}}(h),k^*_{\mathrm{hi}}(h)]$ and satisfies prefix exhaustion.

To see why $\OpenCut(h)$ is wait-free and runs in $O(n)$ steps, we show that every iteration in which $\OpenCut(h)$ loses all its test-and-set probes strictly increases the window width $k_{\mathrm{hi}}-k_{\mathrm{lo}}$ in the next iteration (\cref{fig:ov-opencut}(b)).
Suppose an iteration on $(k_{\mathrm{lo}},k_{\mathrm{hi}})$ probes all $m=k_{\mathrm{hi}}-k_{\mathrm{lo}}$ elements in $I_{k_{\mathrm{hi}}}\setminus I_{k_{\mathrm{lo}}}$ and loses $\obj{Claim}[e].\op{TAS}()$ on every one.
Each of those $m$ elements was claimed by a distinct earlier call, yet aside from ticket $h$ itself, only $m-1$ other tickets lie in $[k_{\mathrm{lo}},k_{\mathrm{hi}})$.
By the pigeonhole principle, at least one winning call $w$ held a ticket outside $[k_{\mathrm{lo}},k_{\mathrm{hi}})$.
To reach an element inside $I_{k_{\mathrm{hi}}}\setminus I_{k_{\mathrm{lo}}}$, call $w$ had to widen its own window across $k_{\mathrm{lo}}$ or $k_{\mathrm{hi}}$, which is possible only after $\obj{Open}[k_{\mathrm{lo}}]=1$ or $\obj{Open}[k_{\mathrm{hi}}]=1$ already held, before $w$ won its test-and-set bit.
When $\OpenCut(h)$ begins the next iteration and re-checks $\Closed(k_{\mathrm{lo}})$ and $\Closed(k_{\mathrm{hi}})$, at least one endpoint is guaranteed to be open, strictly widening $k_{\mathrm{hi}}-k_{\mathrm{lo}}$.
Because the bounded-gaps property of published histograms keeps $k^*_{\mathrm{hi}}(h)-k^*_{\mathrm{lo}}(h)\le n$ and each element is probed at most once, $\OpenCut(h)$ finishes in at most $n$ iterations, performing at most $n$ test-and-set calls and $O(n)$ steps overall.

\subsection{Handling empty queues}\label{sec:ov-simple}

So far, \cref{sec:ov-core} has established the core of our queue construction.
The register-only \Publish{} procedure records enqueued elements as nested, hole-free histograms whose consecutive stable keys differ by at most~$n$, and the matching subroutine $\OpenCut(h)$ takes any ticket $h$ with $\obj{MaxPub}\ge h+1$ and claims a unique element inside its surrounding stable cut in $O(n)$ steps, enforcing prefix exhaustion.
The only remaining limitation is our temporary assumption that the queue never runs empty.
In this subsection, we remove that assumption by pairing our core with a readable ticket counter and repairing overshot tickets with tagged dummy entries, completing the description of our simple queue.

\paragraph{Dispensing tickets and overshooting.}
To dispense tickets, our simple queue (\cref{alg:simple}) adds an $O(n)$-step \emph{readable fetch-and-increment} counter $\obj{Head}$ (implemented from registers and test-and-set bits in \cref{sec:fai}), where $\obj{Head}.\FAI()$ returns and increments the counter starting from~$0$, and $\obj{Head}.\op{Read}()$ returns its current value without modifying it.
Before drawing a ticket, a dequeuer first checks whether the queue appears empty:
\[
h_{\mathrm{pre}}\gets\obj{Head}.\op{Read}(); \qquad M_{\mathrm{pre}}\gets\obj{MaxPub}.\op{ReadMax}(); \qquad \text{\textbf{if} }h_{\mathrm{pre}}\ge M_{\mathrm{pre}}\text{ \textbf{then return} }\EMPTY.
\]
Only if this check passes ($h_{\mathrm{pre}}<M_{\mathrm{pre}}$) does the dequeuer call $h\gets\obj{Head}.\FAI()$ to draw a ticket.
Notice that the order of the two reads in the emptiness check is essential.
Because $\obj{Head}$ never decreases, reading $\obj{Head}$ first and observing $h_{\mathrm{pre}}\ge M_{\mathrm{pre}}$ certifies that at the instant of $\obj{MaxPub}.\op{ReadMax}()$, at least $M_{\mathrm{pre}}$ tickets had already been drawn, so all $M_{\mathrm{pre}}$ published elements were already accounted for.
Reading $\obj{MaxPub}$ before $\obj{Head}$ would be unsafe, since new elements could be published and dequeued between the two reads, letting $\obj{Head}$ overtake the stale $\obj{MaxPub}$ value even while the queue remained nonempty.

Because $\obj{Head}$ and $\obj{MaxPub}$ are separate objects, a dequeuer cannot test $\obj{Head}<\obj{MaxPub}$ and increment $\obj{Head}$ atomically.
Suppose a single element $x$ has been published ($\obj{Head}=0$, $\obj{MaxPub}=1$).
Two concurrent dequeuers $p_1$ and $p_2$ can both pass the emptiness check $0<1$, after which $p_1$ draws ticket $h=0$ and $p_2$ \emph{overshoots}, drawing ticket $h=1$ while $\obj{MaxPub}$ is still~$1$.
Process $p_2$ cannot undo its $\FAI()$ call, since later dequeuers will draw tickets $2,3,\dots$, and abandoning ticket $h=1$ would leave a gap in the ticket sequence that breaks prefix exhaustion on every future prefix $I_K$ with $K\ge 2$.
Yet $p_2$ cannot invoke $\OpenCut(1)$ either until $\obj{MaxPub}$ reaches at least~$2$.

\paragraph{Repairing overshooting with dummy entries.}
To repair an overshoot without leaving a gap in the ticket sequence, an overshooting dequeuer pads the histogram with dummy entries until enough cells exist for its ticket.
We tag every entry in $\obj{ItemData}$ as either $(\REAL,v)$ (published by $\Enq(v)$) or $(\DUMMY,g)$, where $g$ records the ticket of the overshooting dequeuer that created it.
Right after drawing ticket $h$, the dequeuer reads $\obj{MaxPub}$.
If $\obj{MaxPub}\le h$, it has overshot, so it repeatedly calls $\Publish((\DUMMY,h))$ until $\obj{MaxPub}>h$.
Because each dummy adds a new cell to the caller's column beyond what $\obj{MaxPub}$ already counted, every dummy raises $\obj{MaxPub}$ by at least~$1$.

Even after padding, the overshooting dequeuer must still run $\OpenCut(h)$ rather than immediately returning \EMPTY{}.
A concurrent real enqueue $\Enq(y)$ can join the same jump of $\obj{MaxPub}$ as the padding dummy.
In our example where $p_2$ drew ticket $h=1$ at $\obj{MaxPub}=1$, if another process adds $y$ just before $p_2$ publishes $(\DUMMY,1)$, then $\obj{MaxPub}$ can jump directly from $1$ to $3$, placing both $y$ and $(\DUMMY,1)$ in $I_3\setminus I_1$.
Ticket $1$ (held by $p_2$) and ticket $2$ (drawn by the next dequeuer) then both search $I_3\setminus I_1$.
If ticket $2$ claims $(\DUMMY,1)$, then $p_2$ must claim and return $y$ so that $y$ is not lost.

Every dequeuer therefore inspects the tag of the cell returned by $\OpenCut(h)$ and returns $v$ if it claimed $(\REAL,v)$.
If it instead claimed a dummy $(\DUMMY,g)$, it may return \EMPTY{} only if the queue was genuinely empty at some point during its own call, rather than merely picking up an old dummy left behind earlier.
To tell the difference, each \Deq{} remembers the first ticket $h_{\mathrm{first}}$ it drew and whether its current attempt had to pad.
On claiming $(\DUMMY,g)$, the dequeuer returns \EMPTY{} if it padded in this attempt (its own read $\obj{MaxPub}\le h$ already witnessed emptiness) or if $g>h_{\mathrm{first}}$ (a \emph{fresh} dummy).
Seeing $g>h_{\mathrm{first}}$ guarantees that the dummy's creator drew ticket $g$ after this \Deq{} started and then observed $\obj{MaxPub}\le g$ before publishing the dummy, witnessing emptiness inside this call.
Otherwise, when $g\le h_{\mathrm{first}}$ and the caller did not pad, the dummy is \emph{stale}, so the dequeuer loops back to the emptiness check and tries again.
Accepting fresh dummies also prevents livelock at $n=3$, where two processes could otherwise keep enqueuing one element and overshooting together, feeding new dummies to a third dequeuer forever.

\subsection{Step complexity and correctness}\label{sec:ov-correctness}

With the simple queue completely specified (\cref{sec:ov-core,sec:ov-simple}), we now analyze its step complexity and prove its correctness.
We first show that every operation is wait-free and finishes in $O(n)$ steps for \Enq{} and $O(n^2)$ steps for \Deq{}, which already places the FIFO queue in Common2.
We then explain why the same algorithm carries over verbatim to unbounded concurrency (\cref{thm:uc}), and conclude by proving linearizability via a unified ticket lemma that will also prove linearizability for our optimal $O(n)$-step queue in \cref{sec:ov-optimal}.

\paragraph{Wait-freedom in $O(n^2)$ steps.}
An \Enq{} performs a single \Publish{}, taking $O(n)$ steps with $O(n)$-step snapshots (\cref{sec:ov-core}).
Similarly, one attempt of \Deq{} without padding performs an emptiness check, one $\obj{Head}.\FAI()$, one $\obj{MaxPub}$ read, and one call to $\OpenCut(h)$, taking $O(n)$ steps in total by our analysis of \OpenCut{} in \cref{sec:ov-core}.
Proving that \Deq{} is wait-free in $O(n^2)$ steps therefore reduces to bounding the two loops introduced in \cref{sec:ov-simple}, showing that an overshooting attempt publishes at most $n-1$ padding dummies and that a \Deq{} retries on at most $n-1$ stale dummies (\cref{lem:padding,lem:retry}).

\medskip\noindent\emph{At most $n-1$ padding dummies.}
Suppose a \Deq{} attempt passes the emptiness check ($h_{\mathrm{pre}}<M_{\mathrm{pre}}$), draws ticket $h$, and immediately reads $\obj{MaxPub}=M_1\le h$.
Because $\obj{MaxPub}$ never decreases, we have $M_1\ge M_{\mathrm{pre}}>h_{\mathrm{pre}}\ge 0$, so $M_1\ge 1$.
Now consider the $h-M_1+2$ tickets in the range $\{M_1-1,M_1,\dots,h\}$, all of which were drawn while $\obj{MaxPub}\le M_1$.
No process can draw two tickets $i_1<i_2$ from this range.
Indeed, after drawing $i_1$, the counter $\obj{Head}$ is already at least $i_1+1\ge M_1$, so before drawing $i_2$ that process's emptiness check would observe $h_{\mathrm{pre}}\ge M_1$ and $M_{\mathrm{pre}}\le M_1$, causing it to return \EMPTY{} instead of calling $\obj{Head}.\FAI()$.
All $h-M_1+2$ tickets therefore belong to distinct processes, so $h-M_1+2\le n$, or equivalently $h+1-M_1\le n-1$.
Because each dummy raises $\obj{MaxPub}$ by at least~$1$ (\cref{sec:ov-simple}), at most $n-1$ dummies suffice to push $\obj{MaxPub}>h$.
Moreover, padding executes at most once during any \Deq{}, since an attempt that pads always returns afterward.

\medskip\noindent\emph{At most $n-1$ stale-dummy retries.}
Suppose a \Deq{} call $D$ claims $R$ stale dummies $e_1,\dots,e_R$ before finishing.
Each stale dummy $e_r$, tagged $(\DUMMY,g_r)$, was published by some creator process $q_r$ immediately after $q_r$'s last $\obj{MaxPub}$ read before publishing $e_r$, which occurred at some time $\tau_r$ and returned a stable key $M_r\le g_r$ (with $M_r\ge 1$ because $q_r$ passed the emptiness check).
Because $e_r$ is stale ($g_r\le h_{\mathrm{first}}$) and $D$'s first attempt retried rather than padded (so $D$ did not itself publish a dummy tagged $h_{\mathrm{first}}$), we have $1\le M_r\le g_r<h_{\mathrm{first}}$.
Pick the latest of these read times $\tau_{r^*}$ and let $K=M_{r^*}\in\Kst$ be the corresponding stable key.

We now locate all $R$ stale dummies relative to histogram $I_K$.
First, every ticket drawn by $D$ is at least $h_{\mathrm{first}}>K$, so by prefix exhaustion (\cref{sec:ov-core}) every cell $e_r$ claimed by $D$ must lie outside $I_K$.
Second, every earlier \Publish{} by creator $q_r$ finished before time $\tau_r\le\tau_{r^*}$, while $\obj{MaxPub}\le K$ still held, so every cell below $e_r$ in column $q_r$ already lies inside $I_K$.
Together, these two facts place all $R$ distinct dummies $e_1,\dots,e_R$ in the single layer immediately above histogram $I_K$ (each at height $S^*_K[q_r]+1$ in column $q_r$), forcing their creators $q_1,\dots,q_R$ to be pairwise distinct processes.
To tighten $R\le n$ to $R\le n-1$, let $K_1$ be the next stable key after $K$ (which exists because $D$ later observes $\obj{MaxPub}>h_{\mathrm{first}}>K$).
By the bounded-gaps property of published histograms (\cref{sec:ov-core}), all $K_1-K$ cells of $I_{K_1}\setminus I_K$ also sit in that same layer immediately above $I_K$ (at most one per column).
Any cell of $I_{K_1}\setminus I_K$ claimed by $D$ must be claimed by a ticket of $D$ strictly between $K$ and $K_1$ (by prefix exhaustion on $K_1$), and only $K_1-K-1$ such tickets exist.
At least one cell of $I_{K_1}\setminus I_K$ is therefore not among $\{e_1,\dots,e_R\}$, so its creator is yet another process, giving $R+1\le n$ distinct processes and at most $n$ attempts in total.

\medskip\noindent\emph{Total step complexity and Common2 membership.}
Because \Deq{} performs at most $n$ attempts of $O(n)$ steps each, plus at most one padding pass of $n-1$ calls to \Publish{} ($O(n^2)$ steps), our simple queue takes $O(n)$ steps for \Enq{} and $O(n^2)$ steps for \Deq{} (\cref{thm:simple}).
Replacing every test-and-set bit by a binary-tree two-process consensus tournament~\cite{AGTV1992,AWW1993} already places the FIFO queue in Common2.

\paragraph{Unbounded concurrency.}
In the unbounded-concurrency model~\cite{GMT2001}, infinitely many processes $p_1,p_2,\dots$ may participate over time with no bound $n$ known in advance, ruling out fixed-size process arrays, $n$-bounded contention windows, and balanced depth-$\log n$ tournaments.
Afek, Gafni and Morrison~\cite{AGM2007} posed the Common2 queue question in this model hoping that removing the finite bound $n$ would make an impossibility proof easier.
Yet none of \Publish{}, \OpenCut{}, or the simple \Deq{} ever mentions $n$, because \OpenCut{} widens its window dynamically and dummies are tagged by ticket number rather than stored in an $n$-element array.
Instantiating $\obj{EnqCount}$ and $\obj{MaxPub}$ with unbounded-concurrency register snapshots~\cite{GMT2001,AMW2011}, $\obj{Head}$ with an $n$-free variant of our readable fetch-and-increment (\cref{sec:fai}), and each $\obj{Claim}[e]$ with a gated two-process consensus tournament~\cite{AGTV1992,AWW1993} on an infinite unbalanced tree with finite paths to the root (\cref{app:uc}) therefore runs the same code under unbounded concurrency (the fetch-and-add and test-and-set objects of~\cite{AGM2007} also suffice).

Even when infinitely many processes arrive during an execution, wait-freedom holds because every loop in \Deq{} is already bounded by values returned to the operation itself.
An overshooting attempt drawing ticket $h$ and reading $\obj{MaxPub}=M_1\le h$ publishes at most $h+1-M_1$ padding dummies, since each dummy raises $\obj{MaxPub}$ by at least~$1$.
A call to $\OpenCut(h)$ starting after $\obj{MaxPub}=M\ge h+1$ never crosses keys $0$ or $M$ and strictly widens whenever all probes fail, running at most $M$ iterations.
Finally, a \Deq{} with first ticket $h_{\mathrm{first}}$ retries on at most $h_{\mathrm{first}}$ stale dummies, because their pairwise distinct creators drew distinct tickets in $\{0,\dots,h_{\mathrm{first}}-1\}$.
Linearizability transfers from the fixed-$n$ proof below because every finite prefix involves finitely many processes, while replacing $n$ by the total contention $k$ in the counting arguments above bounds \Enq{} by $5$ and \Deq{} by $O(k^2)$ sub-object operations (\cref{thm:uc}).

\paragraph{Proving linearizability.}
Both the simple queue and the optimal $O(n)$-step queue of \cref{sec:ov-optimal} obtain linearizability from a single \emph{ticket lemma} (\cref{lem:tickets}).
By wait-freedom and composability of linearizability (\cref{lem:compose}), it suffices to linearize any complete execution in which $\obj{EnqCount}$, $\obj{MaxPub}$, and the ticket dispenser act atomically.
Suppose $H$ tickets $0,\dots,H-1$ are drawn at times $\theta_0<\dots<\theta_{H-1}$, claiming pairwise distinct entries $e_0,\dots,e_{H-1}$.

We order all published entries (both real elements and dummies) into a single list $u_0,u_1,\dots$, calling $j$ the \emph{rank} of $u_j$.
Claimed entries come first in ticket order ($u_j=e_j$ for $0\le j<H$), followed by unclaimed entries sorted by the first stable key $\sigma(e)$ whose histogram contains $e$.
Because prefix exhaustion (\cref{sec:ov-core}) packs tickets $0,\dots,K-1$ into $I_K$ for every stable key $K$, every stable histogram $I_K$ is an exact prefix $\{u_0,\dots,u_{K-1}\}$ of this list, so each entry $u_j$ first enters a stable histogram at $\sigma(u_j)=k^*_{\mathrm{hi}}(j)$ (the least stable key above $j$).

Each operation linearizes at a concrete event strictly inside its execution interval, breaking ties by rank $j$ with \Enq{} before \Deq{}:
\begin{itemize}
\item \defn{Enqueue.}
The \Enq{} of a real element $u_j$ linearizes at $t_{k^*_{\mathrm{hi}}(j)}$, the first time $\obj{MaxPub}$ reaches a stable histogram containing $u_j$ (after its $\obj{EnqCount}$ update and before it returns).

\item \defn{Item-returning dequeue.}
A \Deq{} returning real element $e_j$ linearizes at $\max(\theta_j,t_{k^*_{\mathrm{hi}}(j)})$, once it has drawn ticket $j$ and $\obj{MaxPub}$ has passed $j$ (before $\OpenCut(j)$ begins).

\item \defn{Empty dequeue.}
An \EMPTY{} dequeue $D$ linearizes at a \emph{witness event} $\tau(D)$ strictly inside $D$ (changing neither $\obj{MaxPub}$ nor the ticket count) where $\obj{MaxPub}$ is at most the number of tickets already drawn.
In the simple queue, $\tau(D)$ is whichever $\obj{MaxPub}$ read certified emptiness in \cref{sec:ov-simple} (its emptiness-check read, its $\obj{MaxPub}$ read after drawing a ticket if it padded, or the fresh dummy creator's pre-padding read).
\end{itemize}

Because both $t_{k^*_{\mathrm{hi}}(j)}$ and $\theta_j$ are nondecreasing in $j$, all \Enq{} and item-returning \Deq{} operations appear in rank order, with each \Deq{} after its matching \Enq{} (and dummies omitted from the abstract queue).
At any \EMPTY{} witness $\tau(D)$, every real element $e$ whose \Enq{} linearized before $\tau(D)$ belonged to a stable histogram $I_{\sigma(e)}$ reached before $\tau(D)$, so at least $\sigma(e)$ tickets had already been drawn before $\tau(D)$.
By prefix exhaustion, those $\sigma(e)$ tickets claim all of $I_{\sigma(e)}$, so $e$'s matching \Deq{} also linearized before $\tau(D)$ and the queue is empty at $D$.

\medskip\noindent\emph{Future-dependence in tie-breaking.}
Every operation's timestamp is a concrete event inside its execution interval, and each \Enq{}'s timestamp $t_{\sigma(e)}$ is fixed as soon as its element first enters a stable histogram.
Future dequeues enter the linearization only to break ties among concurrent \Enq{} operations that first stabilize at the same key $K$ and thus share timestamp $t_K$ (for example, $x$ and $y$ both stabilizing at $t_2$ in \cref{fig:ov-opencut}(a)).
By the impossibility of strong linearizability~\cite{ACE2024,ACE2025} and \cref{thm:limits}(b), which rules out strong linearizability from some point on, some dependence on future dequeues is provably unavoidable for $n\ge 3$.

\subsection{Optimal step complexity and lower bounds}\label{sec:ov-optimal}

Finally, we explain how we remove the quadratic overhead on \Deq{} to achieve $O(n)$ steps per operation (\cref{thm:main}).
We then summarize the lower bounds showing that linear step complexity, unbounded single-use space, and deferred ordering of concurrent enqueues are inherent to the model.

\paragraph{Eliminating overshooting with bounded fetch-and-increment.}
In the simple queue, \Publish{} and \OpenCut{} already take $O(n)$ steps, and the $O(n^2)$ bound on \Deq{} comes entirely from overshooting between $\obj{Head}$ and $\obj{MaxPub}$, which forces dummy padding and stale-dummy retries.
To eliminate overshooting, we fuse $\obj{Head}$ and $\obj{MaxPub}$ into a single linearizable \emph{bounded fetch-and-increment} (BFI) object storing two integers $(H,T)$ with $0\le H\le T$, initially $(0,0)$.
Calling $\op{Grow}(t)$ sets $T\gets\max(T,t)$, calling $\op{ReadTail}()$ returns $T$, and calling $\DecHead()$ returns \EMPTY{} if $H=T$ and otherwise returns $H$ and increments $H$.

Given an $O(n)$-step BFI object $\obj{B}$, using its tail $T$ as $\obj{MaxPub}$ (so \Publish{} calls $\obj{B}.\op{Grow}(k)$ instead of $\obj{MaxPub}.\op{MaxWrite}(k)$) collapses \Deq{} to three lines:
\begin{align*}
&h\gets\obj{B}.\DecHead(); \qquad \text{\textbf{if} } h=\EMPTY \text{ \textbf{then return} } \EMPTY\\
&e\gets\OpenCut(h)\\
&\text{\textbf{return} } \obj{ItemData}[e].
\end{align*}
Because $\DecHead()$ never returns a ticket $h\ge T$, every returned ticket already satisfies $\obj{MaxPub}\ge h+1$, eliminating dummy entries and retries.
Moreover, every \EMPTY{} call executes when $H=T$ without modifying either counter, serving directly as its own witness $\tau(D)$ in the ticket lemma (\cref{sec:ov-correctness}).
Every \Enq{} and \Deq{} therefore takes $O(n)$ steps (\cref{thm:main}), and because no dummy entries are ever published, ticket $h$ is directly the dequeue's index (the number of earlier item-returning \Deq{} operations).

\medskip\noindent\emph{Implementing BFI in $O(n)$ steps.}
Unlike a plain counter, $\DecHead()$ must be able to return \EMPTY{} when $H$ catches up to $T$ without letting concurrent callers on higher slots leave holes below them.
Our $O(n)$-step BFI construction (\cref{sec:optimal}) resolves candidate tickets (called \emph{slots}) in \emph{epochs}, using one global test-and-set bit per slot so each slot is returned at most once across all epochs.
Inside an epoch, a caller obtaining slot $k$ forces unresolved lower slots below $\min(k,T)$ before claiming slot $k$ when $T>k$, or seals the epoch and returns \EMPTY{} when $T\le k$ (unless a higher caller already forced slot $k$).
When an epoch seals, every remaining unresolved slot is held by one of the $n$ processes, so the boundary window carried into the next epoch has width at most $n$.
Each $\DecHead()$ runs in at most two consecutive epochs, and if the second epoch also seals before it wins a slot, that epoch's sealing tail read occurred strictly inside the call and certifies \EMPTY{}.

To avoid rescanning from slot~$0$ in each new epoch, callers first scan an $O(n)$-wide boundary region via per-slot test-and-set bits and then skip directly past it using a per-epoch \emph{jumpable counter} that supports $\FAI()$ together with $\op{JumpTo}(m)$ (advancing the counter to at least $m$).
Epoch~$0$ starts at slot~$0$ with no boundary and instead draws slots from our $O(n)$-step readable fetch-and-increment counter (the same counter used for $\obj{Head}$ in the simple queue).
Both counters reuse the published-histogram machinery of \cref{sec:ov-core}.
The readable counter clamps each $\FAI()$ to a recent histogram sum and scans downward across at most $n$ test-and-set bits, while the jumpable counter pairs published histograms with a lower-bounded variant of \OpenCut{} so that each $\op{JumpTo}(m)$ imposes a lower bound $m$ on subsequent increments.

\paragraph{Lower bounds and limits on early ordering.}
Our lower bounds in \cref{sec:limits} show that the main trade-offs in our construction are inherent.
From any historyless base objects (including registers, test-and-set bits, and swap objects), every deterministic solo-terminating FIFO queue requires at least $n-1$ steps for some \Deq{} (\cref{prop:optimal}).
Pre-filling the queue with $N=n\cdot 2^{n-2}+1$ elements keeps subsequent dequeues from emptying it, making them behave like a restricted-use fetch-and-increment counter to which the bounded perturbation method~\cite{AACH2016} applies.
Similarly, an $m$-round valency argument at occupancy at most~$1$ shows that any lock-free queue, stack, or bag built from registers and single-change objects must modify at least $m$ such objects (\cref{prop:space}), so bounded space requires reusable primitives such as resettable test-and-set bits.

On the enqueue side, an \emph{indexed queue} whose \Enq{} returns its position has consensus number exactly~$3$ (\cref{thm:limits}(a)).
Three processes solve consensus by announcing their inputs and enqueuing their identifiers.
The process receiving index~$0$ decides its own input, while each loser sets a flag before calling \Deq{} and either dequeues the winner directly or identifies the winner by elimination once it sees the other loser's flag.
A valency argument rules out four processes.
More broadly, for $n\ge 3$, every lock-free queue from registers, test-and-set bits, swap, and fetch-and-increment admits an infinite enqueue-only execution in which no finite prefix fixes what a solo \Deq{} returns (\cref{thm:limits}(b)).
Otherwise, K\"onig's lemma would yield a uniform bound on the number of events before the front element is fixed, letting a three-process valency argument~\cite{Herlihy1991} reach a critical configuration where two processes' next steps commute, overwrite, or leave memory unchanged.
In particular, no such queue is strongly linearizable, or even strongly linearizable from some point on.

\section{Model and building blocks}\label{sec:model}

This section fixes standard definitions and recalls two known building blocks; a reader familiar with linearizable shared-memory objects may skim it for notation and the unit-bracket lemma (\cref{lem:bracket}).

\paragraph{Processes, base objects, and linearizability.}
There are $n\ge 2$ asynchronous, sequential, deterministic processes $p_1,\dots,p_n$ (abbreviated $1,\dots,n$) communicating via atomic base objects under an adversarial crash scheduler.
A \emph{register} supports \op{Read} and \op{Write} (single-writer or multi-writer); a \emph{monotone bit} starts at $0$ and supports \op{Read} and writes of~$1$ ($b\gets 1$); a \emph{test-and-set bit} starts at $0$, supports one operation \op{TAS} that returns its old value and sets it to $1$, and is never read or reset.
Registers hold integers and finite data structures of unbounded size, and fresh base objects (initialized to any state of the algorithm's choice, when the type allows it) are available in countable supply; a \emph{step} is one base-object operation and local computation is free.
We write $o_1\rt o_2$ if $o_1$ returns before $o_2$ is invoked.
A finite execution's history is \emph{linearizable}~\cite{HW1990} if completing some pending operations and discarding the rest admits a legal sequential order extending $\rt$; an implementation is \emph{wait-free} if every operation of a process taking steps terminates, and \emph{lock-free} if infinitely many operations complete in every infinite execution.
The sequential \emph{FIFO queue} stores a sequence over $\{0,1\}^*$ (initially empty), with $\Enq(v)$ appending $v$ (returning \OK{}, keeping duplicates separate) and $\Deq()$ popping the head (or returning \EMPTY{}).

\paragraph{Vector notation.}
Let $\N=\{0,1,2,\dots\}$.
For $S\in\N^n$, put $|S|=\sum_{q=1}^n S[q]$ and $\items(S)=\{(q,c):1\le q\le n,\ 1\le c\le S[q]\}$, so $|\items(S)|=|S|$, with componentwise order $\le$ on vectors and lexicographic order on pairs $(q,c)$.
Note that $S\le S'$ implies $\items(S)\subseteq\items(S')$ and $|\items(S')\setminus\items(S)|=|S'|-|S|$ (so $S\le S'$ and $|S|=|S'|$ imply $S=S'$).

\subsection{Atomic executions and composition}\label{sec:compose}

Our algorithms use linearizable sub-objects (snapshots, max registers, fetch-and-increment objects) and we analyze them in \emph{atomic executions}, where each operation on a sub-object is a single atomic event obeying its sequential specification.
Event positions serve as times.
Algorithms may include assertions; a process whose assertion fails halts, and we always prove that no assertion fails.
The next fact is the standard substitution property of linearizable objects, i.e., linearizability implies observational refinement~\cite{FORY2010}, combined with locality~\cite[Theorem~1]{HW1990}; since we also need it for finite executions with pending operations and for step counts, \cref{app:compose} gives a self-contained proof.

\begin{fact}\label{lem:compose}
Let $\mathcal{A}'$ arise from $\mathcal{A}$ by replacing each sub-object $O_\lambda$ with a linearizable implementation, using disjoint base objects and disjoint local variables, such that every completed sub-object operation takes at least one step.
If every atomic execution of $\mathcal{A}$ is assertion-free and linearizable, then so is every execution of $\mathcal{A}'$.
Any upper bound on the number of sub-object operations and base-object steps of each kind per high-level operation in atomic executions of $\mathcal{A}$ also transfers to $\mathcal{A}'$.
\end{fact}

We apply \cref{lem:compose} one abstraction layer at a time.
Extending a finite atomic execution by running pending operations solo to completion yields a complete atomic execution whose history extends the original history only by responses.
Whenever all operations terminate in atomic executions, it therefore suffices to prove linearizability for \emph{complete} atomic executions.

\subsection{Snapshots, max registers, and the unit-bracket lemma}\label{sec:blocks}

\paragraph{Single-writer snapshots.}
A \emph{single-writer snapshot} stores a vector in $\N^n$, initially $\vec 0$.
$\op{Update}(p,v)$, called only by $p$, sets entry $p$ to $v$, and $\op{Scan}()$ returns the current vector.
We treat the snapshot as a black box costing $\cU$ steps per \op{Update} and $\cS$ steps per \op{Scan}.
Inoue, Masuzawa, Chen and Tokura~\cite{ICMT1994} implement it from multi-writer registers with $\cU,\cS=O(n)$.
With single-writer registers only, Afek et al.~\cite{AADGMS1993} achieve $\cU,\cS=O(n^2)$ and Attiya and Rachman~\cite{AR1998} achieve $\cU,\cS=O(n\log n)$.
In all our algorithms, every process increases its own snapshot entry by $1$ at a time, so scanned vectors are totally ordered by $\le$ and uniquely determined by their sums.

\paragraph{Max registers.}
A \emph{max register} stores $x\in\N$ (initially $0$), supporting $\op{MaxWrite}(v)$ ($x\gets\max(x,v)$) and $\op{ReadMax}()$ (returning $x$).
In the folklore implementation from single-writer registers $R[1..n]$ (initially $0$, with local cache $\var{mine}$), $\op{MaxWrite}(v)$ by $p$ reads $R[q]$ for all $q\ne p$, sets $u\gets\max(\{v,\var{mine}\}\cup\{R[q]:q\ne p\})$, writes $R[p]\gets u$, and updates $\var{mine}\gets u$; $\op{ReadMax}()$ reads $R[1..n]$ and returns their maximum.

\begin{fact}\label{lem:maxreg}
This implementation is a linearizable max register in which both $\op{MaxWrite}$ and $\op{ReadMax}$ take $n$ steps (\cref{app:maxreg}).
\end{fact}

\paragraph{Stable keys and the unit-bracket lemma.}
Three constructions in this paper---the readable fetch-and-increment (\cref{sec:fai}), published prefixes (\cref{sec:core}), and the jumpable counter (\cref{app:jump})---pair a monotone snapshot $\obj{C}$ (whose entries increase by $1$ per \op{Update}) with a max register $\obj{R}$ that records only snapshot sums.
In any such pairing, we write $S^*_k$ for the unique scanned vector of sum $k$ (with $S^*_0=\vec 0$), call a positive value $m$ held by $\obj{R}$ at some instant \emph{stable}, and let $t_m$ be the \emph{first} time $\obj{R}$ holds $m$ (the first max-write of $m$ while $\obj{R}<m$).
The following elementary bound ensures that consecutive stable values of $\obj{R}$ differ by at most $1$ in each coordinate, hence by at most $n$ in sum.

\begin{lemma}[Unit bracket]\label{lem:bracket}
Let an atomic snapshot $\obj{C}$ and an atomic max register $\obj{R}$ be used as above: every process increases its entry of $\obj{C}$ by $1$ at a time; between any two of its \op{Update} operations it scans $\obj{C}$, obtaining some $S$, and then ensures that $\obj{R}$ holds at least $|S|$ (either by max-writing $|S|$ or by reading a value at least $|S|$); and every value max-written to $\obj{R}$ is the sum of some scanned vector.
Then any \op{Scan} returning $S$ while $\obj{R}$ holds $m$ satisfies $S[q]\le S^*_m[q]+1$ for every $q$.
\end{lemma}

\begin{proof}
Suppose $S[q]\ge S^*_m[q]+2$ for some $q$, and set $d=S[q]-1\ge 1$.
Between its $d$-th and $(d+1)$-st \op{Update}, process $q$ scanned a vector $S'$ with $S'[q]=d$ and ensured $\obj{R}\ge |S'|$.
Because $q$'s $(d+1)$-st \op{Update} precedes the scan returning $S$, and $\obj{R}$ never decreases, we have $|S'|\le m$.
Scanned vectors are totally ordered and determined by their sums, so $S'\le S^*_m$ and hence $d\le S^*_m[q]$, a contradiction.
\end{proof}

\section{A readable fetch-and-increment object}\label{sec:fai}

A \emph{readable fetch-and-increment} object holds an integer $x\in\N$, initially $0$: $\FAI()$ returns $x$ and increments it, while $\op{Read}()$ returns $x$.
Fetch-and-add belongs to Common2~\cite{AWW1993}: Afek and Weisberger~\cite{AW1999} implement it, and more generally every commuting read-modify-write object, from registers and $n$-process test-and-set bits by attaching a test-and-set bit to each level of a long-lived immediate snapshot.
From registers alone, Aspnes, Attiya and Censor-Hillel~\cite{AAC2012} build max registers and counters (with \op{Increment} and \op{Read}, but no fetch) whose cost is polylogarithmic when the number of increments is polynomial; fetch-and-increment itself has consensus number~$2$ and cannot be built from registers alone.
We are not aware of an explicit $O(n)$ step bound for a readable fetch-and-increment from registers and test-and-set bits, and $n-1$ steps are necessary even for \op{Read}~\cite{JTT2000}.

\begin{lemma}\label{lem:fai}
For every $n\ge 2$, there is a linearizable $n$-process readable fetch-and-increment object (\cref{alg:fai} in \cref{app:fai}) from registers, test-and-set bits and a single-writer snapshot, in which every $\FAI$ takes $\cU+\cS+O(n)$ steps (at most $n$ of them test-and-set operations) and every $\op{Read}$ takes $n$ steps.
\end{lemma}

\paragraph{Idea.}
Identify the $c$-th $\FAI$ of process $q$ with the pair $(q,c)$.
Each call increments its process's entry of a shared snapshot $\obj{C}$, takes a scan $S$ of sum $\kappa=|S|$, helps every process $r$ by recording $\kappa$ in a write-once register $\obj{Done}[r,S[r],p]$ for the newest call of $r$ it sees, and then max-writes $\kappa$ into a max register $\obj{MaxDone}$ (which $\op{Read}$ simply reads).
The call then clamps its starting index $k$ to the smallest sum recorded for it across $\obj{Done}[p,c,1..n]$ and probes test-and-set bits $\obj{TS}[k-1],\obj{TS}[k-2],\dots$ downward until it wins a $0$.
If $b(\delta)$ is the least stable value of $\obj{MaxDone}$ whose snapshot contains $\delta$, with previous stable value $a(\delta)<b(\delta)$, then a value at most $b(\delta)$ is recorded for $\delta$ in $\obj{Done}$ before $t_{b(\delta)}$ (by the process whose call first sets $\obj{MaxDone}$ to $b(\delta)$), so $k(\delta)\le b(\delta)$, while counting calls in $S^*_{a(\delta)}$ forces the won value $\val(\delta)$ into $[a(\delta),b(\delta))$.
By \cref{lem:bracket}, $b(\delta)-a(\delta)\le n$, bounding the downward probe by $n$ test-and-set operations, and linearizing each $\FAI$ call $\delta$ at $t_{b(\delta)}$ (breaking ties by $\val(\delta)$) yields linearizability.
The pseudocode and full proof appear in \cref{app:fai}, and the same snapshot-plus-clamping pattern is reused in our jumpable counter (\cref{app:jump}).

\section{Published prefixes, \OpenCut{}, and the ticket lemma}\label{sec:core}

This section builds the machinery shared by all our queues: enqueuers publish nested prefixes without agreeing on an order, dequeuers match numbered tickets to items via lazy \OpenCut{}, and the ticket lemma turns any valid ticket dispenser into a linearizable queue.

\subsection{Publishing nested prefixes}\label{sec:publish}

The shared core uses a single-writer snapshot $\obj{EnqCount}$ over $\N$, a max register $\obj{MaxPub}$, registers $\obj{ItemData}[q,c]$ and $\obj{PubSnap}[k]$ (initially $\bot$) for $q\in[n]$ and $c,k\ge 1$, monotone bits $\obj{Open}[r]$ for $r\ge 1$, and a test-and-set bit $\obj{Claim}[e]$ for every item $e=(q,c)$.
Each process $p$ keeps a local counter $\var{eseq}$, initially $0$.
\cref{alg:core} gives \Publish{}, \Closed{}, and \OpenCut{}.

\begin{code}{alg:core}{Publishing and lazy matching, code for process $p$.}
\begin{tabbing}
\lbl{}\=\quad\=\quad\=\quad\=\quad\=\kill
$\Publish(\var{data})$:\\
\lbl{P1}\> $\var{eseq}\gets\var{eseq}+1$; \ $\obj{ItemData}[p,\var{eseq}]\gets\var{data}$\\
\lbl{P2}\> $\obj{EnqCount}.\op{Update}(p,\var{eseq})$\\
\lbl{P3}\> $S\gets\obj{EnqCount}.\op{Scan}()$; \ $k\gets|S|$\\
\lbl{P4}\> $\obj{PubSnap}[k]\gets S$\\
\lbl{P5}\> $\obj{MaxPub}.\op{MaxWrite}(k)$\\[3pt]
$\Closed(r)$: \cmt{returns $S^*_r$ if key $r$ is closed, and $\bot$ if it is open}\\
\lbl{O1}\> \textbf{if} $r=0$ \textbf{then return} $\vec 0$\\
\lbl{O2}\> $S\gets\obj{PubSnap}[r]$; \ \textbf{if} $S=\bot$: \ $\obj{Open}[r]\gets 1$; \ \textbf{return} $\bot$\\
\lbl{O3}\> \textbf{if} $\obj{Open}[r]=1$ \textbf{then return} $\bot$ \textbf{else return} $S$\\[3pt]
$\OpenCut(h)$:\\
\lbl{O4}\> $a\gets h$; \ $b\gets h+1$; \ $\var{tried}\gets\emptyset$\\
\lbl{O5}\> \textbf{loop}\\
\lbl{O6}\>\> \textbf{while} $(A\gets\Closed(a))=\bot$: \ $a\gets a-1$\\
\lbl{O7}\>\> \textbf{while} $(B\gets\Closed(b))=\bot$: \ $b\gets b+1$\\
\lbl{O8}\>\> \textbf{for each} $e\in\items(B)\setminus\items(A)$ \textbf{with} $e\notin\var{tried}$, in lexicographic order:\\
\>\>\> $\var{tried}\gets\var{tried}\cup\{e\}$; \ \textbf{if} $\obj{Claim}[e].\op{TAS}()=0$ \textbf{then return} $e$
\end{tabbing}
\end{code}

Fix an atomic execution in which $\obj{EnqCount}$ and $\obj{MaxPub}$ are atomic.
Because each process increases its entry of $\obj{EnqCount}$ by $1$ per \Publish{}, every write to $\obj{PubSnap}[k]$ stores the unique scanned vector $S^*_k$ with $|S^*_k|=k$.
Put $I_k=\items(S^*_k)$, the \emph{prefix} of key $k$ (with $I_0=\emptyset$).
For written keys $k<k'$ (or $k=0$) we have $S^*_k\le S^*_{k'}$, hence
\[
I_k\subseteq I_{k'}\qquad\text{and}\qquad |I_{k'}\setminus I_k|=k'-k.
\]
If $(q,c)\in I_k$, then $q$ wrote $\obj{ItemData}[q,c]$ before the scan returning $S^*_k$, and thus before any write to $\obj{PubSnap}[k]$.

As in \cref{sec:blocks}, let $\Kst$ be the set of \emph{stable} keys of $\obj{MaxPub}$ (positive values held by $\obj{MaxPub}$ at some instant), and for $K\in\Kst$ let $t_K$ be the first time $\obj{MaxPub}$ holds $K$.
Every \op{ReadMax} of $\obj{MaxPub}$ returns $0$ or a stable key, and $\obj{PubSnap}[K]=S^*_K$ from time $t_K$ onward.
Since $\obj{MaxPub}$ never decreases, extending an execution can add stable keys only above its current value.
For any ticket $h\ge 0$, define the \emph{stable cut} around $h$ (denoted $[k^*_{\mathrm{lo}}(h),k^*_{\mathrm{hi}}(h)]$ in \cref{sec:tech-overview} and \cref{fig:ov-opencut}(b)) by
\[
a^*(h)=\max\bigl(\{0\}\cup\{K\in\Kst:K\le h\}\bigr),\qquad b^*(h)=\min\{K\in\Kst:K>h\},
\]
where $b^*(h)$ is defined whenever some stable key exceeds $h$.

\begin{lemma}[Dense stable keys]\label{lem:prefix}
If $a<b$ are consecutive elements of $\{0\}\cup\Kst$, then $S^*_b[q]\le S^*_a[q]+1$ for every $q\in[n]$, and hence $b-a\le n$.
\end{lemma}

\begin{proof}
Apply \cref{lem:bracket} to $\obj{EnqCount}$ and $\obj{MaxPub}$ (lines \li{P2}, \li{P3}, \li{P5}) at the first scan returning $S^*_b$.
Since $\obj{MaxPub}$ first reaches $b$ after this scan, it holds some $m<b$ at the time of the scan.
As $m\in\{0\}\cup\Kst$, we have $m\le a$, so $S^*_b[q]\le S^*_m[q]+1\le S^*_a[q]+1$ for every $q$.
Summing over $q$ gives $b-a\le n$.
\end{proof}

\subsection{Matching with lazy \OpenCut{}}\label{sec:opencut}

To claim an item, a dequeuer with ticket $h$ calls $\OpenCut(h)$ once $\obj{MaxPub}$ has held a value at least $h+1$.
The name \OpenCut{} reflects its role: it widens a cut $(a,b)$ around $h$ past keys that have been \emph{opened}.
Starting at $(h,h+1)$, it checks its endpoints lazily via $\Closed(r)$: a positive key $r$ is open if $\obj{PubSnap}[r]=\bot$ (in which case $\Closed(r)$ sets $\obj{Open}[r]\gets 1$) or if $\obj{Open}[r]=1$.
Checking $\obj{Open}[r]$ at \li{O3} even after $\obj{PubSnap}[r]$ is written is essential: if an earlier dequeuer opened $r$ while $\obj{PubSnap}[r]=\bot$ and widened past $r$, later dequeuers must still treat $r$ as open so the counting argument below holds.
Once both endpoints are closed, \OpenCut{} probes the untried items of $I_b\setminus I_a$ (\cref{fig:ov-opencut}(b)).

\begin{lemma}[Lazy \OpenCut{}]\label{lem:opencut}
Consider an atomic execution in which $\obj{EnqCount}$ and $\obj{MaxPub}$ are atomic, with stable keys $\Kst$.
Suppose calls to \OpenCut{} have pairwise distinct tickets, and each call $\OpenCut(h)$ begins only after $\obj{MaxPub}$ has held a value at least $h+1$.
Then $b^*(h)$ is defined for every call, and:
\begin{enumerate}
\item \emph{(Stable keys stay closed.)} $\obj{Open}[K]=0$ for every $K\in\Kst$, at all times.
\item \emph{(Separation.)} For every $K\in\Kst$, a call with ticket $h<K$ probes only items of $I_K$, and a call with ticket $h\ge K$ probes only items outside $I_K$. Distinct calls return distinct items. If the calls with tickets $0,\dots,K-1$ all return, they return exactly the items of $I_K$.
\item \emph{(Progress.)} A call with ticket $h$ executes at most $d=b^*(h)-a^*(h)\le n$ iterations of \li{O5}, at most $d$ test-and-set operations, and at most $3d-1$ calls of \Closed{} (hence $O(d)$ register steps).
\end{enumerate}
\end{lemma}

\begin{proof}
Stable keys can never be opened, so every window stays inside the stable cut; a round that loses every item without seeing a new open endpoint would need $b-a$ winners holding only $b-a-1$ tickets.

Fix a call $\alpha$ with ticket $h$, and let $M\ge h+1$ be a value $\obj{MaxPub}$ held before $\alpha$ started.
Then $M\in\Kst$, so $b^*=b^*(h)$ exists and $b^*\le M$; write $a^*=a^*(h)$.
Because later max-writes create stable keys only above $M$, both $a^*$ and $b^*$ are already determined (even with respect to the final set $\Kst$) before $\alpha$ starts.
Also $t_{a^*}<t_{b^*}\le t_M$ (when $a^*\ge 1$), so $\obj{PubSnap}[a^*]=S^*_{a^*}$ (if $a^*\ge 1$) and $\obj{PubSnap}[b^*]=S^*_{b^*}$ are written before $\alpha$ starts.
Whenever $\Closed(r)$ returns $\bot$, we have $r\ge 1$ and $\obj{Open}[r]=1$ from then on.

\emph{Part (1) and the bracket invariant.}
Suppose for a contradiction that some stable key is opened, and consider the \emph{first} write $\obj{Open}[K]\gets 1$ with $K\in\Kst$.
It is executed at \li{O2} by some call $\alpha$ with ticket $h$ that read $\obj{PubSnap}[K]=\bot$; let $M,a^*,b^*$ be as above.
The variables $a$ and $b$ of $\alpha$ start at $h$ and $h+1$, step by $1$ at a time, and move past a key $r$ only after $\Closed(r)$ returns $\bot$.
If $K<a^*$, then $\alpha$ previously passed $a^*\ge 1$; its call $\Closed(a^*)$ found $\obj{PubSnap}[a^*]\ne\bot$ and could return $\bot$ only by reading $\obj{Open}[a^*]=1$ at \li{O3}, contradicting that our write is the first opening of a stable key.
Symmetrically, $K\le b^*$.
No stable key lies strictly between $a^*$ and $b^*$, so $K\in\{a^*,b^*\}$, contradicting that $\obj{PubSnap}[K]$ was written before $\alpha$ started.
This proves~(1).
Therefore $\Closed(a^*)$ and $\Closed(b^*)$ never return $\bot$, so after \li{O7} of every iteration we have $A=S^*_a$, $B=S^*_b$, and $a^*\le a\le h<b\le b^*$.

\emph{Part (2).}
If $h<K$, then $b\le b^*\le K$, so every probed item lies in $I_b\subseteq I_K$.
If $h\ge K$, then $a\ge a^*\ge K$, so every probed item lies outside $I_a\supseteq I_K$.
Each call returns the item whose test-and-set bit it wins, so distinct calls return distinct items.
If calls with tickets $0,\dots,K-1$ all return, their $K$ distinct items lie in $I_K$, which has size $K$, so they exhaust $I_K$.

\emph{Part (3).}
Every probed item lies in $I_{b^*}\setminus I_{a^*}$ and is probed at most once by $\alpha$, giving at most $d$ test-and-set operations.
Each call of \Closed{} returning $\bot$ moves $a$ or $b$ by $1$ inside $[a^*,b^*]$, so at most $(h-a^*)+(b^*-h-1)=d-1$ calls return $\bot$.
Each iteration of \li{O5} makes at most two calls of \Closed{} returning a vector, and every call of \Closed{} takes at most two register steps (so $3d-1$ calls take at most $6d-2$ register steps).
It remains to bound the number of iterations by $d$.

Suppose $\alpha$ finishes iteration $t$ with interval $(a_t,b_t)$ without returning.
Every item $e\in I_{b_t}\setminus I_{a_t}$ was probed and lost by $\alpha$, hence won earlier by some distinct call $w(e)\ne\alpha$ that returned $e$.
These $b_t-a_t$ calls have pairwise distinct tickets, all different from $h$.
Assume for a contradiction that $\alpha$ enters iteration $t+1$ and finishes \li{O7} with the same interval $(a_t,b_t)$.
Then, after all $b_t-a_t$ winning probes, $\alpha$ read $\obj{Open}[b_t]=0$ (and $\obj{Open}[a_t]=0$ if $a_t\ge 1$).
For any $e\in I_{b_t}\setminus I_{a_t}$, let $w=w(e)$ have ticket $h_w$ and winning interval $(a_w,b_w)$.
Because $e\in I_{b_w}\setminus I_{a_w}$ and prefixes are nested, $a_w<b_t$ and $b_w>a_t$.
\begin{itemize}
\item If $h_w\ge b_t$, then $w$ stepped $a$ down from $h_w$ to $a_w<b_t$, so its call $\Closed(b_t)$ returned $\bot$ before $w$ won $e$. Thus $\obj{Open}[b_t]=1$ before $\alpha$ read $0$ there, impossible.
\item If $h_w<a_t$, then $a_t\ge 1$ and $w$ stepped $b$ up from $h_w+1\le a_t$ to $b_w>a_t$, so $\Closed(a_t)$ returned $\bot$ before $w$ won $e$, giving the same contradiction at $a_t$.
\end{itemize}
Hence all $b_t-a_t$ distinct tickets $h_w$ lie in $[a_t,b_t)\setminus\{h\}$, a set of size $b_t-a_t-1$, a contradiction.
Therefore the interval length $b-a$ strictly increases from each iteration to the next; since $1\le b-a\le d$, $\alpha$ runs at most $d$ iterations.
\end{proof}

Note that lazy \OpenCut{} fixes the order of concurrent enqueues in retrospect, possibly only at dequeue time: in the scenario of \cref{fig:ov-opencut}(a), key~$1$ can still be opened or closed after $\Enq(y)$ returns, so the first element of the queue is not yet fixed, in keeping with \cref{thm:limits}(b).

\subsection{The ticket lemma}\label{sec:tickets}

Both the simple queue (\cref{sec:simple}) and the optimal queue (\cref{sec:optimal}) inherit their linearizability from a single lemma with explicit linearization points.
In either queue, a \Deq{} performs \emph{attempts}; each attempt draws a ticket $h$, claims an item via $\OpenCut(h)$, and reads its data.
Let $T(t)$ be the value of $\obj{MaxPub}$ at time $t$, and let $H(t)$ be the number of tickets drawn strictly before time $t$.

\begin{lemma}[Ticket lemma]\label{lem:tickets}
Let $E$ be a complete atomic execution (with $\obj{EnqCount}$ and $\obj{MaxPub}$ atomic) in which every \Enq{} publishes one real item (and possibly other items are published as dummies), and:
\begin{enumerate}[label=(T\arabic*)]
\item the tickets drawn are $0,\dots,H-1$; ticket $i$ is drawn by a unique attempt $\alpha_i$ at time $\theta_i$, with $\theta_0<\theta_1<\dots<\theta_{H-1}$;
\item each $\alpha_i$ claims an item $e_i$; the $e_i$ are pairwise distinct, and $e_i\in I_K$ for every stable key $K>i$;
\item for each $i$, $\obj{MaxPub}$ holds a value above $i$ before the \Deq{} of $\alpha_i$ returns;
\item if any attempt of a \Deq{} claims a real item, exactly one attempt does and the \Deq{} returns its value; otherwise the \Deq{} returns \EMPTY{};
\item each \Deq{} $D$ returning \EMPTY{} has a \emph{witness}: an event $\tau(D)$ strictly inside $D$ that neither changes $\obj{MaxPub}$ nor draws a ticket, satisfying $T(\tau(D))\le H(\tau(D))$.
\end{enumerate}
Then the history of $E$ is linearizable, and the item-returning \Deq{} operations are linearized in the order of their tickets.
\end{lemma}

\begin{proof}
Linearize each enqueue when its prefix first becomes stable, each item-returning dequeue once it has both its ticket and that stable prefix, and each \EMPTY{} dequeue at a moment when tickets have caught up with published keys.

Let $K_{\mathrm{fin}}$ be the final value of $\obj{MaxPub}$.
By (T3) we have $H\le K_{\mathrm{fin}}$, and every published item lies in $I_{K_{\mathrm{fin}}}$ because its \Publish{} max-wrote some key $k\le K_{\mathrm{fin}}$.
For each item $e\in I_{K_{\mathrm{fin}}}$, let $\sigma(e)$ be the least stable key $K$ with $e\in I_K$.
List $e_0,\dots,e_{H-1}$ first, followed by the remaining items of $I_{K_{\mathrm{fin}}}$ in nondecreasing order of $\sigma$, as $u_0,u_1,\dots,u_{K_{\mathrm{fin}}-1}$; call $j$ the \emph{rank} of $u_j$.

\emph{Prefix alignment.}
We claim $\{u_0,\dots,u_{K-1}\}=I_K$ for every stable key $K$.
If $K\le H$, the $K$ distinct items $e_0,\dots,e_{K-1}$ all lie in $I_K$ by (T2), so they fill $I_K$.
If $K>H$, all $H$ items $e_i$ lie in $I_K$, and the remaining $K-H$ items of $I_K$ are the unclaimed items with $\sigma(e)\le K$, which our ordering places first.
Applying this claim to the stable cut $a^*(j)\le j<b^*(j)$ gives $\sigma(u_j)=b^*(j)$, which is nondecreasing in $j$.

\emph{Linearization points.}
Assign each operation a point in time:
\begin{itemize}
\item the \Enq{} of a real item $u_j$ is linearized at $t_{\sigma(u_j)}=t_{b^*(j)}$;
\item a \Deq{} returning the value of a real item $u_j$ (which by (T4) is $e_j$ with $j<H$) is linearized at $\max(\theta_j,t_{b^*(j)})$;
\item a \Deq{} $D$ returning \EMPTY{} is linearized at its witness $\tau(D)$.
\end{itemize}
Order all operations by their linearization points, breaking ties by rank and placing \Enq{} before \Deq{} on equal rank.
By (T5), witnesses never coincide with any $t_K$ or $\theta_j$, so witnesses tie only with one another (break remaining ties arbitrarily).

\emph{Containment.}
Every point lies strictly inside its operation's interval, so the order extends $\rt$.
For the \Enq{} $x$ of item $e$: its \op{Update} precedes the scan returning $S^*_{\sigma(e)}$, hence precedes $t_{\sigma(e)}$; before $x$ returns, it max-writes a key $k$ with $e\in I_k$, so $\sigma(e)$ is at most the value of $\obj{MaxPub}$ at $\ret(x)$ and $t_{\sigma(e)}<\ret(x)$.
For the \Deq{} returning $u_j$: it draws ticket $j$ at $\theta_j$, and by (T3) $\obj{MaxPub}$ reaches a stable value $M\ge b^*(j)$ before it returns, so $\max(\theta_j,t_{b^*(j)})<\ret$.
For \EMPTY{} calls, containment is (T5).

\emph{Legality.}
Because $b^*(j)$ and $\theta_j$ are nondecreasing in $j$, both \Enq{} and item-returning \Deq{} operations appear in rank order, with each \Deq{} after the \Enq{} of its item (and item-returning \Deq{} operations in ticket order).
Dummies among $u_{j'}$ belong to no \Enq{} and never enter the abstract queue; when the \Deq{} of real item $u_j$ appears, every real item $u_{j'}$ with $j'<j<H$ has already been dequeued by (T4), so $u_j$ is at the head of the queue.
Finally, let $D$ return \EMPTY{} at $\tau=\tau(D)$, and suppose the \Enq{} of a real item $e$ is linearized before $\tau$.
Then $t_{\sigma(e)}<\tau$, which implies $\sigma(e)\le T(\tau)\le H(\tau)$.
Thus every ticket below $\sigma(e)$ was drawn before $\tau$, and by prefix alignment $e=e_i$ for some ticket $i<\sigma(e)$.
By (T4), the \Deq{} of $\alpha_i$ returns $e$ at $\max(\theta_i,t_{b^*(i)})<\tau$, since $b^*(i)\le \sigma(e)$.
Hence every item enqueued before $D$ has already been dequeued before $D$, so the queue is empty at $D$.
\end{proof}

\section{The simple queue and unbounded concurrency}\label{sec:simple}

With the core of \cref{sec:core} in place, we only need a ticket dispenser.
In this section we pair the core with the readable fetch-and-increment object of \cref{sec:fai}, obtaining a simple $O(n^2)$-step queue (\cref{thm:simple}) whose code never mentions $n$.
Substituting unbounded-concurrency sub-objects then yields \cref{thm:uc}.

\subsection{The simple queue}\label{sec:simple-queue}

The simple queue combines the core of \cref{sec:core} with the readable fetch-and-increment object $\obj{Head}$ of \cref{sec:fai}.
Item data are either $(\REAL,v)$ with $v\in\{0,1\}^*$, or $(\DUMMY,g)$ with $g\in\N$ recording the ticket of the attempt that created the dummy.
An $\Enq(v)$ simply calls $\Publish((\REAL,v))$ and returns \OK.
\Deq{} is given in \cref{alg:simple}.

\begin{code}{alg:simple}{\Deq{} of the simple queue, code for process $p$.}
\begin{tabbing}
\lbl{}\=\quad\=\quad\=\quad\=\quad\=\kill
$\Deq()$:\\
\lbl{D1}\> $h_{\mathrm{first}}\gets\bot$\\
\lbl{D2}\> \textbf{loop} \cmt{one iteration is an \emph{attempt} if it reaches \li{D4}}\\
\lbl{D3}\>\> $h_{\mathrm{pre}}\gets\obj{Head}.\op{Read}()$; \ $M_{\mathrm{pre}}\gets\obj{MaxPub}.\op{ReadMax}()$; \ \textbf{if} $h_{\mathrm{pre}}\ge M_{\mathrm{pre}}$ \textbf{then return} \EMPTY\\
\lbl{D4}\>\> $h\gets\obj{Head}.\FAI()$; \ $\var{saw}\gets\mathit{false}$; \ \textbf{if} $h_{\mathrm{first}}=\bot$ \textbf{then} $h_{\mathrm{first}}\gets h$\\
\lbl{D5}\>\> $M\gets\obj{MaxPub}.\op{ReadMax}()$\\
\lbl{D6}\>\> \textbf{if} $M\le h$: \cmt{ticket beyond the published items: pad}\\
\lbl{D7}\>\>\> $\var{saw}\gets\mathit{true}$\\
\lbl{D8}\>\>\> \textbf{repeat} \ $\Publish((\DUMMY,h))$; \ $M\gets\obj{MaxPub}.\op{ReadMax}()$ \ \textbf{until} $M>h$\\
\lbl{D9}\>\> $e\gets\OpenCut(h)$\\
\lbl{D10}\>\> $(\var{kind},\var{payload})\gets\obj{ItemData}[e]$\\
\lbl{D11}\>\> \textbf{if} $\var{kind}=\REAL$ \textbf{then return} $\var{payload}$\\
\lbl{D12}\>\> \textbf{if} $\var{saw}$ \textbf{or} $\var{payload}>h_{\mathrm{first}}$ \textbf{then return} \EMPTY \cmt{else stale: retry}
\end{tabbing}
\end{code}

\paragraph{How it works.}
Before drawing a ticket, a dequeuer tests whether the ticket count has already caught up with $\obj{MaxPub}$ (\li{D3}).
The order of these two reads is essential: if $\obj{MaxPub}$ were read first, a dequeuer could read key~$1$, pause while a second item is enqueued and the first is dequeued, and then read $\obj{Head}=1$, returning \EMPTY{} even though the queue was never empty during its execution.

If the test passes, concurrent dequeuers may still draw tickets $h\ge M$ beyond all published keys.
Because \OpenCut{} needs every ticket below a stable key to claim an item, a ticket cannot be discarded; instead, an overshooting dequeuer pads the chain with dummy items carrying its ticket $h$ until $\obj{MaxPub}>h$ (\li{D8}).
A dequeuer that later claims a dummy $(\DUMMY,g)$ returns \EMPTY{} if it padded itself ($\var{saw}=\mathit{true}$) or if $g>h_{\mathrm{first}}$, meaning the dummy's creator drew its ticket after this \Deq{} began and then saw an empty queue.
Otherwise the dummy is \emph{stale} and the dequeuer retries.
The freshness test $g>h_{\mathrm{first}}$ is needed for wait-freedom: without it, with $n=3$ the two other processes can starve a dequeuer $D$ forever by repeatedly enqueuing one item, passing \li{D3} together, letting one overshoot and pad, and having $D$ claim the resulting dummy in every round.

\medskip
Fix an atomic execution in which $\obj{EnqCount}$, $\obj{MaxPub}$, and $\obj{Head}$ are atomic.
Tickets are distinct and form a prefix $\{0,\dots,H-1\}$, and $\obj{Head}.\op{Read}$ returns the number of tickets drawn so far.
Write $h(\alpha)$ for the ticket of an attempt $\alpha$.

\begin{lemma}[Padding]\label{lem:padding}
Let $\alpha$ be an attempt, and let $M_1$ be the value it reads at \li{D5}.
\begin{enumerate}
\item $M_1\ge 1$, and if $M_1\le h(\alpha)$, then $h(\alpha)+1-M_1\le n-1$.
\item The loop at \li{D8} publishes at most $n-1$ dummies, and upon exit $M\ge h(\alpha)+1$.
\item Whenever $\alpha$ reaches \li{D9}, the preconditions of \cref{lem:opencut} hold for $\OpenCut(h(\alpha))$, and $\obj{ItemData}[e]\ne\bot$ at \li{D10}.
\end{enumerate}
\end{lemma}

\begin{proof}
\emph{(1)} Since $\alpha$ passed \li{D3}, we have $M_1\ge M_{\mathrm{pre}}>h_{\mathrm{pre}}\ge 0$.
Suppose for a contradiction that $h(\alpha)\ge M_1+n-1$.
Then all $n+1$ tickets $M_1-1,\dots,M_1+n-1$ were drawn no later than $h(\alpha)$, hence before \li{D5} of $\alpha$.
By pigeonhole, some process drew two of them, $i_1<i_2$.
The attempt drawing $i_2$ read $\obj{Head}$ at \li{D3} after $i_1$ was drawn, obtaining $h_{\mathrm{pre}}\ge i_1+1\ge M_1$, and then read $M_{\mathrm{pre}}\le M_1$ from $\obj{MaxPub}$ before \li{D5} of $\alpha$.
It therefore returned \EMPTY{} at \li{D3} without drawing $i_2$, a contradiction.

\emph{(2)} Let $M'\le h(\alpha)$ be the last value read from $\obj{MaxPub}$ before a \Publish{} inside \li{D8}, and let $M''$ be the value read immediately after that \Publish{}.
The \Publish{} increments its process's entry of $\obj{EnqCount}$ after the first read (hence after the scan returning $S^*_{M'}$), scans a vector $S\ge S^*_{M'}$ strictly larger in its own coordinate, and max-writes $|S|\ge M'+1$.
Thus $M''\ge M'+1$.
Starting from $M_1$, the $(n-1)$-st \Publish{} yields $M\ge M_1+n-1\ge h(\alpha)+1$ by~(1).

\emph{(3)} By~(2), $\obj{MaxPub}$ held a value at least $h(\alpha)+1$ before \li{D9}, so \cref{lem:opencut} applies (for the stable keys of any extension).
The claimed item $e$ belongs to $I_b$ for a key $b$ whose vector $\alpha$ read from $\obj{PubSnap}[b]$, so $\obj{ItemData}[e]$ was written beforehand.
\end{proof}

\begin{lemma}[Retry bound]\label{lem:retry}
Every \Deq{} executes at most $n$ iterations of \li{D2}.
\end{lemma}

\begin{proof}
Picking the latest empty-queue read among the creators of all retried dummies fixes a stable key $K$ such that every retried dummy is its process's first item past $I_K$; combining them with one extra item of the next stable prefix yields one more process than there are retries.

Only the last iteration of a \Deq{} can set $\var{saw}$, since an iteration with $\var{saw}=\mathit{true}$ that reaches \li{D12} returns.
Let $D$ be a \Deq{}.
If $D$ executes no retry at \li{D12} (in particular, if it returns at \li{D3} on its first iteration without drawing a ticket), it executes one iteration, and $1<n$.
Otherwise, let $h_{\mathrm{first}}$ be $D$'s first ticket, and let $\alpha_1,\dots,\alpha_R$ ($R\ge 1$) be its iterations that retry at \li{D12}.
Each $\alpha_r$ claims a dummy $e_r=(q_r,c_r)$ carrying the ticket $g_r\le h_{\mathrm{first}}$ of its creator $\gamma_r$.
Because $\gamma_r$ padded whereas $\alpha_1$ retried, $\gamma_r\ne\alpha_1$, so $g_r<h_{\mathrm{first}}$.
Let $\tau_r$ be the time of $\gamma_r$'s last read of $\obj{MaxPub}$ before publishing $e_r$; it returned some $M_r\le g_r$, with $M_r\ge 1$ by \li{D3}.
Choose $r^*$ maximizing $\tau_{r^*}$ and set $K=M_{r^*}\in\Kst$.
Then $K\le g_{r^*}<h_{\mathrm{first}}\le h(\alpha_r)$ for every $r$, so $e_r\notin I_K$ by \cref{lem:opencut}(2).

We claim that $c_r=S^*_K[q_r]+1$ for every $r$.
Since $e_r\notin I_K$, we have $c_r\ge S^*_K[q_r]+1$.
On the other hand, the previous \Publish{} of $q_r$ (if any) occurred in an earlier operation of $q_r$ or an earlier iteration of $\gamma_r$'s padding loop; either way it finished before $\tau_r\le\tau_{r^*}$ and max-wrote a key $k\le K$ with $S^*_k[q_r]=c_r-1$, giving $c_r-1\le S^*_K[q_r]$.

Because $\alpha_1$ saw $\obj{MaxPub}\ge h(\alpha_1)+1>K$, there is a least stable key $K_1>K$.
By \cref{lem:opencut}(2), every $e_r$ lying in $I_{K_1}$ is claimed by an attempt $\alpha_r$ whose ticket lies in $(K,K_1)$, so at most $K_1-K-1$ items of $I_{K_1}\setminus I_K$ are among $\{e_1,\dots,e_R\}$.
Pick any other item $e\in I_{K_1}\setminus I_K$; by \cref{lem:prefix}, $e=(q,S^*_K[q]+1)$ for some process $q$.
Thus $e_1,\dots,e_R,e$ are $R+1$ distinct items, each the $(S^*_K[q]+1)$-st item of its process $q$.
Their processes are pairwise distinct, so $R+1\le n$, meaning $D$ performs at most $R+1\le n$ iterations.
\end{proof}

\begin{theorem}[Simple queue]\label{thm:simple}
For every $n\ge 2$, there is a deterministic, wait-free, linearizable $n$-process FIFO queue from registers and test-and-set bits in which \Enq{} takes $O(n)$ steps and applies no test-and-set bit, and \Deq{} takes $O(n^2)$ steps.
\end{theorem}

\begin{proof}
By \cref{lem:compose}, consider atomic executions in which $\obj{EnqCount}$, $\obj{MaxPub}$, and $\obj{Head}$ are atomic.
Every operation terminates by \cref{lem:opencut,lem:padding,lem:retry}, so it suffices to linearize a complete atomic execution (\cref{sec:compose}), which we check against \cref{lem:tickets}:
\begin{itemize}
\item (T1) holds because $\obj{Head}$ is atomic;
\item each attempt calls $\OpenCut(h)$ after $\obj{MaxPub}$ has held a value above $h$ (\cref{lem:padding}(2)), giving (T2) by \cref{lem:opencut}(2) and (T3) directly;
\item (T4) holds by \li{D11};
\item for (T5), let $D$ return \EMPTY{}; its witness $\tau(D)$ is one of three $\obj{MaxPub}$ reads (none of which modifies $\obj{MaxPub}$ or draws a ticket):
  \begin{enumerate}[label=(\roman*)]
  \item if $D$ returns at \li{D3}, take its read of $\obj{MaxPub}$ there, since $T(\tau)=M_{\mathrm{pre}}\le h_{\mathrm{pre}}\le H(\tau)$;
  \item if $D$ returns at \li{D12} with $\var{saw}=\mathit{true}$ and ticket $h$, take its read at \li{D5}, which follows $\theta_h$ and returns $M\le h<H(\tau)$;
  \item otherwise $D$ claimed a dummy $(\DUMMY,g)$ with $g>h_{\mathrm{first}}$; take the creator's last read of $\obj{MaxPub}$ before publishing that dummy, which returns at most $g<H(\tau)$, occurs after $\theta_g>\theta_{h_{\mathrm{first}}}>\inv(D)$, and precedes the write to $\obj{PubSnap}[b]$ from which $D$ later reads the dummy.
  \end{enumerate}
\end{itemize}
\cref{lem:tickets} therefore gives linearizability.

For step complexity, \Enq{} performs one \Publish{}, taking $\cU+\cS+O(n)$ steps and no test-and-set operation (\cref{lem:maxreg}).
By \cref{lem:maxreg,lem:fai,lem:opencut}, each iteration of \li{D2} without padding costs $\cU+\cS+O(n)$ steps; padding occurs only in the final iteration and adds at most $n-1$ calls of \Publish{} and $n-1$ reads of $\obj{MaxPub}$ (\cref{lem:padding}(2)).
Together with \cref{lem:retry}, every \Deq{} takes $O(n(\cU+\cS)+n^2)$ steps, which is $O(n^2)$ using the linear-time snapshot of~\cite{ICMT1994} (\cref{app:counts} gives explicit constants).
\end{proof}

\subsection{Extension to unbounded concurrency}\label{sec:uc}

Because lazy \OpenCut{} avoids fixed-width windows and ticket-tagged dummies avoid per-process announcement arrays, \cref{alg:core,alg:simple} never mention $n$; running them verbatim with the unbounded-concurrency sub-objects of \cref{app:uc} proves \cref{thm:uc}.
Safety follows by order-preservingly embedding any finite execution into the $m$-process simple queue, while wait-freedom and the $O(k^2)$ bound in total contention $k$ follow by replacing $n$ in \cref{lem:opencut,lem:padding,lem:retry} with response-based and participating-process counts (\cref{app:uc}).
This bound depends on total contention, not point contention, since a solo \Deq{} can still claim stale dummies left behind by earlier operations; whether point-contention adaptivity is possible remains open.
It also counts sub-object operations: the base-step cost of our unbounded-concurrency test-and-set grows with the caller's identifier (\cref{lem:uc-tas}: $p+3$ steps), so base-step complexity is wait-free but not bounded by a function of~$k$.
By contrast, the optimal $O(n)$ queue of \cref{sec:optimal} is not $n$-free, as its epochs rely on block width $W=n+1$.

\section{An optimal queue}\label{sec:optimal}

The simple queue spends $O(n^2)$ steps solely because $\obj{Head}.\FAI$ hands out tickets even when no published item backs them, forcing dummy items and retries.
This section and \cref{app:jump,app:bfi} are supplemental to Common2 membership: they eliminate dummies to achieve the optimal $O(n)$ step bound (\cref{thm:main}).

\subsection{Reducing the queue to a bounded fetch-and-increment object}\label{sec:reduction}

\begin{definition}\label{def:bfi}
A \emph{bounded fetch-and-increment} (BFI) object has state $(H,T)\in\N^2$ with $H\le T$, initially $(0,0)$, and three operations: $\op{Grow}(t)$ sets $T\gets\max(T,t)$; $\op{ReadTail}()$ returns $T$; and $\DecHead()$ returns \EMPTY{} if $H=T$, and otherwise sets $H\gets H+1$ and returns the old value of $H$.
\end{definition}

A BFI object extends the single-valued queue (semaphore) placed in Common2 by David, Brodsky and Fich~\cite{DBF2005}: \DecHead{} returns its index $H$, and \op{Grow} performs a max-write instead of an increment.
Without the returned index, deciding emptiness via a separate semaphore and drawing tickets from a separate counter allows a dequeuer that passed the semaphore and stalled before drawing its ticket to let a later \EMPTY{} precede a still-queued item.
Without max-write \op{Grow}, if enqueuers incremented $T$ after \Publish{}, a crashed enqueuer whose item was already scanned by a second enqueuer would leave $T=1$ while two items sit in $I_2$, causing a second \Deq{} to return \EMPTY{} prematurely.

In our implementation, $T$ is the max register $\obj{MaxPub}$ itself: \li{P5} of \Publish{} is $\obj{B}.\op{Grow}(k)$, and reading $\obj{MaxPub}$ is $\obj{B}.\op{ReadTail}()$.
An $\Enq(v)$ calls $\Publish(v)$ and returns \OK; \Deq{} is \cref{alg:linqueue}.

\begin{code}{alg:linqueue}{\Deq{} from a bounded fetch-and-increment object $\obj{B}$, code for process $p$.}
\begin{tabbing}
\lbl{}\=\quad\=\quad\=\quad\=\kill
$\Deq()$:\\
\lbl{L1}\> $h\gets\obj{B}.\DecHead()$; \ \textbf{if} $h=\EMPTY$ \textbf{then return} \EMPTY\\
\lbl{L2}\> $e\gets\OpenCut(h)$\\
\lbl{L3}\> \textbf{return} the value stored in $\obj{ItemData}[e]$ \cmt{or the pair $(h,\text{value})$}
\end{tabbing}
\end{code}

\begin{lemma}[Queue reduction]\label{lem:reduction}
For every linearizable implementation of $\obj{B}$, \cref{alg:linqueue} with \Publish{} is a linearizable FIFO queue in which the \Deq{} holding ticket $h$ is the $(h+1)$-st item-returning \Deq{} in the linearization.
\Enq{} takes $\cU+\cS+2$ register steps in addition to its call of \op{Grow} (and no test-and-set operation if \op{Grow} uses registers alone), and \Deq{} takes at most $7n-1$ steps (at most $n$ of them test-and-set operations) in addition to its call of \DecHead{}.
\end{lemma}

\begin{proof}
By \cref{lem:compose} and \cref{sec:compose}, consider a complete atomic execution in which $\obj{EnqCount}$ and $\obj{B}$ (including its tail $\obj{MaxPub}$) are atomic.
Every item is real and each \Deq{} makes at most one attempt.
We verify \cref{lem:tickets}: \DecHead{} hands out tickets $0,1,2,\dots$ in increasing time order, giving (T1); a \DecHead{} returning $h$ executes while $T\ge h+1$, so $\obj{MaxPub}$ holds at least $h+1$ before \li{L2} and \cref{lem:opencut} applies, giving (T2) and (T3); (T4) is immediate; and a \Deq{} returning \EMPTY{} executes \DecHead{} while $H=T$, which changes neither $\obj{MaxPub}$ nor $H$ and serves as its witness for (T5).
\cref{lem:tickets} gives linearizability and ticket ordering.
\Enq{} performs two register writes (\li{P1}, \li{P4}), one \op{Update}, one \op{Scan}, and one call of \op{Grow} (\li{P5}).
After \DecHead{}, \Deq{} runs $\OpenCut(h)$ in at most $6n-2$ register steps and $n$ test-and-set operations (\cref{lem:opencut}(3)) and reads $\obj{ItemData}[e]$ once, for at most $7n-1$ steps.
\end{proof}

\subsection{A linear-step bounded fetch-and-increment object}\label{sec:bfi}

The main technical step behind the $O(n)$ bound is implementing $\obj{B}$ in $O(\cU+\cS+n)$ steps per operation.

\begin{theorem}\label{thm:bfi}
For every $n\ge 2$, there is a linearizable $n$-process implementation of the bounded fetch-and-increment object from registers, test-and-set bits and single-writer snapshots in which $\op{Grow}$ and $\op{ReadTail}$ take $n$ register steps and every $\DecHead$ takes $O(\cU+\cS+n)$ steps, of which $O(n)$ are test-and-set operations.
\end{theorem}

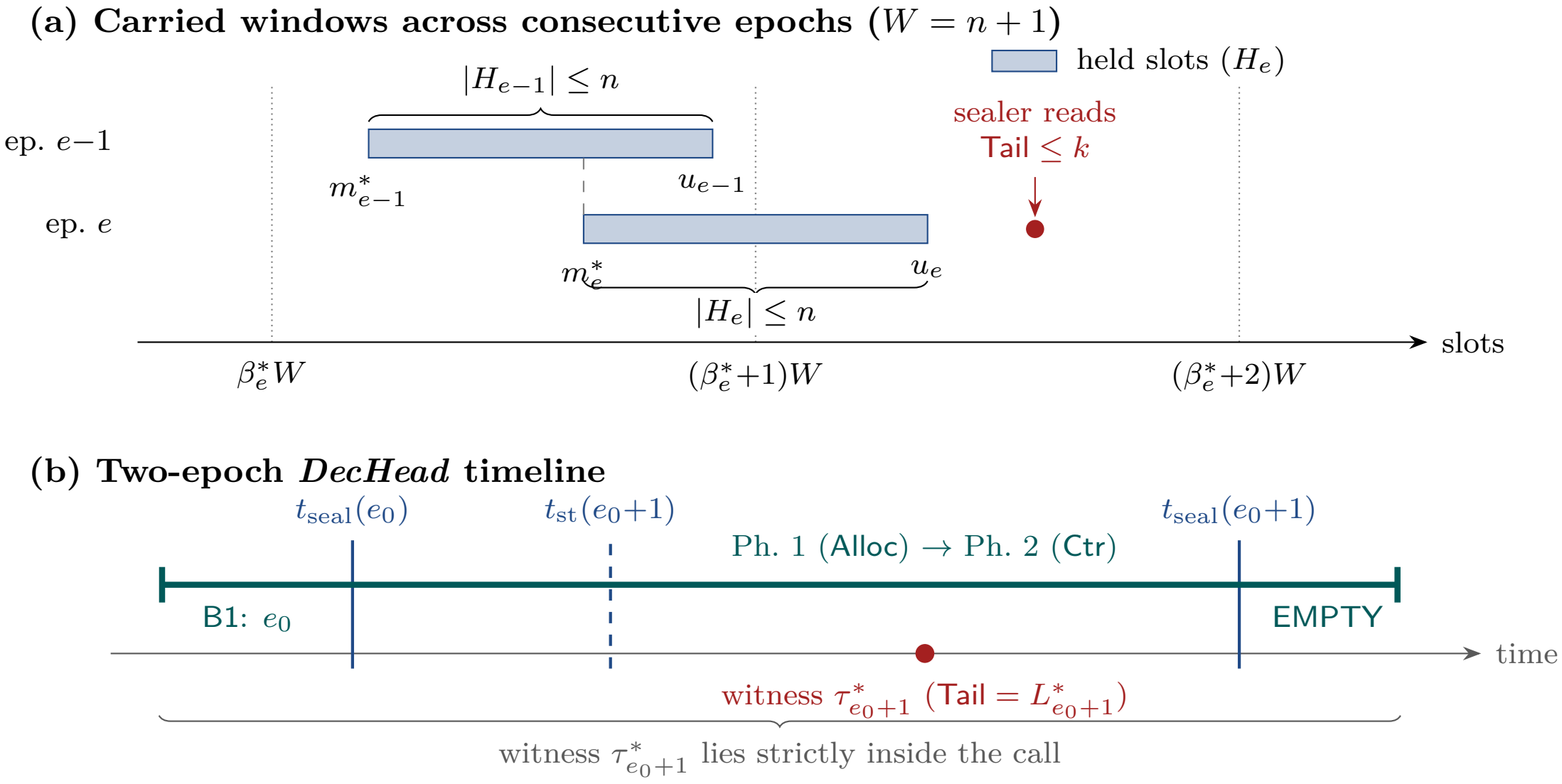
\begin{figure}[!tb]
\centering
\begin{tikzpicture}[>=Stealth, font=\footnotesize]
  \tikzset{held/.style={fill=accent!26,draw=accent}}
  \begin{scope}[x=0.50cm,y=0.78cm]
    \node[anchor=west,font=\footnotesize\bfseries] at (-1.8,2.45) {(a) Carried windows across consecutive epochs ($W=n+1$)};
    \foreach \b/\l in {3/{\beta^*_e W},12/{(\beta^*_e{+}1)W},21/{(\beta^*_e{+}2)W}} {
      \draw[densely dotted,black!50] (\b,-1.35) -- (\b,1.72);
      \node[below,font=\scriptsize] at (\b,-1.40) {$\l$};
    }
    \draw[->] (0.5,-1.35) -- (24.5,-1.35) node[right,font=\scriptsize] {slots};
    \draw[held] (16.4,1.88) rectangle (17.6,2.13); \node[right,font=\scriptsize] at (17.7,2.00) {held slots ($H_e$)};
    \node[left,font=\scriptsize] at (0.3,1.02) {ep.\ $e{-}1$};
    \draw[held] (4.8,0.85) rectangle (11.2,1.19);
    \draw[decorate,decoration={brace,amplitude=3.5pt}] (4.8,1.28) -- (11.2,1.28)
      node[midway,above=3pt,font=\scriptsize] {$|H_{e-1}|\le n$};
    \node[below,font=\scriptsize] at (4.8,0.82) {$m^*_{e-1}$};
    \node[below,font=\scriptsize] at (11.2,0.82) {$u_{e-1}$};
    \node[left,font=\scriptsize] at (0.3,0.00) {ep.\ $e$};
    \draw[held] (8.8,-0.17) rectangle (15.2,0.17);
    \draw[dashed,black!50] (8.8,0.17) -- (8.8,0.85);
    \node[below,font=\scriptsize] at (8.8,-0.20) {$m^*_e$};
    \node[below,font=\scriptsize] at (15.2,-0.20) {$u_e$};
    \draw[decorate,decoration={brace,amplitude=3.5pt,mirror}] (8.8,-0.62) -- (15.2,-0.62)
      node[midway,below=3pt,font=\scriptsize,fill=white,inner sep=1.2pt] {$|H_e|\le n$};
    \fill[alertred] (17.2,0.00) circle (2.4pt);
    \draw[->,alertred,thin] (17.2,0.62) -- (17.2,0.14);
    \node[above,align=center,font=\scriptsize,text=alertred] at (17.2,0.62) {sealer reads\\$\obj{Tail}\le k$};
  \end{scope}
  \begin{scope}[yshift=-3.95cm,x=1.50cm,y=0.78cm]
    \node[anchor=west,font=\footnotesize\bfseries] at (-0.6,2.15) {(b) Two-epoch \DecHead{} timeline};
    \draw[->,black!65] (0,0) -- (8.5,0) node[right,font=\scriptsize] {time};
    \draw[thick,accent] (1.5,-0.18) -- (1.5,1.35);
    \node[above,font=\scriptsize,text=accent] at (1.5,1.35) {$t_{\mathrm{seal}}(e_0)$};
    \draw[thick,accent,dashed] (3.1,-0.18) -- (3.1,1.35);
    \node[above,font=\scriptsize,text=accent] at (3.1,1.35) {$t_{\mathrm{st}}(e_0{+}1)$};
    \draw[thick,accent] (7.0,-0.18) -- (7.0,1.35);
    \node[above,font=\scriptsize,text=accent] at (7.0,1.35) {$t_{\mathrm{seal}}(e_0{+}1)$};
    \fill[alertred] (5.05,0) circle (2.5pt);
    \node[below,font=\scriptsize,text=alertred] at (5.05,-0.16) {witness $\tau^*_{e_0+1}$ ($\obj{Tail}=L^*_{e_0+1}$)};
    \draw[line width=1.6pt,teal!70!black,|-|] (0.3,0.82) -- (8.0,0.82);
    \node[below,font=\scriptsize,teal!70!black] at (0.85,0.74) {\li{B1}: $e_0$};
    \node[above,font=\scriptsize,teal!70!black] at (5.05,0.90) {Ph.~1 ($\obj{Alloc}$) $\to$ Ph.~2 ($\obj{Ctr}$)};
    \node[below,font=\scriptsize,teal!70!black] at (7.55,0.74) {\EMPTY{}};
    \draw[decorate,decoration={brace,amplitude=3pt,mirror},black!65] (0.3,-0.74) -- (8.0,-0.74)
      node[midway,below=3pt,font=\scriptsize] {witness $\tau^*_{e_0+1}$ lies strictly inside the call};
  \end{scope}
\end{tikzpicture}
\caption{(a) Windows of consecutive epochs with block width $W=n+1$ and $\beta^*_e=\lfloor m^*_{e-1}/W\rfloor$. At $t_{\mathrm{seal}}(e)$, every slot of $[m^*_e,u_e]$ (up to the largest slot $u_e$ whose owner passes the initial sealed check) belongs to $H_e$ (held by a call still working in epoch~$e$ at $t_{\mathrm{seal}}(e)$), so $u_e-m^*_e+1=|H_e|\le n$. By the same bound for epoch $e-1$, from $t_{\mathrm{st}}(e)$ on, $\obj{Init}[e]$ lies in $[m^*_{e-1},m^*_{e-1}+W-1]$, inside the two blocks starting at $\beta^*_e W$. (b) A \DecHead{} reading $\obj{CurEp}=e_0$ works in epochs $e_0$ and $e_0+1$, scanning Phase~1 ($\obj{Alloc}$ bits) and then jumping the Phase~2 counter; if both epochs seal, the empty witness $\tau^*_{e_0+1}$ lies strictly inside the call.}
\label{fig:epochs}
\end{figure}

The complete construction and proof appear in \cref{app:jump,app:bfi}; expanding on the overview in \cref{sec:ov-optimal}, \cref{fig:epochs} summarizes its epoch structure.
Each slot $k$ is returned only by winning a global test-and-set bit $\obj{Win}[k]$ (deduplicating across epochs, extending~\cite{David2004,Eisenstat2009} to $n$ enqueuers).
In epoch~$e$, the owner of slot~$k$ reads $\obj{Tail}$: if $\obj{Tail}>k$, it forces lower slots (via $\obj{Slot}[e,j]$ and $\obj{Forced}[e,j]$) before claiming $\obj{Win}[k]$; if $\obj{Tail}\le k$, or if it meets a released lower slot or a sealed epoch, it gives up conservatively and seals epoch~$e$ ($\obj{Sealed}[e]\gets 1$, writing $(\mathsf{empty},L)$ to $\obj{State}[e,k]$ when $\obj{Tail}\le k$).
Each \DecHead{} runs in epochs $e_0$ and $e_0+1$, returning \EMPTY{} if both seal (\cref{fig:epochs}b).
Epoch~$e$ maintains max registers $\obj{Init}[e]$, $\obj{Ret}[e]$, and $\obj{Issued}[e]$; when $e$ seals at $t_{\mathrm{seal}}(e)$, slots below $m^*_e=\max(\obj{Init}[e],\obj{Ret}[e])$ are covered, epoch $e+1$ resumes from $\obj{Init}[e+1]\ge m^*_e$, and every slot in the carried window $[m^*_e,u_e]$, where $u_e$ is the largest slot whose owner passes the initial sealed check, is held ($H_e$) by a call still working in epoch~$e$ at $t_{\mathrm{seal}}(e)$, so $u_e-m^*_e+1=|H_e|\le n$ (\cref{fig:epochs}a, \cref{a:induct}).

With block width $W=n+1$ and $\beta^*_e=\lfloor m^*_{e-1}/W\rfloor$, from the start of epoch~$e$ on $\obj{Init}[e]$ stays inside the two blocks $\beta^*_e$ and $\beta^*_e+1$, so a caller's block index $\beta=\lfloor\obj{Init}[e]/W\rfloor$ starts in $\{\beta^*_e,\beta^*_e+1\}$.
Epoch $e\ge 1$ therefore allocates slots in two phases: \emph{Phase~1} scans below $(\beta+2)W$ via per-slot bits $\obj{Alloc}[e,c]$ (with a local $\var{skip}$ set for slots forced in epoch~$e-1$), and \emph{Phase~2} calls $\op{JumpTo}((\beta+2)W)$ on a per-epoch jumpable counter $\obj{Ctr}[e]$ (\cref{app:jump}).
A call drawing a slot in the overlap block $\beta^*_e+2$ from $\obj{Ctr}[e]$ tests its $\obj{Alloc}$ bit once and, if lost, increments $\beta$ and re-enters Phase~1, keeping every per-epoch cost linear in $n$ (\cref{app:bfi}).

\subsection{Putting everything together}\label{sec:together}

\begin{proof}[Proof of \cref{thm:main}]
For the upper bound, combine \cref{lem:reduction} with \cref{thm:bfi}, instantiating $\obj{EnqCount}$ and the snapshots inside $\obj{B}$ with the linear-time snapshot of Inoue, Masuzawa, Chen and Tokura~\cite{ICMT1994} ($\cU,\cS=O(n)$).
Every \Enq{} takes $O(n)$ steps and applies no test-and-set bit, and every \Deq{} takes $O(n)$ steps (and may also return its index by \cref{lem:reduction}).
Explicit upper bounds on the step counts are compiled in \cref{app:counts}.
The matching $n-1$ step lower bound for \Deq{} is \cref{prop:optimal} in \cref{sec:limits}.
\end{proof}

\begin{proof}[Proof of \cref{cor:common2}]
Let $\mathcal{T}$ be any deterministic object type of consensus number at least $2$.
Replacing each test-and-set bit of \cref{thm:main} by the standard gated binary-tree tournament of~\cite{AGTV1992,AWW1993} (built from registers and two-process consensus protocols over $\mathcal{T}$) implements $n$-process test-and-set in $O(\log n)$ steps (\cref{app:tournament}).
By \cref{lem:compose}, every queue operation takes $O(n\log n)$ steps, placing the FIFO queue in Common2.
Finally, each of fetch-and-add, swap, or a one-item stack simulates a test-and-set bit in one step ($\op{F\&A}(x,1)=0$, $\op{Swap}(x,1)=0$, or $\op{Pop}()\ne\EMPTY$), giving $O(n)$ steps per queue operation from registers and any of these types; for swap objects this is $\Theta(n)$ by \cref{prop:optimal}.
\end{proof}

\section{Lower bounds and limits on early ordering}\label{sec:limits}

This section states the matching $n-1$ step lower bound of \cref{thm:main}, summarizes the two parts of \cref{thm:limits} showing that early ordering of enqueues is impossible, and gives the space lower bound for single-use base objects.
Full proofs appear in \cref{app:lower,app:freeze,app:space}.

\subsection{\Deq{} requires \texorpdfstring{$n-1$}{n-1} steps}\label{sec:optimal-lb}

An object is \emph{historyless}~\cite{JTT2000} if every operation either never changes the object's state (\emph{trivial}) or overwrites it so that the resulting state depends only on that operation (\emph{nontrivial}).
Registers, test-and-set bits (with or without reset), and swap objects are historyless; fetch-and-add is not.

The classical perturbation lower bound of Jayanti, Tan and Toueg~\cite{JTT2000} does not apply verbatim to a FIFO queue, because perturbability requires every $p_n$-free execution to be perturbable, whereas an arbitrary queue execution may contain pending enqueues or empty out.
Instead, pre-filling the queue with $N=n\cdot 2^{n-2}+1$ distinct items ensures that subsequent dequeues behave like a restricted-use fetch-and-increment counter, to which the bounded perturbation method of Aspnes, Censor-Hillel, Attiya and Hendler~\cite[Theorem~2]{AACH2016} applies (\cref{app:optimal-lb}).

\begin{proposition}\label{prop:optimal}
Let $n\ge 2$, and let $\mathcal{I}$ be a deterministic linearizable $n$-process FIFO queue from historyless base objects in which every operation running alone from any reachable configuration terminates.
Then $\mathcal{I}$ has an execution in which some \Deq{} accesses at least $n-1$ distinct base objects.
\end{proposition}

The argument says nothing about \Enq{}, whose response is always \OK{} and therefore carries no information for a solo observer.
For comparison, Ellen, Hendler and Shavit~\cite{EHS2012} prove an $\Omega(n)$ lower bound on contention stalls for queues from arbitrary primitives, whereas Naderibeni and Ruppert~\cite{NR2023} implement a wait-free compare-and-swap queue taking $O(\log n)$ steps per \Enq{} and $O(\log^2 n+\log q)$ steps per \Deq{} on a queue of size~$q$.

\subsection{Enqueue indices have consensus number \texorpdfstring{$3$}{3}}\label{sec:indexed}

An \emph{indexed queue} is a FIFO queue whose $\Enq(v)$ returns its \emph{index}, the number of earlier \Enq{} operations (while $\Deq()$ still returns the front value or \EMPTY{}).
Adding \op{Peek} raises a queue's consensus number to $\infty$~\cite{Herlihy1991,HS2008}; because an indexed queue is neither readable nor read-modify-write, Ruppert's characterization~\cite{Ruppert2000} does not determine its consensus number directly.
\cref{thm:limits}(a) proves that its consensus number is exactly $3$.

For three processes, each process $p_i$ announces its input in $\obj{A}[i]$ and enqueues $i$.
The unique process receiving index~$0$ decides its own input; each loser marks a flag $\obj{Lost}[i]\gets 1$ and calls \Deq{}, either learning the winner directly if it performed the first \Deq{}, or identifying the winner by elimination once it sees the other loser's flag set (\cref{alg:cons3} in \cref{app:valency}).
Conversely, four processes cannot solve consensus from registers and indexed queues by a standard valency argument (\cref{app:valency}).
Together with Herlihy's $3$-process impossibility for registers and test-and-set~\cite[Theorem~4]{Herlihy1991} (\cref{lem:interfering}), an indexed queue lies outside Common2---in contrast to \Deq{} indices, which \cref{lem:reduction} provides at no extra cost.

\subsection{No queue eventually fixes its first element}\label{sec:freeze}

Fix $n\ge 3$ and a lock-free linearizable $n$-process queue $\mathcal{A}$ from registers, test-and-set bits, swap objects and fetch-and-increment objects.
In this subsection an execution is a sequence of \emph{events}: invocations, steps and responses.
An \emph{enqueue-only execution} is a finite or infinite execution of $\mathcal{A}$ in which only $p_1,p_2,p_3$ participate and each $p_i$ repeatedly calls $\Enq(i)$ (with $1,2,3$ encoded as distinct strings in $\{0,1\}^*$).

\begin{definition}\label{def:determines}
A finite enqueue-only execution $E$ with a completed \Enq{} \emph{determines} $v$ if, for every finite enqueue-only extension $E'$ of $E$ and every process $q$ idle at the end of $E'$, a solo \Deq{} by $q$ after $E'$ returns $v$.
\end{definition}

The property ruled out by \cref{thm:limits}(b) is weaker than the hypotheses of Attiya, Casta\~neda and Hendler~\cite[Theorem~8]{ACH2015} and Attiya, Casta\~neda and Enea~\cite[Theorem~26]{ACE2025}, which fix the first element within a number of operations bounded by a function of~$n$ (universal helping) or at once (strong linearizability), respectively.
We assume only that every infinite enqueue-only execution fixes it eventually; K\"onig's lemma upgrades this to a uniform event bound, so \cref{thm:limits}(b) is an eventual variant of these results over registers, test-and-set bits, swap objects and fetch-and-increment objects.

\begin{observation}\label{lem:uniform}
If every infinite enqueue-only execution has a finite prefix that determines a value, then there exists $D_0\in\N$ such that every finite enqueue-only execution with at least $D_0$ events has a prefix that determines a value.
\end{observation}

\begin{proof}
The set $U$ of finite enqueue-only executions having no determining prefix is prefix-closed, finitely branching (each of $p_1,p_2,p_3$ has at most one enabled next event), and by hypothesis has no infinite branch.
By K\"onig's lemma, $U$ must be finite, so any $D_0$ exceeding all lengths in $U$ works.
\end{proof}

From $D_0$, a valency argument~\cite{Herlihy1991} runs directly on enqueue-only executions: the value fixed for a solo \Deq{} plays the role of a decision and $D_0$ plays the role of wait-freedom.
At a critical configuration, the next steps of two of $p_1,p_2,p_3$ either commute (fetch-and-increment, or distinct objects), or one overwrites or leaves the object unchanged, so the third process cannot distinguish the two sides; its solo \Deq{} must then return the same value from both.
The proof and the corollary ruling out implementations that are strongly linearizable from some point on appear in \cref{app:freeze}.
(Attiya, Casta\~neda and Enea~\cite[full version, Theorem~1 and Corollary~12]{ACE2026} use the same kind of valency argument for standard strong linearizability and $n\ge 4$, and extend it to base objects that neither commute nor overwrite, including atomic stacks and $(n-2)$-window registers.)

\subsection{Unbounded allocation of single-use objects}\label{sec:space}

Both of our queues allocate fresh test-and-set bits for every item and never reset them.
A short valency argument (\cref{app:space}) shows that this is unavoidable for any base objects whose state can change at most once, even when the queue stays nearly empty.

\begin{proposition}\label{prop:space}
Let $\mathcal{Q}$ be a lock-free linearizable $n$-process queue ($n\ge 2$) from registers and base objects whose state changes at most once (such as never-reset test-and-set bits or one-shot consensus objects).
For every $m\in\N$, two processes have an execution of $\mathcal{Q}$, with all operations complete, containing $m$ \Enq{} and $2m$ \Deq{} operations in which the queue never holds more than one item and the states of at least $m$ non-register base objects whose state changes at most once change.
The same holds for stacks and bags.
\end{proposition}

Thus bounded-space implementations from Common2 primitives require base objects that can be reused, such as resettable test-and-set bits.
Since strongly linearizable implementations are linearizable, the same applies to the lock-free strongly linearizable bag from interfering objects asked for by Ellen and Sela~\cite[Section~8]{ES2025}, whose number of objects used must be bounded by a function of $n$ and the number of elements in the bag: it cannot be built from registers and base objects whose state changes at most once.

\section{Concluding remarks}\label{sec:open}

In our analysis, consecutive stable keys can differ by up to $n$, the readable fetch-and-increment probes up to $n$ bits, the simple queue makes up to $n$ attempts, the carried window of an epoch has width up to $n$, and the $O(n)$ step bound for \Deq{} matches our $n-1$ lower bound for historyless base objects (\cref{prop:optimal}).
The late-ordering paradigm itself stops at operations that expose order before dequeue time: returning \Enq{} indices already reaches consensus number~$3$ (\cref{thm:limits}(a)), adding \op{Peek} reaches consensus number~$\infty$~\cite{Herlihy1991,HS2008}, and for bounded-capacity queues \Enq{} must detect \textsf{FULL} states, which seems to prevent deferring enqueue order in the same way.

\paragraph{Open problems.}
\begin{enumerate}
\item \emph{Step complexity of \Enq{}.}
Does \Enq{} require $\Omega(n)$ steps from registers and historyless base objects, or is $o(n)$ possible?
Our lower bound (\cref{prop:optimal}) applies only to \Deq{}, and perturbation methods~\cite{JTT2000,AACH2016} say nothing about an operation whose response is always \OK{}.
Since our \Enq{} uses registers alone yet must make real-time order visible to later enqueuers, the register-only case is closely tied to the step complexity of long-lived timestamps.

\item \emph{Polynomial-size queues and separation from compare-and-swap.}
Does \Deq{} require $\Omega(n)$ steps from historyless base objects when the queue size is bounded by a polynomial in $n$?
Our lower bound (\cref{prop:optimal}) pre-fills the queue with $n\cdot 2^{n-2}+1$ items, and with $\mathrm{poly}(n)$ items the restricted-use method yields only $\Omega(\log n)$; meanwhile, the compare-and-swap queue of Naderibeni and Ruppert~\cite{NR2023} takes $O(\log^2 n+\log q)$ steps per \Deq{} on a queue of size $q$.
Settling the polynomial-size regime would decide whether historyless primitives are strictly separated from compare-and-swap for wait-free queues.

\item \emph{Bounded space.}
By \cref{prop:space}, never-reset test-and-set bits must be allocated without bound even at occupancy at most~$1$, and our registers also store integers growing with the execution length.
Is there a wait-free FIFO queue from bounded-size registers and resettable test-and-set bits whose space is bounded by a function of $n$ and the current queue size (as Naderibeni and Ruppert~\cite{NR2023} achieve with compare-and-swap)?

\item \emph{Other queue-like objects in Common2.}
Which related sequential data types of consensus number~$2$ belong to Common2?
Natural targets are min-priority queues over $\N$ (where \op{DeleteMin} faces starvation from ever-smaller keys) and double-ended queues, both without \op{Peek}, which have consensus number~$2$~\cite[Section~3.3]{Herlihy1991}~\cite[Appendix~J.3.4]{Aspnes2020}, and bounded-capacity queues without \op{Peek}, for those whose consensus number is~$2$.
\end{enumerate}

\bibliographystyle{plainnat}
\bibliography{references}

\appendix
\crefalias{section}{appendix}
\crefalias{subsection}{appendix}
\section{Deferred proofs and explicit step bounds}\label{app:deferred}

\subsection{The composition lemma}\label{app:compose}

\begin{proof}[Proof of \cref{lem:compose}]
Let $E'$ be a finite execution of $\mathcal{A}'$ whose events (high-level invocations, base-object steps, and high-level responses) are numbered $1,\dots,N$.
For each operation $c$ on an implemented sub-object $O_\lambda$ that executes at least one base step, let $f(c)$ and $l(c)$ denote the indices of its first and last base steps, and assign $c$ the open interval $(f(c)-\frac13,l(c)+\frac13)$ if $c$ completed, or $(f(c)-\frac13,N+1)$ if $c$ is pending.
Pending operations that take no step modify no base object and are discarded.

Because sub-object implementations use disjoint base objects and local variables, projecting $E'$ onto the implementation of $O_\lambda$ gives a valid execution of $O_\lambda$.
By linearizability of $O_\lambda$, some pending operations receive responses (the rest are dropped) and the kept operations admit a legal sequential order $\prec_\lambda$ extending their real-time order.
Whenever $c$ completes before $c'$ starts, $l(c)<f(c')$, so $c$'s interval lies strictly left of $c'$'s interval and $c\prec_\lambda c'$.

We now select a real timestamp $\ell(c)$ inside each kept operation $c$'s interval, distinct from all integers and from one another, respecting $\prec_\lambda$ for every $\lambda$.
Processing one sub-object $O_\lambda$ at a time in $\prec_\lambda$-order, pick $\ell(c)$ strictly above the maximum of the previously chosen timestamp for $O_\lambda$ and $c$'s own left endpoint $f(c)-\frac13$, and strictly below $c$'s own right endpoint and the right endpoint of every later operation's interval on $O_\lambda$.
This open range is nonempty: $c$'s left endpoint lies strictly below $c$'s right endpoint and below every later operation's right endpoint (no later operation completes before $c$ starts), and the previous timestamp was chosen below all of those right endpoints.
Avoiding the finitely many timestamps already placed for earlier sub-objects is always possible.

Form $E$ by placing the high-level events of $E'$ at their integer positions and one atomic event for each kept operation $c$ at $\ell(c)$ (carrying its actual or completed response).
Each $O_\lambda$ experiences the legal sequence $\prec_\lambda$.
Because each operation's interval sits between its process's surrounding events, every process performs the same sub-object operations with the same responses in the same order as in $E'$ (except possibly its final pending operation).
Thus $E$ is an atomic execution of $\mathcal{A}$ sharing the history, local states, and assertion outcomes of $E'$, proving the first claim.

For the second claim, suppose a high-level operation in $E'$ initiates a $(B+1)$-st sub-object operation or base-object step of some kind (with $B\ge 0$).
Apply the construction above to the prefix of $E'$ ending immediately before the first base step of that $(B+1)$-st operation (or before that base-object step): all earlier sub-object operations and base-object steps of that high-level operation are already complete, so its process is in the same local state as in $E'$, and appending the $(B+1)$-st operation as a single atomic event with its sequential response is legal.
The resulting atomic execution of $\mathcal{A}$ violates the bound $B$.
\end{proof}

\subsection{The max register}\label{app:maxreg}

\begin{proof}[Proof of \cref{lem:maxreg}]
Both operations take $n$ steps, and each register $R[q]$ is nondecreasing since $q$ writes $u\ge\var{mine}=R[q]$.
In a finite execution, keep every completed operation and every pending \op{MaxWrite} that executed its write, dropping all other pending operations.
For a kept \op{MaxWrite} $o$, let $u_o$ be the value it wrote and $m_o$ the maximum of $\var{mine}$ and the values it read; call $o$ \emph{raising} if $u_o>m_o$ (so $u_o$ equals its argument).
For a kept \op{ReadMax} $o$, let $u_o$ be its return value.
Order the kept operations lexicographically by key $(u_o,0,t)$ if $o$ is a raising \op{MaxWrite} writing at time $t$, and $(u_o,1,t)$ otherwise, where $t$ is $o$'s response time (or the execution length plus $o$'s process identifier if pending).

If $o_1\rt o_2$, then when $o_1$ returns some register holds at least $u_{o_1}$, which $o_2$ later reads or caches in $\var{mine}$; hence $u_{o_2}\ge u_{o_1}$, with $m_{o_2}\ge u_{o_2}$ (so $o_2$ is not raising) whenever $u_{o_2}=u_{o_1}$ and $o_2$ is a \op{MaxWrite}.
Since a raising $o_1$ writes before returning, $o_1$ gets a strictly smaller key than $o_2$, preserving $\rt$.
For legality, every nonzero key value $u$ was written to some register; its earliest write $w$ read (and cached) only strictly smaller values, so $m_w<u$ and $w$ is a raising $\op{MaxWrite}(u)$.
Thus each nonzero key block $u$ starts with raising $\op{MaxWrite}(u)$ calls followed by reads returning $u$ and non-raising writes with arguments at most $u$ (and key~$0$ has only reads returning~$0$ and writes of~$0$).
\end{proof}

\subsection{Readable fetch-and-increment}\label{app:fai}

\begin{code}{alg:fai}{Readable fetch-and-increment, code for process $p$.}
\noindent Shared: snapshot $\obj{C}$ over $\N$; max register $\obj{MaxDone}$; registers $\obj{Done}[r,c,q]$ for $r,q\in[n]$, $c\ge 1$, initially $\bot$; test-and-set bits $\obj{TS}[i]$, $i\in\N$. Local: $\var{myc}=0$, $\var{last}[1..n]=\vec 0$.
\begin{tabbing}
\lbl{}\=\quad\=\quad\=\quad\=\kill
$\FAI()$:\\
\lbl{F1}\> $\var{myc}\gets\var{myc}+1$; \ $\obj{C}.\op{Update}(p,\var{myc})$\\
\lbl{F2}\> $S\gets\obj{C}.\op{Scan}()$; \ $\kappa\gets|S|$\\
\lbl{F3}\> \textbf{for} $r=1,\dots,n$ \textbf{with} $S[r]>\var{last}[r]$: \ $\obj{Done}[r,S[r],p]\gets\kappa$; \ $\var{last}[r]\gets S[r]$\\
\lbl{F4}\> $\obj{MaxDone}.\op{MaxWrite}(\kappa)$\\
\lbl{F5}\> $k\gets\min$ of $\kappa$ and the non-$\bot$ values among $\obj{Done}[p,\var{myc},q]$, $q=1,\dots,n$\\
\lbl{F6}\> \textbf{for} $i=k-1$ \textbf{downto} $0$: \ \textbf{if} $\obj{TS}[i].\op{TAS}()=0$ \textbf{then return} $i$\\
\lbl{F7}\> \textbf{assert} false\\[2pt]
$\op{Read}()$:\\
\lbl{F8}\> \textbf{return} $\obj{MaxDone}.\op{ReadMax}()$
\end{tabbing}
\end{code}

\begin{proof}[Proof of \cref{lem:fai}]
By \cref{lem:compose}, consider an atomic execution in which $\obj{C}$ and $\obj{MaxDone}$ are atomic.
For a call $\delta=(p,c)$ that executes \li{F2}, let $S_\delta$ be its snapshot; if it executes \li{F5}, let $k(\delta)$ be its clamped index.
Scanned vectors are totally ordered and determined by their sums, and $(q,d)\in\items(S)$ holds exactly when $S$ is taken after the \op{Update} of $(q,d)$.

\emph{Done-coverage.}
Because $\var{last}[r]$ only increases, each register $\obj{Done}[r,d,p']$ is written at most once by $p'$.
If a call $\gamma$ of $p'$ executes \li{F4} with $d=S_\gamma[q]\ge 1$, then $\obj{Done}[q,d,p']$ already holds a value at most $|S_\gamma|$ before \li{F4} of $\gamma$: the first call $\gamma'$ of $p'$ whose snapshot has $q$-entry $d$ saw $\var{last}[q]<d$ at \li{F3} and wrote $|S_{\gamma'}|\le |S_\gamma|$.
Conversely, every value written to $\obj{Done}[q,d,\cdot]$ is the sum of a snapshot containing $(q,d)$, so $k(\delta)$ is always the sum of a snapshot containing $\delta$.

\emph{Termination and assertion \li{F7}.}
For any $m\ge 1$, every call $\delta$ with $k(\delta)\le m$ belongs to a snapshot of sum at most $m$, and all such snapshots lie inside the largest of them; hence at most $m$ calls satisfy $k(\delta)\le m$.
Suppose a call $\delta$ receives $1$ from all of $\obj{TS}[k(\delta)-1],\dots,\obj{TS}[0]$, and let $m\ge k(\delta)$ be least such that $\obj{TS}[m]$ is still $0$ after its last probe.
Each bit $\obj{TS}[i]$ with $i<m$ was won by a distinct call $w(i)\ne\delta$, since a call returns immediately upon winning.
If $k(w(i))>m$, then $w(i)$ probed and set $\obj{TS}[m]$ before $\obj{TS}[i]$.
Thus $w(0),\dots,w(m-1)$ and $\delta$ are $m+1$ distinct calls with $k\le m$, a contradiction.
Hence \li{F7} never fires and every $\FAI$ terminates in atomic executions.

\emph{Covering keys.}
Since all operations terminate, it suffices to linearize a complete atomic execution (\cref{sec:compose}), with $H$ calls to $\FAI$.
Each call $\delta$ wins a distinct value $\val(\delta)<k(\delta)\le H$, so $\val$ is a bijection onto $\{0,\dots,H-1\}$.
As in \cref{sec:blocks}, call a positive value $m$ held by $\obj{MaxDone}$ \emph{stable}, let $S^*_m$ be the snapshot of sum $m$ (with $S^*_0=\vec 0$), put $A_m=\items(S^*_m)$, and let $t_m$ be the first time $\obj{MaxDone}$ holds $m$.
For each call $\delta$, let $b(\delta)$ be the least stable $m$ with $\delta\in A_m$, and let $a(\delta)$ be the largest element of $\{0\}\cup\{\text{stable }m\}$ below $b(\delta)$.
Because $\obj{MaxDone}\ge |S_\delta|$ after \li{F4} of $\delta$, $b(\delta)$ exists and $t_{b(\delta)}$ occurs after the \op{Update} of $\delta$ and at or before \li{F4} of $\delta$.

\emph{Bounds on $k(\delta)$ and $\val(\delta)$.}
We establish two inequalities for every call $\delta=(p,c)$:
\begin{enumerate}[label=(\roman*)]
\item $k(\delta)\le b(\delta)$.
Let $b=b(\delta)$ and let $\gamma^*$, executed by $p^*$, be the call whose \li{F4} sets $\obj{MaxDone}$ to $b$ at $t_b$, so $S_{\gamma^*}=S^*_b$.
Before $t_b$, $\obj{MaxDone}$ holds only values below $b$, none of whose sets contain $\delta$; hence $\delta$ has not executed \li{F4} before $t_b$.
Thus $p$'s next \op{Update} occurs after $t_b$, giving $S^*_b[p]=c$.
By Done-coverage, $\obj{Done}[p,c,p^*]$ holds a value at most $b$ before $t_b$; $\delta$ reads it at \li{F5} after $t_b$, so $k(\delta)\le b$.

\item $a(\delta)\le \val(\delta)<b(\delta)$.
The upper bound is $\val(\delta)<k(\delta)\le b(\delta)$.
For $a=a(\delta)\ge 1$, each of the $a$ calls $\gamma\in A_a$ satisfies $b(\gamma)\le a$ and therefore $\val(\gamma)<a$.
Since $\val$ is injective, $A_a$ claims exactly the values $0,\dots,a-1$, and $\delta\notin A_a$ must have $\val(\delta)\ge a$.
Thus $b(\delta)$ is the least stable value above $\val(\delta)$.
\end{enumerate}

\emph{Probe bound.}
The first scan returning $S^*_{b(\delta)}$ occurs before $t_{b(\delta)}$, while $\obj{MaxDone}$ holds at most $a(\delta)$.
Applying \cref{lem:bracket} to $\obj{C}$ and $\obj{MaxDone}$ (lines \li{F1}, \li{F2}, \li{F4}) yields $S^*_{b(\delta)}[q]\le S^*_{a(\delta)}[q]+1$ for every $q$, so $b(\delta)-a(\delta)\le n$.
Therefore $\delta$ probes $k(\delta)-\val(\delta)\le b(\delta)-a(\delta)\le n$ test-and-set bits, all in $[a(\delta),b(\delta))$.
(In fact, the next call of $p$ updates $\obj{C}$ after $t_{b(\delta)}$, so it probes only bits at or above $b(\delta)$; each process applies each bit $\obj{TS}[i]$ at most once.)

\emph{Linearization and cost.}
Linearize each $\FAI$ call $\delta$ at $t_{b(\delta)}$ (breaking ties by $\val(\delta)$) and each $\op{Read}$ at its \op{ReadMax} step.
Every point lies strictly inside its operation's interval, so real-time order is respected.
By~(ii), the $\FAI$ calls appear in increasing order of $\val$.
A $\op{Read}$ at time $t$ returns the current value $M\le H$ of $\obj{MaxDone}$, which is $0$ or stable.
The $\FAI$ calls linearized before $t$ are those with $b(\delta)\le M$, which by~(ii) are exactly the $M$ calls with $\val(\delta)<M$.
Thus every operation returns the number of $\FAI$ calls linearized before it.
Finally, \li{F1}--\li{F5} take $\cU+\cS+3n$ register steps by \cref{lem:maxreg}, \li{F6} takes at most $n$ test-and-set operations, and \op{Read} takes $n$ steps (\cref{app:counts}).
\end{proof}

\subsection{The gated tournament}\label{app:tournament}

To implement an $n$-process test-and-set bit from registers and a deterministic type $\mathcal{T}$ of consensus number at least $2$ (\cref{cor:common2}), fix a balanced binary tree on leaves $1,\dots,n$ with an independent one-shot two-process consensus protocol $C_v$ (built from registers and fresh instances of $\mathcal{T}$ initialized to states of the protocol's choice) at each internal node $v$ (left child plays role $0$, right child role $1$), plus a monotone gate bit $\obj{done}$ (initially $0$).
To execute \op{TAS}, process $p$ reads $\obj{done}$ and returns $1$ if $\obj{done}=1$.
Otherwise $p$ walks from leaf $p$ to the root, running $C_v$ with its child role as input at each node $v$; upon losing any $C_v$, it sets $\obj{done}\gets 1$ and returns $1$.
If $p$ wins at the root, it sets $\obj{done}\gets 1$ and returns $0$.

This is the gated tournament of~\cite{AGTV1992,AWW1993} (see also~\cite[Section~23.2, Algorithm~23.3]{Aspnes2020}), with the gate set by every call that passes it before it returns; thus each process enters the tree at most once, and by agreement at most one process plays each role of each $C_v$ and at most one call returns $0$.
For types whose responses depend on the caller (ports), role~$0$ and role~$1$ of $C_v$ use port~$0$ and port~$1$ of the $\mathcal{T}$-objects at $v$: different processes may play a role in different executions, while each role is played at most once per execution (the usual convention; caller-oblivious types such as test-and-set, swap, fetch-and-add, and stacks need no ports).
Each $C_v$ has fixed inputs and is wait-free, so its execution tree is finitely branching with no infinite path; by K\"onig's lemma, $C_v$ takes at most a constant number of steps depending only on $\mathcal{T}$, giving $O(\log n)$ steps per \op{TAS}.
Linearizability follows the argument of~\cite[Fact~2]{AGTV1992} (see also~\cite[Section~23.2]{Aspnes2020}): every call returning $1$ responds after $\obj{done}=1$, hence after every gate-passing call was invoked; if no call returned $0$, then $\obj{done}$ was set after some $C_v$ completed, and the call whose role won a node $v^*$ closest to the root among the completed ones passed the gate and lost nowhere, so it is pending and can be placed first (cf.\ the proof of \cref{lem:uc-tas}).

\subsection{Explicit step bounds and single-writer registers}\label{app:counts}

\cref{tab:counts} collects explicit upper bounds on the number of steps for our adopted algorithms, counting every base-object step (register reads, register writes, and test-and-set operations).
Here $\cU$ and $\cS$ denote the costs of snapshot \op{Update} and \op{Scan}; for the single-writer snapshot of Afek et al.~\cite{AADGMS1993}, $\cU=n^2+2n+1$ and $\cS=n^2+2n$, so $\cU+\cS=2n^2+4n+1$.
Every max-register operation costs $n$ steps (\cref{lem:maxreg}).

\paragraph{Building blocks.}
\Publish{} (\cref{alg:core}) writes $\obj{ItemData}$, updates and scans $\obj{EnqCount}$, writes $\obj{PubSnap}$, and max-writes $\obj{MaxPub}$: $\cU+\cS+n+2$ steps ($0$ test-and-set).
In \cref{alg:fai}, \li{F1}, \li{F2}, and \li{F4} take $\cU+\cS+n$ steps, \li{F3} at most $n$ writes, \li{F5} $n$ reads, and \li{F6} at most $n$ test-and-set operations, totaling at most $\cU+\cS+4n$ steps; \op{Read} takes $n$ steps.
Lazy \OpenCut{} (\cref{lem:opencut}(3)) makes at most $3d-1\le 3n-1$ calls of \Closed{} (at most $2$ register steps each) and at most $d\le n$ test-and-set operations, totaling at most $6n-2$ register steps and $n$ test-and-set operations ($7n-2$ steps).

\paragraph{Simple queue (\cref{thm:simple}).}
In \cref{alg:simple}, one iteration of \li{D2} without padding costs $2n$ (\li{D3}) $+\ (\cU+\cS+4n)$ (\li{D4}) $+\ n$ (\li{D5}) $+\ (7n-2)$ (\li{D9}) $+\ 1$ (\li{D10}) $=\cU+\cS+14n-1$ steps.
Padding occurs only in the final iteration and adds at most $n-1$ calls of \Publish{} and $n-1$ reads of $\obj{MaxPub}$ (\cref{lem:padding}(2)).
With at most $n$ iterations (\cref{lem:retry}), a \Deq{} takes at most
\[
n(\cU+\cS+14n-1)+(n-1)(\cU+\cS+n+2)+(n-1)n=(2n-1)(\cU+\cS)+16n^2-n-2
\]
steps; with the snapshot of~\cite{AADGMS1993}, this is $4n^3+22n^2-3n-3$.

\paragraph{Optimal queue (\cref{thm:main}).}
In \cref{alg:linqueue}, \Deq{} executes $\obj{B}.\DecHead()$ followed by lazy \OpenCut{} ($7n-2$ steps) and one $\obj{ItemData}$ read, adding at most $7n-1$ steps.
By \cref{a:steps} in \cref{app:bfi} (with block size $W=n+1$), \DecHead{} takes at most $4(\cU+\cS)+145n+62$ register steps and $22n+24$ test-and-set operations, i.e., $4(\cU+\cS)+167n+86$ steps.
Adding $7n-1$ yields $4(\cU+\cS)+174n+85$ steps per \Deq{}; with the snapshot of~\cite{AADGMS1993}, this is $8n^2+190n+89$.

\begin{table}[!tb]
\centering
\small
\begin{tabular}{@{}lll@{}}
\toprule
\textbf{Implementation} & \textbf{\Enq{} (or \FAI{})} & \textbf{\Deq{} (or \op{Read})} \\
\midrule
Simple queue (\cref{thm:simple}) & $\cU+\cS+n+2$ & $(2n-1)(\cU+\cS)+16n^2-n-2$ \\
\quad with Afek et al.~\cite{AADGMS1993} & $2n^2+5n+3$ & $4n^3+22n^2-3n-3$ \\
Optimal queue (\cref{thm:main}) & $\cU+\cS+n+2$ & $4(\cU+\cS)+174n+85$ \\
\quad with Afek et al.~\cite{AADGMS1993} & $2n^2+5n+3$ & $8n^2+190n+89$ \\
Readable F\&I (\cref{lem:fai}) & $\cU+\cS+4n$ & $n$ \\
\bottomrule
\end{tabular}
\caption{Explicit upper bounds on the number of steps per operation for the adopted algorithms (including test-and-set operations).}
\label{tab:counts}
\end{table}

\paragraph{Single-writer registers.}
Max registers and the snapshots of~\cite{AADGMS1993,AR1998} already use single-writer registers.
Every other multi-writer register in our algorithms either holds at most one non-$\bot$ value throughout an execution ($\obj{PubSnap}[k]$, $\obj{Pub}[k]$ in \cref{app:jump}, where several processes may write the same value, and $\obj{State}[e,k]$ in \cref{app:bfi}, written at most once by the unique slot owner) or is a monotone bit ($\obj{Open}[r]$, $\obj{Sealed}[e]$, $\obj{Forced}[e,k]$).
Replacing any such register by $n$ single-writer copies (each process writes its own copy in $1$ step; a reader reads all $n$ copies in $n$ steps and returns any non-initial value) preserves linearizability.
Since each operation of the optimal queue performs $O(n)$ non-snapshot register steps, using~\cite{AADGMS1993} gives $O(n^2)$ steps for both operations, while using~\cite{AR1998} ($\cU,\cS=O(n\log n)$) gives $O(n\log n)$ steps for \Enq{} and $O(n^2)$ for \Deq{}.
Explicitly, charging $n$ steps per read of an $n$-copy register leaves \Enq{} unchanged at $\cU+\cS+n+2$ steps (since \Publish{} reads no multi-writer register) and gives at most $4(\cU+\cS)+66n^2+150n+43$ steps for \Deq{} in the optimal queue ($2n^2+5n+3$ and $74n^2+166n+47$ with~\cite{AADGMS1993}; verified in Lean as \texttt{queue\_upper}~(4) and \texttt{afek\_rows}~(3), \cref{app:formal}, R4).
Whether a strictly single-writer wait-free queue from registers and test-and-set bits can achieve $o(n^2)$ steps for \Deq{} remains open.

\section{Deferred lower-bound proofs}\label{app:lower}

\subsection{Step lower bound for \Deq{}}\label{app:optimal-lb}

We regard each operation as invoked at its first step (a zero-step operation is invoked and responds instantaneously).
For an execution $\beta$, let $c(\beta)$ and $d(\beta)$ denote the numbers of \Deq{} operations that return in $\beta$ and that are invoked in $\beta$, respectively.
Set $s=n-2$, $\Lambda=2^s$, and $N=\Lambda n+1$, and encode $0,\dots,N-1$ as distinct values in $\{0,1\}^*$.
Let $C$ be the configuration reached when $p_1$ runs solo and completes $\Enq(0),\dots,\Enq(N-1)$.
All executions below start from $C$, contain no steps by $p_n$, and consist exclusively of \Deq{} operations.
For such an execution $\beta$, let $\varphi(\beta)$ denote the solo execution (steps and responses) of a \Deq{} by $p_n$ starting after $\beta$.

\begin{claim}\label{clm:response}
If $d(\beta)\le N-1$, then the \Deq{} in $\varphi(\beta)$ returns an integer $i$ satisfying $c(\beta)\le i\le d(\beta)$.
\end{claim}

\begin{proof}
Linearize the full execution consisting of the $N$ enqueues, followed by $\beta$ and $\varphi(\beta)$.
All $N$ enqueues precede every \Deq{} in real time, so they appear first, in order $0,\dots,N-1$.
Let $i$ be the number of \Deq{} operations linearized before $p_n$'s \Deq{} $D$.
Every such \Deq{} was invoked in $\beta$, so $i\le d(\beta)\le N-1$; hence neither those dequeues nor $D$ see an empty queue, and $D$ returns $i$.
Every \Deq{} completing in $\beta$ precedes $D$ in real time, so $i\ge c(\beta)$.
\end{proof}

\begin{proof}[Proof of \cref{prop:optimal}]
Following~\cite[Theorem~2]{AACH2016}, we inductively construct executions $\alpha_r\lambda_r$ for $r=0,1,\dots$ with the following invariant: $\lambda_r$ consists of one step $\sigma_q$ by each process $q$ in a set $P_r\subseteq\{p_1,\dots,p_{n-1}\}$; each $\sigma_q$ is $q$'s enabled next step after $\alpha_r$ and applies a nontrivial operation to an object $O_q$; the objects $O_q$ ($q\in P_r$) are pairwise distinct and all accessed in $\varphi_r=\varphi(\alpha_r\lambda_r)$; and $d(\alpha_r\lambda_r)\le rn$.
(Since the steps of $\lambda_r$ act on distinct objects, their relative order in $\lambda_r$ is immaterial.)
Initialize $\alpha_0=\lambda_0=\varepsilon$ and $P_0=\emptyset$.

List the distinct base objects accessed in $\varphi_r$ in order of first access as $B^1_r,\dots,B^{i_r}_r$.
Set $b^j_r=1$ if $B^j_r=O_q$ for some $q\in P_r$ (call $B^j_r$ \emph{covered}), and $b^j_r=0$ otherwise.
Define the potential
\[
\Psi(r)=\sum_{j=1}^{i_r} b^j_r \frac{\Lambda}{2^j}.
\]
If $|P_r|=n-1$, then $\varphi_r$ accesses all $n-1$ distinct covered objects $O_q$, and we are done.
Otherwise choose a process $p_\ell\notin P_r\cup\{p_n\}$, and let $\gamma$ be the solo execution of $p_\ell$ from $\alpha_r$ in which $p_\ell$ completes its pending \Deq{} (if any) and then executes $n$ additional \Deq{} operations.
Because $\gamma$ does not alter the local states of processes in $P_r$, the concatenation $\alpha_r\gamma\lambda_r$ is a valid execution.

Compare $\varphi(\alpha_r\lambda_r)$ and $\varphi(\alpha_r\gamma\lambda_r)$:
\begin{itemize}
\item Every process in $\{p_1,\dots,p_{n-1}\}$ has at most one \Deq{} invoked in $\alpha_r\lambda_r$ that does not complete in $\alpha_r$, so $d(\alpha_r\lambda_r)\le c(\alpha_r)+n-1$.
\item $c(\alpha_r\gamma\lambda_r)\ge c(\alpha_r)+n$, while $d(\alpha_r\gamma\lambda_r)\le d(\alpha_r\lambda_r)+n\le (r+1)n$.
\end{itemize}
Whenever $r<\Lambda$, we have $(r+1)n\le \Lambda n=N-1$, so \cref{clm:response} ensures that $p_n$ returns at most $c(\alpha_r)+n-1$ after $\alpha_r\lambda_r$ and at least $c(\alpha_r)+n$ after $\alpha_r\gamma\lambda_r$.
Thus $\varphi(\alpha_r\gamma\lambda_r)\ne\varphi_r$.

Decompose $\gamma=\gamma'\sigma\gamma''$, where $\sigma$ is the first step of $\gamma$ such that $\varphi(\alpha_r\gamma'\sigma\lambda_r)\ne\varphi_r$ (so $\varphi(\alpha_r\gamma'\lambda_r)=\varphi_r$).
Let $B$ be the base object accessed by $\sigma$.
The configurations after $\alpha_r\gamma'\lambda_r$ and $\alpha_r\gamma'\sigma\lambda_r$ can differ only in $B$ and in the local states of $p_\ell$ and $P_r$, which are invisible to $p_n$.
Hence $\sigma$ must be nontrivial.
If $B$ were covered by some $q\in P_r$, then $\sigma_q$ in $\lambda_r$ (being nontrivial on a historyless object) would overwrite $\sigma$, making all object states identical and contradicting $\varphi(\alpha_r\gamma'\sigma\lambda_r)\ne\varphi_r$.
Thus $B$ is uncovered.
Because the two solo runs of $p_n$ differ while memory differs only at $B$, both runs agree until their first access to $B$, and $\varphi_r$ accesses $B$ (otherwise the two runs would coincide), so $B=B^k_r$ for some $k\le i_r$ with $b^k_r=0$.

Set $\varphi_{r+1}=\varphi(\alpha_r\gamma'\sigma\lambda_r)$.
Let $\lambda'$ consist of those steps $\sigma_q$ in $\lambda_r$ whose object $O_q$ is not accessed in $\varphi_{r+1}$, put $\alpha_{r+1}=\alpha_r\gamma'\lambda'$, and let $\lambda_{r+1}$ consist of $\sigma$ together with the remaining steps of $\lambda_r$.
Because $\sigma$ and the steps of $\lambda_r$ act on pairwise distinct objects and belong to distinct processes, $\alpha_{r+1}\lambda_{r+1}$ is an execution reaching the same memory state and $p_n$-state as $\alpha_r\gamma'\sigma\lambda_r$, so $\varphi(\alpha_{r+1}\lambda_{r+1})=\varphi_{r+1}$ and $d(\alpha_{r+1}\lambda_{r+1})=d(\alpha_r\gamma'\sigma\lambda_r)\le (r+1)n$.
The invariant holds at $r+1$ with $P_{r+1}\subseteq P_r\cup\{p_\ell\}$.

Since $\varphi_r$ and $\varphi_{r+1}$ agree up to their first access to $B$, we have $B^j_{r+1}=B^j_r$ for all $j\le k$.
Every $B^j_r$ with $j<k$ remains accessed in $\varphi_{r+1}$ and keeps the same coverage bit, while $B^k_{r+1}=B$ flips from $0$ to $1$:
\[
\Psi(r+1)\ \ge\ \sum_{j<k} b^j_r\frac{\Lambda}{2^j}+\frac{\Lambda}{2^k}\ >\ \sum_{j<k} b^j_r\frac{\Lambda}{2^j}+\sum_{j=k+1}^{i_r}\frac{\Lambda}{2^j}\ \ge\ \Psi(r).
\]
If the construction ran through $r=0,\dots,\Lambda$ without ever hitting $|P_r|=n-1$ and with $i_r\le s$ throughout, then every $\Psi(r)$ would be an integer in $\{0,1,\dots,\Lambda-1\}$ (since $\sum_{j=1}^s \Lambda/2^j=\Lambda-1$), starting at $\Psi(0)=0$ and strictly increasing $\Lambda$ times, which is impossible.
Hence some $\varphi_r$ accesses at least $s+1=n-1$ distinct base objects.
\end{proof}

\subsection{Valency preliminaries and the indexed queue}\label{app:valency}

\begin{code}{alg:cons3}{Three-process consensus from an indexed queue, code for $p_i$, $i\in\{1,2,3\}$, with input $v$.}
\noindent Shared: indexed queue $\obj{Q}$, initially empty; registers $\obj{A}[1..3]$, initially $\bot$, and $\obj{Lost}[1..3]$, initially $0$.
\begin{tabbing}
\lbl{}\=\quad\=\quad\=\quad\=\kill
\lbl{X1}\> $\obj{A}[i]\gets v$; \ $r\gets\obj{Q}.\Enq(i)$\\
\lbl{X2}\> \textbf{if} $r=0$ \textbf{then return} $v$\\
\lbl{X3}\> $\obj{Lost}[i]\gets 1$; \ $x\gets\obj{Q}.\Deq()$\\
\lbl{X4}\> \textbf{if} $\obj{Lost}[j]=1$ for some $j\ne i$ \textbf{then return} $\obj{A}[\ell]$, where $\{i,j,\ell\}=\{1,2,3\}$\\
\lbl{X5}\> \textbf{return} $\obj{A}[x]$
\end{tabbing}
\end{code}

\begin{proof}[Proof of \cref{thm:limits}(a), three-process protocol]
\cref{alg:cons3} is loop-free and hence wait-free.
Let $p_w$ be the unique process whose \Enq{} is applied to $\obj{Q}$ first.
Then $p_w$ alone receives $r=0$, decides its own input $v_w$ at \li{X2}, and never sets $\obj{Lost}[w]$.
It wrote $\obj{A}[w]\gets v_w$ before its \Enq{}, hence before every step another process takes after its own \Enq{}.

At most two other processes reach \li{X3}, set their $\obj{Lost}$ bits, and dequeue.
Because each dequeues after its own \Enq{}, the first \Deq{} applied to $\obj{Q}$ returns $w$.
Let $p_i$ perform that first \Deq{}.
If $p_i$ sees $\obj{Lost}[j]=1$ at \li{X4}, then $j\ne w$ and the remaining index is $\ell=w$; otherwise $p_i$ reaches \li{X5} with $x=w$.
Either way $p_i$ returns $\obj{A}[w]=v_w$.
If a second loser $p_{i'}$ reaches \li{X4}, it does so after $p_i$ set $\obj{Lost}[i]\gets 1$, and $i$ is the only index other than $i'$ whose $\obj{Lost}$ bit can be $1$; thus $p_{i'}$ identifies the remaining index $\ell=w$ and returns $\obj{A}[w]=v_w$.
\end{proof}

In \emph{consensus}, each process receives an input and must halt with a decision such that all decisions agree and equal some process's input.
The \emph{consensus number} of a type is the largest $k$ for which $k$ processes can solve wait-free consensus from registers and objects of that type initialized to states of the protocol's choice (or $\infty$ if no largest $k$ exists)~\cite{Herlihy1991}.

Consider a wait-free binary protocol starting from a configuration $C_0$ that never produces two different decisions.
An execution \emph{decides} $v\in\{0,1\}$ if some process decides $v$ during it.
A configuration $C$ is \emph{$v$-valent} if every execution from $C$ decides only $v$, and \emph{bivalent} if some execution decides $0$ and another decides $1$.
Write $C\sigma$ for the configuration after process $p$ takes its enabled step $\sigma$ in $C$.

\begin{observation}[Critical configuration]\label{lem:critical}
If $C_0$ is bivalent, there exist a bivalent configuration $C$ reachable from $C_0$ and distinct processes $p,q$ whose next steps $\sigma_p,\sigma_q$ in $C$ access the same base object, such that $C\sigma_p$ is $0$-valent and $C\sigma_q$ is $1$-valent.
\end{observation}

\begin{proof}
This is the standard critical-configuration argument from the proofs of~\cite[Theorems~2 and~4]{Herlihy1991}: extending $C_0$ by bivalence-preserving steps must stop by wait-freedom, and steps of two processes on distinct objects commute.
\end{proof}

We repeatedly use the \emph{indistinguishability fact}: if two configurations agree on all base objects and on the local state of some process $y$, they cannot have opposite valences, since $y$ running solo decides the same value from both.

A \emph{swap object} supports $\op{Swap}(v)$, overwriting its value with $v$ and returning the old value; a \emph{fetch-and-increment object} supports $\FAI$, incrementing its integer and returning the old value.
A base object is \emph{readable} if it also supports a state-preserving \op{Read} operation.

\begin{lemma}[{\cite[Theorem~4]{Herlihy1991}}]\label{lem:interfering}
Three processes cannot solve wait-free consensus using registers and readable test-and-set bits, swap objects, and fetch-and-increment objects.
\end{lemma}

\begin{proof}[Proof of \cref{thm:limits}(a), four-process impossibility]
We show that for every choice of initial states, $p_1,\dots,p_4$ cannot solve wait-free binary consensus from registers and indexed queues; suppose for a contradiction that a protocol does.
Assigning input $0$ to $p_1$ and $1$ to $p_2,p_3,p_4$ yields a bivalent initial configuration.
Apply \cref{lem:critical} to obtain $C,p,q$ and steps $\sigma_p,\sigma_q$ accessing a shared object $X$, and let $r,t$ be the remaining two processes.
If $X$ is a register, then either one step is a read (leaving $X$ unchanged) or both are writes (the second overwriting the first), so as in~\cite[Theorem~2]{Herlihy1991} either $C\sigma_p\sigma_q$ and $C\sigma_q$ or $C\sigma_q\sigma_p$ and $C\sigma_p$ agree on all objects and on $r$, contradicting indistinguishability.

Thus $X$ is an indexed queue $\obj{Q}$ in some state $(s,c)$.
We check the operation pairs:
\begin{itemize}
\item If one step, say $\sigma_p$, is a \Deq{} and $s=\varepsilon$, it leaves $\obj{Q}$ unchanged, so $C\sigma_p\sigma_q$ and $C\sigma_q$ agree on all objects and on $r$.
\item If both steps are \Deq{} and $s\ne\varepsilon$, both orders remove the same two items (or, if $|s|=1$, the sole item, the other \Deq{} returning \EMPTY{}), so $C\sigma_p\sigma_q$ and $C\sigma_q\sigma_p$ agree on all objects and on $r$.
\item If one step is $\Enq(v)$ and the other is \Deq{} with $s\ne\varepsilon$, the \Deq{} removes the head of $s$ in both orders, so $C\sigma_p\sigma_q$ and $C\sigma_q\sigma_p$ agree on all objects and on $r$.
\end{itemize}
All three cases violate indistinguishability.
Therefore $\sigma_p=\Enq(u)$ and $\sigma_q=\Enq(v)$, leaving $\obj{Q}$ in states $(su,c+1)$ in $C\sigma_p$ and $(sv,c+1)$ in $C\sigma_q$, while all other objects and the local states of $r,t$ agree.

Now run $r$ solo from $C\sigma_p$ until $r$ either decides or is poised to apply a \Deq{} to $\obj{Q}$ with $u$ at its head, and replay the exact same steps of $r$ from $C\sigma_q$.
By induction on the steps of $r$, $\obj{Q}$ holds $(s'uw,c+1+|w|)$ and $(s'vw,c+1+|w|)$ respectively (for a suffix $s'$ of $s$ and a sequence $w$ enqueued by $r$), so every \Enq{} returns the same index and every \Deq{} while $s'\ne\varepsilon$ returns the same head; thus $r$ sees identical responses in both runs.
If $r$ decides, it decides identically from $0$-valent $C\sigma_p$ and $1$-valent $C\sigma_q$, impossible.
Otherwise, letting $r$ take its poised \Deq{} (which removes $u$ and $v$, respectively) brings $\obj{Q}$ to $(w,c+1+|w|)$ in both runs with all other objects identical and $t$ untouched---contradicting the indistinguishability fact for $t$.
\end{proof}

\section{Greedy packing, lower-bounded \OpenCut{}, and a jumpable counter}\label{app:jump}

This appendix builds the \emph{jumpable counter} used in every epoch $e\ge 1$ of the bounded fetch-and-increment object (\cref{app:bfi}).
A jumpable counter stores $x\in\N$ (initially $0$) and supports $\FAI()$, which returns $x$ and sets $x\gets x+1$, and $\op{JumpTo}(m)$, which sets $x\gets\max(x,m)$.
Its $\FAI$ reuses the nested published prefixes of \cref{sec:core}, assigning values through greedy packing (\cref{lem:packing}) and a lower-bounded variant of \OpenCut{} (\cref{lem:opencutlb}).

\subsection{Greedy packing}

For a finite set $P\subseteq\N$ and $t\in\N$, let $b(P,t)=\min\{x\ge t:x\notin P\}$ be the first free integer at or above $t$.
\emph{Inserting} $t$ into $P$ replaces $P$ by $P\cup\{b(P,t)\}$.
The \emph{packing} $P(A)$ of a finite multiset $A$ over $\N$ is obtained from $\emptyset$ by inserting the elements of $A$ one by one.
For finite multisets $A\subseteq B$ and $u\in\N$, the \emph{surplus}
\[
s_u(A,B)=\bigl|(P(B)\setminus P(A))\cap[u,\infty)\bigr|-\bigl|\{t\in B\setminus A:t\ge u\}\bigr|
\]
(counting multiplicities in $B\setminus A$) measures how many extra values at or above $u$ the elements of $B\setminus A$ occupy due to collisions below $u$.

\begin{lemma}[Greedy packing]\label{lem:packing}
Let $A\subseteq B\subseteq C$ be finite multisets over $\N$.
\begin{enumerate}[label=(\roman*)]
\item $P(A)$ is independent of insertion order. If the elements of $A$ in sorted order are $t_1\le\dots\le t_r$, then $P(A)=\{v_1<\dots<v_r\}$ with $v_1=t_1$ and $v_i=\max(t_i,v_{i-1}+1)$. Every $t\in A$ lies in $P(A)$, and $P(A)\subseteq P(B)$.
\item If $[x,y)$ is a maximal contiguous interval contained in $P(A)$, then $x\in A$.
\item $s_u(A,B)\ge 0$, $s_u(A,C)=s_u(A,B)+s_u(B,C)$, and $s_u(\emptyset,A)=0$ whenever $u\notin P(A)$.
\end{enumerate}
\end{lemma}

\begin{proof}
\emph{(i)} It suffices to verify that inserting $t\le t'$ into any finite set $P$ commutes.
Set $x=b(P,t)$ and $x'=b(P,t')$.
If $x<t'$, then adding $x$ leaves $b(P,t')=x'$ unchanged and adding $x'\ne x$ leaves $b(P,t)=x$ unchanged, so both orders produce $P\cup\{x,x'\}$.
If $x\ge t'$, then $[t',x)\subseteq[t,x)\subseteq P$, so $x'=x$; after either first insertion, $[t,x]$ is completely occupied, and the second insertion adds $b(P,x+1)$ in both orders.

Now insert $t_1\le\dots\le t_r$ in sorted order.
If $t_i\le v_{i-1}$, let $v_j,\dots,v_{i-1}$ be the maximal run of consecutive integers ending at $v_{i-1}$; then $j=1$ or $v_j>v_{j-1}+1$, so $v_j=t_j\le t_i$ and $[t_i,v_{i-1}]$ is fully occupied.
Hence the $i$-th insertion adds $\max(t_i,v_{i-1}+1)$.
Every $t\in A$ is either added directly or already present, so $t\in P(A)$, and $P(B)$ results from further insertions into $P(A)$.

\emph{(ii)} If $x=v_i$ and $x-1\notin P(A)$, then $i=1$ or $v_i>v_{i-1}+1$, so $v_i=t_i\in A$.

\emph{(iii)} Inserting one element $t$ into $B$ changes $s_u(A,B)$ by $\mathbf{1}[b(P(B),t)\ge u]-\mathbf{1}[t\ge u]\ge 0$, and $s_u(A,A)=0$.
Additivity follows from $P(A)\subseteq P(B)\subseteq P(C)$.
Finally, suppose $u\notin P(A)$.
If no $v_i>u$, both counts vanish.
Otherwise let $i$ be least with $v_i>u$; then $i=1$ or $v_{i-1}<u<v_i$, so $v_i=t_i$, and $v_j\ge u$ holds for the exact same indices $j\ge i$ as $t_j\ge u$.
\end{proof}

We represent a finite set $P$ as the sorted list of its maximal intervals; by \cref{lem:packing}(i), inserting $t$ finds $b(P,t)$ and merges adjacent intervals as needed.

\subsection{Lower-bounded \OpenCut{}}

Let $\mathcal{R}$ be a countable set of \emph{requests}, each $\gamma\in\mathcal{R}$ carrying a \emph{tag} $t_\gamma\in\N$.
Let $\emptyset=A_0\subsetneq A_{k_1}\subsetneq\dots\subsetneq A_{k_M}\subseteq\mathcal{R}$ be a nested chain with $|A_k|=k$ for every $k\in\Kst_{\mathrm{all}}=\{k_1,\dots,k_M\}$, and let $\Kst\subseteq\Kst_{\mathrm{all}}$ contain $k_M$.
Write $P_k=P(\{t_\gamma:\gamma\in A_k\})$ and $s_u(a,b)=s_u(A_a,A_b)$ (using the multiset of tags).
By \cref{lem:packing}(i), $P_a\subseteq P_b$ and $|P_b\setminus P_a|=b-a$ for $a\le b$ in $\{0\}\cup\Kst_{\mathrm{all}}$.

A call of \proc{OpenCutLB} (\cref{alg:jump}, left) serves a single request $\gamma$ and returns a value $v\ge t_\gamma$, using monotone bits $\obj{Open}[r]$ ($r\ge 1$) and test-and-set bits $\obj{Val}[v]$ ($v\in\N$).
For a call $\alpha$ serving $\gamma_\alpha$, define
\[
a^*_\alpha=\max\bigl(\{0\}\cup\{K\in\Kst:\gamma_\alpha\notin A_K\}\bigr),\qquad b^*_\alpha=\min\{K\in\Kst:\gamma_\alpha\in A_K\},\qquad d_\alpha=b^*_\alpha-a^*_\alpha.
\]
We assume every call $\alpha$ satisfies:
\begin{enumerate}[label=(A\arabic*)]
\item the requests $\gamma_\alpha$ of distinct calls are distinct and lie in $A_{k_M}$;
\item $1\le\var{lo}_\alpha\le b^*_\alpha\le\var{hi}_\alpha\le k_M$, with $\var{lo}_\alpha\le a^*_\alpha$ if $a^*_\alpha\ge 1$ and $\var{lo}_\alpha=1$ if $a^*_\alpha=0$;
\item $\{0\}\cup(\Kst\cap[\var{lo}_\alpha,\var{hi}_\alpha])\subseteq\var{keys}_\alpha\subseteq\{0\}\cup\Kst_{\mathrm{all}}$, and for each $r\in\var{keys}_\alpha$ the call knows $P_r$ and the bit $\var{in}_r=[\gamma_\alpha\in A_r]$.
\end{enumerate}

\begin{code}{alg:jump}{Lower-bounded \OpenCut{} (left) and the jumpable counter (right), code for process $p$.}
\footnotesize
\begin{minipage}[t]{0.47\linewidth}
\begin{tabbing}
\lbl{}\=\quad\=\quad\=\quad\=\kill
$\proc{OpenCutLB}(t,\var{lo},\var{hi},\var{keys},(P_r),(\var{in}_r))$:\\
\lbl{G1}\> \textbf{for} $r=\var{lo}..\var{hi}$ \textbf{with} $r\notin\var{keys}$:\\
\>\> $\obj{Open}[r]\gets 1$\\
\lbl{G2}\> $b\gets\min\{r\in\var{keys}:r\ge 1,\ \var{in}_r\}$\\
\> $a\gets b-1$; \ $\var{tried}\gets\emptyset$\\
\lbl{G3}\> \textbf{loop}\\
\lbl{G4}\>\> \textbf{loop}\\
\>\>\> \textbf{while} $a\ge\var{lo}$ \textbf{and} $\obj{Open}[a]=1$: $a\gets a-1$\\
\>\>\> \textbf{while} $b\le\var{hi}$ \textbf{and} $\obj{Open}[b]=1$: $b\gets b+1$\\
\>\>\> \textbf{assert} $b\le\var{hi}$\\
\>\>\> \textbf{if} $a<\var{lo}$: $a'\gets 0$; \textbf{break}\\
\>\>\> \textbf{if} $\obj{Open}[a]=0$: $a'\gets a$; \textbf{break}\\
\>\>\> $a\gets a-1$\\
\lbl{G5}\>\> $C\gets\{v\in P_b\setminus P_{a'}:v\ge t,\ v\notin\var{tried}\}$\\
\>\> \textbf{assert} $C\ne\emptyset$\\
\lbl{G6}\>\> $v\gets\min C$; \ $\var{tried}\gets\var{tried}\cup\{v\}$\\
\>\> \textbf{if} $\obj{Val}[v].\op{TAS}()=0$ \textbf{then return} $v$
\end{tabbing}
\end{minipage}\hfill
\begin{minipage}[t]{0.50\linewidth}
\begin{tabbing}
\lbl{}\=\quad\=\quad\=\quad\=\kill
$\op{JumpTo}(m)$: \ $\obj{MaxJump}.\op{MaxWrite}(m)$\\[2pt]
$\FAI()$:\\
\lbl{J1}\> $t\gets\obj{MaxJump}.\op{ReadMax}()$; \ $c\gets\var{myc}\gets\var{myc}+1$\\
\> $\obj{Tag}[p,c]\gets t$\\
\lbl{J2}\> $\obj{C}.\op{Update}(p,c)$; \ $S\gets\obj{C}.\op{Scan}()$; \ $\kappa\gets|S|$\\
\lbl{J3}\> $M'\gets\obj{Top}.\op{ReadMax}()$\\
\lbl{J4}\> \textbf{if} $\kappa>M'$:\\
\>\> $(S',P')\gets(\vec 0,\emptyset)$ if $M'=0$, else $\obj{Pub}[M']$\\
\>\> \textbf{for} $q$ \textbf{with} $S[q]>S'[q]$:\\
\>\>\> \textbf{assert} $S[q]=S'[q]+1$\\
\>\>\> insert $\obj{Tag}[q,S[q]]$ into $P'$\\
\>\> $\obj{Pub}[\kappa]\gets(S,P')$\\
\lbl{J5}\> \textbf{for} $r$ \textbf{with} $S[r]>\var{last}[r]$:\\
\>\> $\obj{Done}[r,S[r],p]\gets\kappa$; \ $\var{last}[r]\gets S[r]$\\
\lbl{J6}\> \textbf{if} $\kappa>M'$: $\obj{Top}.\op{MaxWrite}(\kappa)$\\
\lbl{J7}\> $k\gets\min$ of $\kappa$ and non-$\bot$ $\obj{Done}[p,c,q]$, $q\in[n]$\\
\lbl{J8}\> $M\gets\obj{Top}.\op{ReadMax}()$\\
\> $\var{lo}\gets\max(1,k-n)$; \ $\var{hi}\gets\min(M,k+n-1)$\\
\lbl{J9}\> \textbf{for} $r=\var{lo}\dots\var{hi}$: $v_r\gets\obj{Pub}[r]$\\
\> $\var{keys}\gets\{0\}\cup\{r\in[\var{lo},\var{hi}]:v_r\ne\bot\}$\\
\> $(S_0,P_0,\var{in}_0)\gets(\vec 0,\emptyset,\mathit{false})$\\
\> \textbf{for} $r\in\var{keys}\setminus\{0\}$: $(S_r,P_r)\gets v_r$; \ $\var{in}_r\gets[S_r[p]\ge c]$\\
\lbl{J10}\> \textbf{return} $\proc{OpenCutLB}(t,\var{lo},\var{hi},\var{keys},(P_r),(\var{in}_r))$
\end{tabbing}
\end{minipage}
\end{code}

Line \li{G4} re-reads $\obj{Open}[a]$ after finishing the upward scan for $b$, ensuring that both endpoints of the resulting bracket $(a',b)$ are simultaneously closed at the time of the final $\obj{Open}[b]$ read.

\begin{lemma}\label{lem:opencutlb}
In every finite atomic execution where all calls satisfy (A1)--(A3):
\begin{enumerate}[label=(\arabic*)]
\item $\obj{Open}[K]=0$ throughout for every $K\in\Kst$, and no assertion fails;
\item every completed call $\alpha$ returns a value $v_\alpha\in(P_{b^*_\alpha}\setminus P_{a^*_\alpha})\cap[t_{\gamma_\alpha},\infty)$, distinct calls return distinct values, and $v_\alpha<b(P_K,t_{\gamma_\alpha})$ for every $K\in\Kst$ with $K\ge b^*_\alpha$;
\item every call executes at most $d_\alpha$ iterations of \li{G3}, at most $\var{hi}_\alpha-\var{lo}_\alpha$ writes, at most $6d_\alpha$ reads, and at most $d_\alpha$ test-and-set operations.
\end{enumerate}
\end{lemma}

\begin{proof}
\emph{Bracket bounds.}
By (A3), \li{G1} never opens any $K\in\Kst$, proving the first clause of~(1).
Let $b_0$ be the key selected at \li{G2}; since $b^*_\alpha\in\var{keys}_\alpha$ and the chain is nested, $a^*_\alpha<b_0\le b^*_\alpha$.
If $a^*_\alpha\ge 1$, then $\var{lo}_\alpha\le a^*_\alpha$ by (A2) and $\obj{Open}[a^*_\alpha]=0$, so $a$ never drops below $a^*_\alpha$; if $a^*_\alpha=0$, trivially $a'\ge 0$.
In particular, $b_0\ge\var{lo}_\alpha$ (since $a^*_\alpha<b_0$ and by (A2) either $\var{lo}_\alpha\le a^*_\alpha$ when $a^*_\alpha\ge 1$ or $\var{lo}_\alpha=1$ when $a^*_\alpha=0$), and $a<\var{lo}_\alpha$ can occur only with $a^*_\alpha=0$, $\var{lo}_\alpha=1$, and $a=0$ (so setting $a'\gets 0$ leaves $a'=a=0$).
Since $\obj{Open}[b^*_\alpha]=0$, $b$ never exceeds $b^*_\alpha\le\var{hi}_\alpha$, so the first assertion passes.
Every key in $[\var{lo}_\alpha,\var{hi}_\alpha]\setminus\var{keys}_\alpha$ was opened at \li{G1}, so upon leaving \li{G4} both $a'$ and $b$ belong to $\var{keys}_\alpha$, with $a'<b_0\le b$, $\gamma_\alpha\notin A_{a'}$, and $\gamma_\alpha\in A_b$.
Thus every probed value lies in $P_{b^*_\alpha}\setminus P_{a^*_\alpha}$, which has $d_\alpha$ elements.

\emph{Closed pairs and nesting.}
Call $r\in\{0\}\cup\Kst_{\mathrm{all}}$ \emph{closed} at time $\tau$ if $r=0$ or $\obj{Open}[r]=0$ at $\tau$.
When a call exits \li{G4} with bracket $(a',b)$, let $\tau$ be the time of its last read of $\obj{Open}[b]$; because the confirming read $\obj{Open}[a']=0$ (if $a'\ge 1$) follows $\tau$ and bits are monotone, both $a'$ and $b$ are closed at $\tau$.
For any call $\beta$ that wins $\obj{Val}[v_\beta]$, let $\tau^*(\beta)$ and $(a_\beta,b_\beta)$ be this time and bracket in its winning iteration.

We claim that whenever $a<b$ are closed at $\tau$, $\tau^*(\beta)\le\tau$, and $v_\beta\in P_b\setminus P_a$, we have $a\le a_\beta<b_\beta\le b$ and hence $\gamma_\beta\in A_b\setminus A_a$.
Indeed, setting $f(v)=\min\{k:v\in P_k\}$, both intervals $(a,b]$ and $(a_\beta,b_\beta]$ contain $f(v_\beta)$, so they overlap.
If nesting failed, some $x\in\{a,b\}$ would satisfy $a_\beta<x<b_\beta$ (and $x\ge 1$).
Since $a_\beta=0$ implies $a^*_\beta=0$ and $\var{lo}_\beta=1$, we have $x\ge\var{lo}_\beta$ in all cases.
Because $\beta$ widened $(b_0-1,b_0)$ by one key at a time, it read $\obj{Open}[x]=1$ before $\tau^*(\beta)\le\tau$, contradicting that $x$ is closed at $\tau$.

\emph{Surplus invariant.}
For $a<b$ closed at $\tau$ and $u\in\N$, let $\mathrm{Act}_u(a,b;\tau)$ be the set of values $v\in(P_b\setminus P_a)\cap[u,\infty)$ whose winner $\beta$ has $t_{\gamma_\beta}<u$ and $\tau^*(\beta)\le\tau$.
We prove $|\mathrm{Act}_u(a,b;\tau)|\le s_u(a,b)$ by induction on the distinct times $\tau^*$.
The left side changes only at $\tau=\tau^*(\beta)$ by inserting $v^*=v_\beta$ when $v^*\in(P_b\setminus P_a)\cap[u,\infty)$ and $t_\beta=t_{\gamma_\beta}<u$.
By nesting ($a\le a_\beta<b_\beta\le b$), additivity of $s_u$ (\cref{lem:packing}(iii)), and the induction hypothesis on $(a,a_\beta)$ and $(b_\beta,b)$, it suffices to prove $|Y|+1\le s_u(a_\beta,b_\beta)$ for $Y=\mathrm{Act}_u(a_\beta,b_\beta;\tau^-)$.

Let $X=(P_{b_\beta}\setminus P_{a_\beta})\cap[t_\beta,u)$.
Since $\beta$ chose $v^*=\min C\ge u$, every $w\in X$ was probed and lost by $\beta$ earlier, so its winner $\delta_w$ satisfies $\tau^*(\delta_w)<\tau$ and $t_{\gamma_{\delta_w}}\le w<u$.
Partition the disjoint union $X\cup Y$ by winner tag: values whose winner has tag below $t_\beta$ belong to $\mathrm{Act}_{t_\beta}(a_\beta,b_\beta;\tau^-)$ (at most $s_{t_\beta}(a_\beta,b_\beta)$ by induction); the remaining winners are distinct calls other than $\beta$ with tags in $[t_\beta,u)$, whose requests lie in $A_{b_\beta}\setminus A_{a_\beta}$ by nesting.
Writing $N_{[x,y)}$ for the number of requests in $A_{b_\beta}\setminus A_{a_\beta}$ with tags in $[x,y)$, and counting $\gamma_\beta$ as well,
\[
|X|+|Y|+1\le s_{t_\beta}(a_\beta,b_\beta)+N_{[t_\beta,u)}=|X|+s_u(a_\beta,b_\beta),
\]
where the equality splits the definition of surplus at $u$.

\emph{Completion of (1)--(3).}
When $\alpha$ exits \li{G4} at time $\tau$ with bracket $(a',b)$ and $u=t_{\gamma_\alpha}$, the tried values in $(P_b\setminus P_{a'})\cap[u,\infty)$ have distinct winners $\delta\ne\alpha$ with $\tau^*(\delta)<\tau$.
At most $s_u(a',b)$ have tag below $u$ (by the surplus invariant) and at most $N_{[u,\infty)}-1$ have tag at least $u$ (by nesting, excluding $\gamma_\alpha\in A_b\setminus A_{a'}$).
Their sum is $|(P_b\setminus P_{a'})\cap[u,\infty)|-1$, so $C\ne\emptyset$ and \li{G5} never fails.
The returned value lies in $(P_{b^*_\alpha}\setminus P_{a^*_\alpha})\cap[u,\infty)$ and values are distinct.
For any $K\in\Kst$ with $K\ge b^*_\alpha$, set $u'=b(P_K,u)$; since $\gamma_\alpha\in A_K$, we have $u\in P_K$ (\cref{lem:packing}(i)), so $u<u'\notin P_K$ and $s_{u'}(0,K)=0$ (\cref{lem:packing}(iii)).
Since $(0,K)$ stays closed forever, $\mathrm{Act}_{u'}(0,K;\infty)=\emptyset$, forcing $v_\alpha<u'$.

For~(3), each iteration of \li{G3} adds a distinct element of $P_{b^*_\alpha}\setminus P_{a^*_\alpha}$ to $\var{tried}$, giving $m\le d_\alpha$ iterations and at most $d_\alpha$ test-and-set operations.
Line \li{G1} performs at most $\var{hi}_\alpha-\var{lo}_\alpha$ writes (skipping $b^*_\alpha\in\var{keys}_\alpha$).
Each read returning $1$ shifts $a$ or $b$ inside $[a^*_\alpha,b^*_\alpha]$, at most $d_\alpha-1$ times.
Each pass of the inner loop makes at most two reads returning $0$ in its \textbf{while} loops, and its confirming read returns $0$ at most once per outer iteration; every non-exiting pass ends with a read returning $1$.
Thus the total number of reads is at most $(d_\alpha-1)+2(m+d_\alpha-1)+m\le 6d_\alpha$.
\end{proof}

\subsection{The jumpable counter}

The jumpable counter (\cref{alg:jump}, right) uses max registers $\obj{MaxJump}$ and $\obj{Top}$, a snapshot $\obj{C}$, registers $\obj{Tag}[q,c]$, $\obj{Pub}[k]$ ($k\ge 1$), and $\obj{Done}[r,c,q]$ (all initially $\bot$), and the objects of \proc{OpenCutLB}.
Each process keeps local $\var{myc}=0$ and $\var{last}=\vec 0$.

\begin{lemma}[Jumpable counter]\label{lem:jumpfi}
\cref{alg:jump} is a linearizable jumpable counter for $n$ processes.
A $\op{JumpTo}$ takes $n$ steps; a $\FAI$ takes at most $\cU+\cS+17n+2$ register steps and at most $n$ test-and-set operations.
\end{lemma}

\begin{proof}
By \cref{lem:compose}, consider an atomic execution in which $\obj{MaxJump}$, $\obj{Top}$, and $\obj{C}$ are atomic.
Identify the $c$-th $\FAI$ of $q$ with request $(q,c)$, whose tag $t_{(q,c)}$ is read at \li{J1}.
As in \cref{sec:blocks}, let $S^*_k$ be the unique scan of $\obj{C}$ at \li{J2} of sum $k$ ($S^*_0=\vec 0$), put $A_k=\items(S^*_k)$, call a key $k\ge 1$ \emph{published} if $\obj{Top}.\op{MaxWrite}(k)$ is executed, and let $\Kst$ be the set of \emph{stable} keys of $\obj{Top}$.

\emph{Unit bracket and packings.}
Between consecutive updates of $\obj{C}$, each call scans $S$ at \li{J2} and then either reads $M'\ge |S|$ at \li{J3} or max-writes $|S|$ to $\obj{Top}$ at \li{J6}.
\cref{lem:bracket} therefore applies to $\obj{C}$ and $\obj{Top}$: any scan $S$ taken while $\obj{Top}$ holds $M_0$ satisfies $S[q]\le S^*_{M_0}[q]+1$ for all $q$.
In particular, for consecutive keys $a<b$ in $\{0\}\cup\Kst$, the first scan returning $S^*_b$ is taken while $\obj{Top}$ holds some $m<b$, which is $0$ or stable, so $m\le a$; hence $S^*_b[q]\le S^*_a[q]+1$ and $b-a\le n$, so $d_\alpha\le n$ for every call below.

By induction over time, every write to $\obj{Pub}[\kappa]$ stores $(S^*_\kappa,P_\kappa)$, where $P_\kappa$ is the packing of the tags of $A_\kappa$: a call entering \li{J4} read $M'<\kappa$ after its scan, so $S^*_{M_0}\le S^*_{M'}<S$ and the assertion $S[q]=S'[q]+1$ holds by the unit bracket; if $M'\ge 1$, then $\obj{Pub}[M']$ was written before $M'$ was published, so by induction it holds $(S^*_{M'},P_{M'})$; the tags of $A_\kappa\setminus A_{M'}$ were written before the scan, and \cref{lem:packing}(i) yields $P_\kappa$.

\emph{Checking (A1)--(A3) and step counts.}
Fix a finite atomic execution.
If no key is published, no $\FAI$ reaches \li{J10} (as $\kappa\ge 1$), so (A1)--(A3) hold vacuously.
Otherwise, let $k_M$ be its largest published key, and let $\Kst_{\mathrm{all}}$ be the keys $k\le k_M$ with $\obj{Pub}[k]\ne\bot$.
Let $\gamma=(p,c)$ reach \li{J10}, with stable cut $a^*<b^*$.
After \li{J6}, $\obj{Top}\ge\kappa$, so the value $M$ read at \li{J8} is stable with $b^*\le M\le k_M$.
The clamped value $k$ at \li{J7} is the sum of some scan containing $\gamma$ (this is clear for $\kappa$, and $\obj{Done}[p,c,q]$ is written only with the sum of a scan $S'$ with $S'[p]=c$); taking consecutive $a'<b'$ in $\{0\}\cup\Kst$ with $a'<k\le b'$, we have $\gamma\in A_k\subseteq A_{b'}$, so $b^*\le b'\le a'+n\le k+n-1$, giving $b^*\le\var{hi}$.

We next show $k\le a^*+n$, which gives $\var{lo}=\max(1,k-n)\le a^*$ (when $a^*\ge 1$), $\var{lo}=1$ (when $a^*=0$), and $\var{lo}\le b^*$.
Let $t_{b^*}$ be the first publication of $b^*$, by a call $\beta$ of process $q$.
Since $\obj{Top}\ge\kappa$ (with $\gamma\in A_\kappa$) right after \li{J3} (if $\kappa\le M'$) or \li{J6} (if $\kappa>M'$), that step occurs at or after $t_{b^*}$, so $\gamma$ runs \li{J7} after $t_{b^*}$.
Then $S^*_{b^*}[p]=c$ (as $\gamma\in A_{b^*}$ and the next call of $p$ starts after $\gamma$ ends); before $t_{b^*}$, $\beta$ (or an earlier call of $q$ seeing $p$-entry $c$) wrote a value at most $b^*$ to $\obj{Done}[p,c,q]$, so $k\le b^*\le a^*+n$.
Every $K\in\Kst\cap[\var{lo},\var{hi}]$ satisfies $K\le M$, so $\obj{Pub}[K]$ was written before \li{J8} and $K\in\var{keys}$.
Thus (A1)--(A3) hold.

By \cref{lem:opencutlb}(1) and~(3), no assertion fails and \li{J10} takes at most $n$ test-and-set operations together with $2n-1$ writes and $6n$ reads.
Adding \li{J1} ($n+1$), \li{J2} ($\cU+\cS$), \li{J3} ($n$), \li{J4} ($\le n+2$), \li{J5} ($\le n$), \li{J6} ($n$), \li{J7} ($n$), \li{J8} ($n$), and \li{J9} ($\le 2n$) gives at most $\cU+\cS+17n+2$ register steps and $n$ test-and-set operations.

\emph{Linearizability.}
Since every operation terminates, consider a complete atomic execution (\cref{sec:compose}).
If it contains no $\FAI$ calls, it consists solely of $\op{JumpTo}$ calls and linearizes in its execution order.
Otherwise, let $P_{\mathrm{fin}}=P_{k_M}$ be its final packing.
By \cref{lem:opencutlb}(2) at $K=k_M$, the $\FAI$ calls return the $k_M$ values of $P_{\mathrm{fin}}$ bijectively.
The following properties hold:
\begin{enumerate}[label=(\alph*)]
\item If $\FAI$ $\gamma_1$ returns before $\FAI$ $\gamma_2$ starts, then $v_{\gamma_1}<v_{\gamma_2}$. Indeed, let $M_1$ be the value of $\obj{Top}$ when $\gamma_1$ returns; then $b^*_{\gamma_1}\le M_1\le a^*_{\gamma_2}$ and $t_{\gamma_1}\le t_{\gamma_2}$, so \cref{lem:opencutlb}(2) gives $v_{\gamma_1}<b(P_{M_1},t_{\gamma_1})\le b(P_{M_1},t_{\gamma_2})\le v_{\gamma_2}$ (as $v_{\gamma_2}\ge t_{\gamma_2}$ and $v_{\gamma_2}\notin P_{a^*_{\gamma_2}}\supseteq P_{M_1}$).
\item If $\op{JumpTo}(m)$ precedes $\FAI$ $\gamma$, then $v_\gamma\ge t_\gamma\ge m$.
\item Let $x\ge 1$ satisfy $x\in P_{\mathrm{fin}}$ and $x-1\notin P_{\mathrm{fin}}$, and let $j_x$ be the first $\op{JumpTo}(x)$ (it exists because $x$ is some tag by \cref{lem:packing}(ii), and no $\op{JumpTo}(y)$ with $y>x$ precedes $j_x$, as otherwise no request could read the tag $x$). Then no $\FAI$ $\gamma$ with $v_\gamma\ge x$ finishes before $j_x$: otherwise at the value $M_1$ of $\obj{Top}$ when $\gamma$ returns, every tag in $A_{M_1}$ is below $x$ and distinct from $x-1\notin P_{\mathrm{fin}}$, so \cref{lem:packing}(iii) at $u=x-1\notin P_{M_1}$ forces all elements of $P_{M_1}$ below $x-1$, contradicting $v_\gamma\in P_{M_1}$.
\end{enumerate}

Let $X$ be the set of $x$ as in~(c), and let $\mathcal{C}$ consist of all $\FAI$ calls and all jumps $j_x$ ($x\in X$).
Assign keys $(v_\gamma,1)$ to $\FAI$ $\gamma$ and $(x,0)$ to $j_x$, ordered lexicographically.
Define the relation $\mathcal{R}_{\mathrm{ord}}$ to consist of all pairs $(a,b)\in\mathcal{C}^2$ with $\text{key}(a)<\text{key}(b)$ and all pairs $(c,J)$ where $J=\op{JumpTo}(m)\notin\mathcal{C}$ and $c\in\mathcal{C}$ has $\text{key}(c)\le(m,0)$.
Then $\mathcal{R}_{\mathrm{ord}}$ is irreflexive and transitive (a strict partial order).
No pair $(a,b)\in\mathcal{R}_{\mathrm{ord}}$ has $b\rt a$: for two $\FAI$ calls this is~(a); for $j_x$ and a $\FAI$ it is~(b) and~(c); for $j_y$ before $j_x$ ($x<y$) or any $\op{JumpTo}(m)$ before $j_x$ ($x\le m$) it contradicts the choice of $j_x$; and if $\op{JumpTo}(m)\rt\gamma$ then $v_\gamma\ge m$ by~(b), so $(v_\gamma,1)>(m,0)$.

Because real-time order $\rt$ is an interval order (if $a\rt b$ and $c\rt d$, then $a\rt d$ or $c\rt b$), $\mathcal{R}_{\mathrm{ord}}\cup\rt$ is acyclic: a shortest alternating cycle $a_1\mathrel{\mathcal{R}_{\mathrm{ord}}} b_1\rt a_2\dots\rt a_1$ cannot have length $1$ (ruled out above) and for length $s\ge 2$ applying the interval property to $b_1\rt a_2$ and $b_s\rt a_1$ yields either $b_1\rt a_1$ or a shorter cycle via $b_s\rt a_2$.
Take any linear extension of $\mathcal{R}_{\mathrm{ord}}\cup\rt$; it lists $\mathcal{C}$ in key order, and every $\op{JumpTo}(m)\notin\mathcal{C}$ appears after every $\FAI$ returning less than $m$ and every $j_x$ with $x\le m$, so every $\FAI$ after it returns at least $m$ and every $j_x$ after it has $x>m$.
We show by induction along the extension that each $\FAI$ returning $v$ finds the counter at $v$, and each $j_x$ finds it below $x$.
Before a $\FAI$ returning $v$, the last element of $\mathcal{C}$ is the $\FAI$ returning $v-1$ or $j_v$ (as $P_{\mathrm{fin}}$ is listed in increasing order, with $j_x$ just before the $\FAI$ returning $x$), or there is none and $v=0$; in all cases it left the counter at $v$, and the jumps since then have arguments at most $v$.
Before $j_x$, the last element of $\mathcal{C}$ is a $\FAI$ returning at most $x-2$ (because $x-1\notin P_{\mathrm{fin}}$), or there is none; it left the counter below $x$, and the jumps since then have arguments below $x$.
Hence the linear extension is a legal sequential execution.
\end{proof}

\section{The bounded fetch-and-increment object}\label{app:bfi}

This appendix gives the full implementation of the bounded fetch-and-increment (BFI) object of \cref{def:bfi} and proves \cref{thm:bfi}.
Throughout, set the block width to $W=n+1$ (recall $n\ge 2$).
The natural numbers are called \emph{slots}; slot $k$ is the value returned by the $(k+1)$-st non-empty \DecHead{}.

\paragraph{Shared objects.}
$\obj{Tail}$ is the max register of \cref{def:bfi} ($\op{Grow}=\obj{Tail}.\op{MaxWrite}$, $\op{ReadTail}=\obj{Tail}.\op{ReadMax}$).
The algorithm adds a max register $\obj{CurEp}$ (the current epoch), a test-and-set bit $\obj{Win}[k]$ for every slot $k\in\N$, and for every epoch $e\in\N$ and slot $k\in\N$:
\begin{itemize}
\item monotone bits $\obj{Sealed}[e]$ (indicating that epoch $e$ has been sealed) and $\obj{Forced}[e,k]$;
\item max registers $\obj{Ret}[e]$ and (for $e\ge 1$) $\obj{Init}[e]$ and $\obj{Issued}[e]$ (treat $\obj{Init}[0]$ as the constant $0$);
\item a counter $\obj{Ctr}[e]$: the readable fetch-and-increment of \cref{lem:fai} for $e=0$ (using only $\FAI$), and the jumpable counter of \cref{lem:jumpfi} for $e\ge 1$;
\item a register $\obj{State}[e,k]$, initially $\bot$, holding $\mathsf{take}$, $(\mathsf{rel},x)$, or $(\mathsf{empty},x)$ ($x\in\N$);
\item test-and-set bits $\obj{Slot}[e,k]$ and (for $e\ge 1$) $\obj{Alloc}[e,k]$.
\end{itemize}
All max registers start at $0$.
Each process keeps a local set $\var{skip}$.
The code is \cref{alg:bfi}.

\begin{code}[p]{alg:bfi}{The bounded fetch-and-increment object, code for process $p$; $W=n+1$.}
\footnotesize
\begin{minipage}[t]{0.49\linewidth}
\begin{tabbing}
\lbl{}\=\quad\=\quad\=\quad\=\quad\=\kill
$\DecHead()$:\\
\lbl{B1}\> $e_0\gets\obj{CurEp}.\op{ReadMax}()$\\
\lbl{B2}\> \textbf{for} $e=e_0,\ e_0+1$: \ $\var{skip}\gets\emptyset$\\
\>\> \textbf{if} $\obj{Sealed}[e]=1$: $\proc{Pub}(e)$; \textbf{next} $e$\\
\lbl{B3}\>\> \textbf{if} $e=0$:\\
\>\>\> $k\gets\obj{Ctr}[0].\FAI()$; \ $f\gets\obj{Ret}[0].\op{ReadMax}()$\\
\>\>\> $(t,v)\gets\proc{Resolve}(0,k,f,0,\mathit{false})$\\
\>\>\> \textbf{if} $t=\mathsf{ret}$ \textbf{then return} $v$ \textbf{else next} $e$\\
\lbl{B4}\>\> $L_c\gets\obj{Tail}.\op{ReadMax}()$; \ $i\gets\obj{Issued}[e].\op{ReadMax}()$\\
\>\> $m\gets\obj{Init}[e].\op{ReadMax}()$; \ $r\gets\obj{Ret}[e].\op{ReadMax}()$\\
\>\> $f\gets\max(m,r)$; \ $c\gets\max(f,i)$\\
\>\> $\beta\gets\lfloor m/W\rfloor$; \ $\var{switched}\gets\mathit{false}$\\
\lbl{B5}\>\> \textbf{loop}\\
\lbl{B6}\>\>\> \textbf{while} $c<(\beta+2)W$:\\
\>\>\>\> \textbf{if} $\obj{Sealed}[e]=1$: $\proc{Pub}(e)$; \textbf{next} $e$\\
\>\>\>\> \textbf{if} $\obj{Alloc}[e,c].\op{TAS}()=0$:\\
\>\>\>\>\> $(t,v)\gets\proc{Resolve}(e,c,f,L_c,\,c<L_c)$\\
\>\>\>\>\> \textbf{if} $t=\mathsf{ret}$ \textbf{then return} $v$\\
\>\>\>\>\> \textbf{if} $t=\mathsf{next}$ \textbf{then next} $e$\\
\>\>\>\>\> $f\gets v$\\
\>\>\>\> $c\gets c+1$\\
\lbl{B7}\>\>\> \textbf{if} $\obj{Sealed}[e]=1$: $\proc{Pub}(e)$; \textbf{next} $e$\\
\>\>\> $\obj{Ctr}[e].\op{JumpTo}((\beta+2)W)$\\
\>\>\> \textbf{if} $\obj{Sealed}[e]=1$: $\proc{Pub}(e)$; \textbf{next} $e$\\
\>\>\> $k\gets\obj{Ctr}[e].\FAI()$; \ $\obj{Issued}[e].\op{MaxWrite}(k)$\\
\lbl{B8}\>\>\> \textbf{if} \textbf{not} $\var{switched}$ \textbf{and} $k<(\beta+3)W$\\
\>\>\>\>\> \textbf{and} $\obj{Alloc}[e,k].\op{TAS}()=1$:\\
\>\>\>\> $\beta\gets\beta+1$; \ $\var{switched}\gets\mathit{true}$\\
\>\>\>\> $i'\gets\obj{Issued}[e].\op{ReadMax}()$\\
\>\>\>\> $m'\gets\obj{Init}[e].\op{ReadMax}()$; \ $r'\gets\obj{Ret}[e].\op{ReadMax}()$\\
\>\>\>\> $c\gets\max(k+1,m',r',i')$; \ $f\gets\max(f,m',r')$\\
\>\>\>\> \textbf{continue} the loop \li{B5}\\
\lbl{B9}\>\>\> $f\gets\max(f,\obj{Ret}[e].\op{ReadMax}())$\\
\>\>\> $(t,v)\gets\proc{Resolve}(e,k,f,L_c,\mathit{false})$\\
\>\>\> \textbf{if} $t=\mathsf{ret}$ \textbf{then return} $v$ \textbf{else next} $e$\\
\lbl{B10}\> \textbf{return} \EMPTY\\[3pt]
$\proc{Pub}(e)$:\\
\lbl{U1}\> $x\gets\max(\obj{Init}[e],\obj{Ret}[e])$\\
\> \textbf{if} $x>0$: $\obj{Init}[e+1].\op{MaxWrite}(x)$\\
\> $\obj{CurEp}.\op{MaxWrite}(e+1)$\\[2pt]
$\proc{Seal}(e,x)$:\\
\lbl{U2}\> \textbf{if} $x>0$: $\obj{Ret}[e].\op{MaxWrite}(x)$\\
\> $\obj{Sealed}[e]\gets 1$; \ $\proc{Pub}(e)$\\[2pt]
$\proc{Lost}(e,x)$:\\
\lbl{U4}\> \textbf{if} $x>0$:\\
\>\> $\obj{Ret}[e].\op{MaxWrite}(x)$\\
\>\> \textbf{if} $\obj{Sealed}[e]=1$: $\obj{Init}[e+1].\op{MaxWrite}(x)$\\
\> \textbf{return} \EMPTY
\end{tabbing}
\end{minipage}\hfill
\begin{minipage}[t]{0.49\linewidth}
\begin{tabbing}
\lbl{}\=\quad\=\quad\=\quad\=\quad\=\kill
$\proc{Resolve}(e,k,f,L_c,\var{fast})$:\\
\lbl{R0}\> \textbf{if} $\obj{Sealed}[e]=1$:\\
\>\> $\obj{State}[e,k]\gets(\mathsf{rel},0)$\\
\>\> \textbf{if} $\obj{Slot}[e,k].\op{TAS}()=0$:\\
\>\>\> $\proc{Pub}(e)$; \textbf{return} $\mathsf{next}$\\
\>\> \textbf{if} $\var{fast}$ \textbf{and} $\obj{Forced}[e-1,k]=1$:\\
\>\>\> $\proc{Pub}(e)$; \textbf{return} $\mathsf{next}$\\
\>\> \textbf{if} $\obj{Win}[k].\op{TAS}()=0$:\\
\>\>\> \textbf{return} $(\mathsf{ret},\proc{Won}(e,k))$\\
\>\> $\proc{Pub}(e)$; \textbf{return} $\mathsf{next}$\\
\lbl{R1}\> \textbf{if} $\var{fast}$:\\
\>\> \textbf{if} $\obj{Forced}[e-1,k]=1$:\\
\>\>\> $\obj{State}[e,k]\gets\mathsf{take}$; \ $\obj{Slot}[e,k].\op{TAS}()$\\
\>\>\> $\obj{Forced}[e,k]\gets 1$; \ $\var{skip}\gets\var{skip}\cup\{k\}$\\
\>\>\> \textbf{return} $(\mathsf{cont},f)$\\
\>\> $L\gets L_c$\\
\> \textbf{else} $L\gets\obj{Tail}.\op{ReadMax}()$\\
\lbl{R2}\> $\var{sw}\gets\mathit{false}$; \ $x\gets 0$\\
\> \textbf{while} $f<\min(k,L)$:\\
\>\> \textbf{if} $\obj{Sealed}[e]=1$: $\var{sw}\gets\mathit{true}$; $x\gets 0$; \textbf{break}\\
\>\> \textbf{if} $f\notin\var{skip}$:\\
\>\>\> \textbf{if} $\obj{Slot}[e,f].\op{TAS}()=0$: $\obj{Forced}[e,f]\gets 1$\\
\>\>\> \textbf{else}: $s\gets\obj{State}[e,f]$\\
\>\>\>\> \textbf{if} $s\in\{\bot,\mathsf{take}\}$: $\obj{Forced}[e,f]\gets 1$\\
\>\>\>\> \textbf{else} $(\cdot,x)\gets s$; $\var{sw}\gets\mathit{true}$; \textbf{break}\\
\>\> $f\gets f+1$\\
\lbl{R3}\> \textbf{if not} $\var{sw}$ \textbf{and} $\obj{Sealed}[e]=1$: $\var{sw}\gets\mathit{true}$; $x\gets 0$\\
\lbl{R4}\> \textbf{if} $\var{sw}$:\\
\>\> $\obj{State}[e,k]\gets(\mathsf{rel},x)$\\
\>\> \textbf{if} $\obj{Slot}[e,k].\op{TAS}()=0$:\\
\>\>\> $\proc{Seal}(e,x)$; \textbf{return} $\mathsf{next}$\\
\>\> \textbf{if} $\obj{Win}[k].\op{TAS}()=0$:\\
\>\>\> \textbf{return} $(\mathsf{ret},\proc{Won}(e,k))$\\
\>\> $\proc{Seal}(e,x)$; \textbf{return} $\mathsf{next}$\\
\lbl{R5}\> \textbf{if} $L\le k$:\\
\>\> $\obj{State}[e,k]\gets(\mathsf{empty},L)$\\
\>\> \textbf{if} $\obj{Slot}[e,k].\op{TAS}()=0$:\\
\>\>\> $\proc{Seal}(e,L)$; \textbf{return} $(\mathsf{ret},\EMPTY)$\\
\>\> \textbf{if} $\obj{Win}[k].\op{TAS}()=0$:\\
\>\>\> \textbf{return} $(\mathsf{ret},\proc{Won}(e,k))$\\
\>\> \textbf{return} $(\mathsf{ret},\proc{Lost}(e,L))$\\
\lbl{R6}\> $\obj{State}[e,k]\gets\mathsf{take}$; \ $\obj{Slot}[e,k].\op{TAS}()$\\
\> $\obj{Forced}[e,k]\gets 1$\\
\> \textbf{if} $\obj{Win}[k].\op{TAS}()=0$:\\
\>\> \textbf{return} $(\mathsf{ret},\proc{Won}(e,k))$\\
\> \textbf{if} $\var{fast}$: $\var{skip}\gets\var{skip}\cup\{k\}$; \textbf{return} $(\mathsf{cont},f)$\\
\> $\proc{Pub}(e)$; \textbf{return} $\mathsf{next}$\\[3pt]
$\proc{Won}(e,k)$:\\
\lbl{U3}\> $\obj{Forced}[e,k]\gets 1$; \ $\obj{Ret}[e].\op{MaxWrite}(k+1)$\\
\> \textbf{if} $\obj{Sealed}[e]=1$: $\obj{Init}[e+1].\op{MaxWrite}(k+1)$\\
\> \textbf{return} $k$
\end{tabbing}
\end{minipage}
\end{code}

\subsection{Basic properties}

By \cref{lem:compose}, consider an atomic execution in which $\obj{Tail}$, all max registers, and all counters $\obj{Ctr}[e]$ are atomic (\cref{lem:fai,lem:jumpfi}).
A call \emph{works in epoch $e$} during iteration $e$ of \li{B2}; \emph{Phase~1} is \li{B6} and \emph{Phase~2} is \li{B7}--\li{B9}.
We fix the following notation:
\begin{itemize}
\item $t_{\mathrm{seal}}(e)$ is the time of the first write $\obj{Sealed}[e]\gets 1$ (or $\infty$), and $T_{\mathrm{seal}}(e)$ is the value of $\obj{Tail}$ at $t_{\mathrm{seal}}(e)$; epoch $e$ is \emph{sealed} if $t_{\mathrm{seal}}(e)<\infty$;
\item $t_{\mathrm{st}}(e)$ is the first time $\obj{CurEp}\ge e$ (with $t_{\mathrm{st}}(0)=0$);
\item for sealed $e$, $m^*_e=\max(\obj{Init}[e],\obj{Ret}[e])$ at $t_{\mathrm{seal}}(e)$, and for $e\ge 1$, $\beta^*_e=\lfloor m^*_{e-1}/W\rfloor$;
\item $u_e$ is the largest slot $k$ whose owner read $\obj{Sealed}[e]=0$ at \li{R0} of $\proc{Resolve}(e,k,\dots)$, or $-1$ if none exists.
\end{itemize}

\begin{lemma}\label{a:moves}
A call working in epoch $e$ advances to $e+1$ or returns at \li{B10} only after executing $\proc{Pub}(e)$, and every step in epoch $e$ occurs after $t_{\mathrm{st}}(e)$.
The first write making $\obj{CurEp}\ge e+1$ comes from $\proc{Pub}(e)$, after writing $\max(\obj{Init}[e],\obj{Ret}[e])$ to $\obj{Init}[e+1]$.
\end{lemma}

\begin{proof}
Every return of $\mathsf{next}$ and every exit at \li{B2}, \li{B6}, or \li{B7} invokes $\proc{Pub}(e)$ (directly or via $\proc{Seal}$); \proc{Resolve} with $\var{fast}=\mathit{false}$ never returns $\mathsf{cont}$.
A call enters $e_0$ after reading $\obj{CurEp}=e_0$ and enters $e_0+1$ after $\proc{Pub}(e_0)$ writes $e_0+1$ to $\obj{CurEp}$.
Only $\proc{Pub}(e')$ writes $e'+1$ to $\obj{CurEp}$, from a call already past $t_{\mathrm{st}}(e')$, so the first write reaching $e+1$ comes from $\proc{Pub}(e)$.
\end{proof}

\begin{lemma}[Empty witness]\label{a:witness}
For every sealed epoch $e$, some owner $p^*_e$ of a slot $k^*_e$ in epoch $e$ wrote $(\mathsf{empty},L^*_e)$ at \li{R5} after reading $\obj{Sealed}[e]=0$ at \li{R3}, where $L^*_e\le k^*_e$ was read from $\obj{Tail}$ at \li{R1} at time $\tau^*_e\in(t_{\mathrm{st}}(e),t_{\mathrm{seal}}(e))$.
The call $\proc{Seal}(e,x)$ that performs the first write $\obj{Sealed}[e]\gets 1$ (at time $t_{\mathrm{seal}}(e)$) has $x=L^*_e$, and $m^*_e\ge L^*_e$.
\end{lemma}

\begin{proof}
Only $\proc{Seal}(e,x)$ sets $\obj{Sealed}[e]\gets 1$, from \li{R4} or \li{R5}.
Consider the call $\proc{Seal}(e,x)$ that performs the first write $\obj{Sealed}[e]\gets 1$ (at $t_{\mathrm{seal}}(e)$).
At \li{R5}, $x=L$ was read from $\obj{Tail}$ at \li{R1} (a fast call has $L=L_c>k$).
At \li{R4}, $\var{sw}$ cannot stem from reading $\obj{Sealed}[e]=1$, so $x$ was read from $\obj{State}[e,f]=(\cdot,x)$ for some $f<k$ before $t_{\mathrm{seal}}(e)$, written at \li{R4} or \li{R5} (\li{R0} writes only after reading $\obj{Sealed}[e]=1$).
Descending to smaller slots terminates at a write $(\mathsf{empty},L)$ at \li{R5} with $L=x$.
Its tail read occurred after $t_{\mathrm{st}}(e)$ (\cref{a:moves}), and if $x>0$ then $\proc{Seal}$ wrote $x$ to $\obj{Ret}[e]$ before $t_{\mathrm{seal}}(e)$, so $m^*_e\ge x$.
\end{proof}

\begin{lemma}[Tail bound]\label{a:tail}
Suppose every slot of epoch $e$ has at most one owner.
If a call in epoch $e$ wins $\obj{Win}[k]$ or sets $\obj{Forced}[e,k]\gets 1$ at time $\tau$, then before $\tau$ some call in $e$ read $\obj{Tail}>k$ and afterwards read $\obj{Sealed}[e]=0$.
In particular, $k<T_{\mathrm{seal}}(e)$ if $e$ is sealed.
\end{lemma}

\begin{proof}
$\obj{Forced}[e,k]$ is set at \li{R2} ($k=f<L$ with $\obj{Sealed}[e]=0$ in the same iteration), at \li{R1} ($k<L_c$ read at \li{B4} before \li{R0} read $0$), at \li{R6} ($k<L$ before \li{R3} read $0$), or in $\proc{Won}$ after winning $\obj{Win}[k]$.
Only the unique owner of slot $k$ applies $\obj{Win}[k]$: at \li{R6} the claim holds as above; at \li{R0}, \li{R4}, or \li{R5} the owner first lost $\obj{Slot}[e,k]$ to a call at \li{R2}, which read $\obj{Tail}>k$ and then $\obj{Sealed}[e]=0$.
Monotonicity of $\obj{Tail}$ gives $k<T_{\mathrm{seal}}(e)$.
\end{proof}

\subsection{Owners, blocks, and the width bound \texorpdfstring{$W=n+1$}{W=n+1}}

A call \emph{obtains} slot $j$ of epoch $e$ when it wins $\obj{Alloc}[e,j]$ (at \li{B6} or \li{B8}) or invokes a $\obj{Ctr}[e].\FAI$ that returns $j$.
The \emph{owner} of slot $j$ of epoch $e$ is a call that runs $\proc{Resolve}(e,j,\dots)$.
A call \emph{works on slot $j$ in epoch $e$} from the instant it obtains slot $j$ of epoch $e$ until its $\proc{Resolve}(e,j,\dots)$ returns (including if it crashes inside $\proc{Won}(e,j)$), or, if it received $j$ from $\obj{Ctr}[e]$ and loses $\obj{Alloc}[e,j]$ at \li{B8}, until that \li{B8} test.
Every process works on at most one slot in at most one epoch at any given instant.

\begin{lemma}\label{a:obtain}
Let $j$ be a slot, $e$ an epoch, and $\tau$ a time such that no read of $\obj{Init}[e]$ or $\obj{Ret}[e]$ before $\tau$ exceeds $j$.
If before $\tau$ some call wins $\obj{Alloc}[e,k]$ or receives $k$ from $\obj{Ctr}[e].\FAI$ with $k>j$, or invokes $\obj{Ctr}[e].\op{JumpTo}(x)$ with $x>j$, then slot $j$ of epoch $e$ is obtained before $\tau$.
\end{lemma}

\begin{proof}
For $e=0$, a $\FAI$ returning $k>j$ is linearized after one returning $j$, which was invoked before $\tau$.
For $e\ge 1$, suppose $j$ is not obtained before $\tau$, and let $\varepsilon$ be the earliest event before $\tau$ that either tests $\obj{Alloc}[e,c]$ ($c>j$), invokes $\op{JumpTo}(x)$ ($x>j$), or responds to $\obj{Ctr}[e].\FAI$ with $k>j$.
If $\varepsilon$ is of the first two kinds, it occurs in or upon exiting \li{B6} (a \li{B8} test follows a $\FAI$ response $>j$, excluded by minimality of $\varepsilon$); that run of \li{B6} began at $s=\max(m,r,i)$ (\li{B4}) or $s=\max(k'+1,m',r',i')$ (\li{B8}), where $m,r,m',r'\le j$ and $i,i'\le j$ and $k'<j$ ($k'$ is returned by a $\FAI$, so it is not $j$, which is not obtained, and not above $j$ by minimality), so $s\le j$, and stepping $c$ by $1$ tested $\obj{Alloc}[e,j]$ before $\varepsilon$, obtaining $j$.
If $\varepsilon$ is a $\FAI$ response $k>j$, the operation moving $\obj{Ctr}[e]$ above $j$ in its linearization precedes $\varepsilon$ and is either a $\FAI$ returning $j$ or an earlier $\op{JumpTo}(x)$ ($x>j$).
\end{proof}

\begin{lemma}\label{a:block}
Let $e\ge 1$.
Suppose epoch $e-1$ seals before $t_{\mathrm{st}}(e)$, $\obj{Init}[e]\ge m^*_{e-1}$ from $t_{\mathrm{st}}(e)$ on, and every value written to $\obj{Init}[e]$ is at most $m^*_{e-1}+W-1$.
Write $\beta^*=\beta^*_e$. Then:
\begin{enumerate}[label=(\roman*)]
\item every call in $e$ starts with $\beta\in\{\beta^*,\beta^*+1\}$, keeps $\beta\le\beta^*+1$ throughout, and calls $\op{JumpTo}(x)$ only for $x\in\{(\beta^*+2)W,(\beta^*+3)W\}$; every $\obj{Ctr}[e].\FAI$ returns at least $(\beta^*+2)W$;
\item no test of $\obj{Alloc}[e,j]$ with $j\ge(\beta^*+3)W$ returns $1$;
\item every slot of epoch $e$ has at most one owner; slots below $(\beta^*+2)W$ are obtained only at \li{B6}, and slots $j\ge(\beta^*+3)W$ are owned only by the call receiving $j$ from $\obj{Ctr}[e]$.
\end{enumerate}
\end{lemma}

\begin{proof}
At \li{B4}, $m\in[m^*_{e-1},m^*_{e-1}+W-1]$, so $\beta=\lfloor m/W\rfloor\in\{\beta^*,\beta^*+1\}$.
A call increments $\beta$ at most once (\li{B8}), upon losing $\obj{Alloc}[e,k]$ for $k\ge(\beta+2)W$ returned by $\obj{Ctr}[e]$.
Consider the first test of $\obj{Alloc}[e,j]$ with $j\ge(\beta^*+3)W$ that returns $1$: two calls tested it.
Testing at \li{B6} requires $\beta\ge\beta^*+2$, which requires an earlier lost test at \li{B8} with $k\ge(\beta^*+3)W$.
Hence both tests occur at \li{B8}, meaning two calls received the same $j$ from $\obj{Ctr}[e]$, impossible.
This proves~(ii), hence $\beta\le\beta^*+1$ and the first part of~(i); every $\obj{Ctr}[e].\FAI$ returns at least $(\beta^*+2)W$ because it follows the same call's $\op{JumpTo}((\beta+2)W)$ with $\beta\ge\beta^*$.
For~(iii), slots below $(\beta^*+2)W$ never come from $\obj{Ctr}[e]$ and slots at least $(\beta^*+3)W$ are never tested at \li{B6}; a call receiving $j\in[(\beta^*+2)W,(\beta^*+3)W)$ from $\obj{Ctr}[e]$ had $\beta=\beta^*$ and had not switched (a switched call has $\beta=\beta^*+1$ and receives at least $(\beta^*+3)W$), so it tests $\obj{Alloc}[e,j]$ at \li{B8}, and it calls \proc{Resolve} only if it wins.
Thus every slot below $(\beta^*+3)W$ is owned only by the unique winner of $\obj{Alloc}[e,j]$, and every slot at least $(\beta^*+3)W$ only by the unique recipient from $\obj{Ctr}[e]$.
\end{proof}

\begin{lemma}\label{a:values}
If every slot of epoch $e$ has at most one owner, then every slot won or forced in epoch $e$ is at most $u_e$, and every value written to $\obj{Ret}[e]$ is at most $u_e+1$.
\end{lemma}

\begin{proof}
A slot $k$ is forced at \li{R2} by an owner of $k'>k$ that passed \li{R0} with $\obj{Sealed}[e]=0$ (so $k<k'\le u_e$), or at \li{R1}/\li{R6} by its own owner after \li{R0} read $0$.
A slot $k$ is won at \li{R4}--\li{R6} after \li{R0} read $0$, or at \li{R0} after losing $\obj{Slot}[e,k]$ to a forcer at \li{R2} (giving $k\le u_e$).
$\proc{Won}(e,k)$ writes $k+1\le u_e+1$; any positive $x$ written by $\proc{Seal}$ or $\proc{Lost}$ originated as $(\mathsf{empty},L)$ at \li{R5} by an owner of $k'\ge L$ that passed \li{R3} with $0$, so $x\le k'\le u_e$.
\end{proof}

We now prove the main epoch invariant simultaneously with the window width bound $u_e-m^*_e+1\le n$, using a direct process count at time $t_{\mathrm{seal}}(e)$.

\begin{lemma}[Epoch invariant and window width]\label{a:induct}\label{lem:width}
For every epoch $e\ge 0$:
\begin{enumerate}[label=(\alph*)]
\item if $e\ge 1$ and $t_{\mathrm{st}}(e)<\infty$, then $t_{\mathrm{seal}}(e-1)<t_{\mathrm{st}}(e)$, $\obj{Init}[e]\ge m^*_{e-1}$ from $t_{\mathrm{st}}(e)$ on, and every value written to $\obj{Init}[e]$ is at most $m^*_{e-1}+W-1$;
\item every slot of epoch $e$ has at most one owner;
\item every call of $\proc{Pub}(e)$ executes after $t_{\mathrm{seal}}(e)$;
\item if $e$ is sealed, then $u_e-m^*_e+1\le n$, and every value written to $\obj{Ret}[e]$ or $\obj{Init}[e+1]$ is at most $m^*_e+W-1$.
\end{enumerate}
\end{lemma}

\begin{proof}
We proceed by induction on $e$, proving (a)--(d) in order.

\emph{Part (a).}
By (c) for $e-1$ and \cref{a:moves}, the first write making $\obj{CurEp}\ge e$ follows $t_{\mathrm{seal}}(e-1)$ and a write to $\obj{Init}[e]$ of a value at least $m^*_{e-1}$.
Values written to $\obj{Init}[e]$ come from $\obj{Init}[e-1]$ (at most $m^*_{e-2}+W-1$ by~(a) for $e-1$, or $0$ if $e=1$) or $\obj{Ret}[e-1]$ (at most $m^*_{e-1}+W-1$ by~(d) for $e-1$); note $m^*_{e-2}\le m^*_{e-1}$ for $e\ge 2$ since $\obj{Init}[e-1]\ge m^*_{e-2}$ from $t_{\mathrm{st}}(e-1)$ on and the call that seals $e-1$ works in $e-1$, hence after $t_{\mathrm{st}}(e-1)$.

\emph{Part (b).}
Epoch~$0$ allocates only from $\obj{Ctr}[0]$; for $e\ge 1$, apply~(a) and \cref{a:block}.

\emph{Part (c).}
Every $\proc{Pub}(e)$ follows a read or write of $\obj{Sealed}[e]=1$, except at the final line of \li{R6}.
Suppose some $\proc{Pub}(e)$ executes before $t_{\mathrm{seal}}(e)$ and consider the first.
It is called at \li{R6} by an owner of slot $k$ with $\var{fast}=\mathit{false}$ that lost $\obj{Win}[k]$ to the owner of $k$ in another epoch $e'\ne e$ (by~(b)).
If $e'>e$, then $\obj{CurEp}\ge e+1$ earlier, requiring an earlier $\proc{Pub}(e)$ (\cref{a:moves}), impossible.
Thus $e'<e$ (so $e\ge 1$) and $k$ was won in sealed epoch $e'$.
If the call obtained $k$ at \li{B6}, then $k\ge L_c\ge T_{\mathrm{seal}}(e-1)\ge T_{\mathrm{seal}}(e')$, contradicting \cref{a:tail}.
Otherwise $k\ge(\beta^*_e+2)W$ (\cref{a:block}); yet if $e'\le e-2$ then $k<T_{\mathrm{seal}}(e-2)\le L^*_{e-1}\le m^*_{e-1}$ (\cref{a:tail,a:witness}), and if $e'=e-1$ then $k\le u_{e-1}\le m^*_{e-1}+W-2$ (\cref{a:values} and~(d) for $e-1$), both below $(\beta^*_e+2)W$.

\emph{Part (d): Window partition.}
Assume $u_e\ge m^*_e$.
Before $t_{\mathrm{seal}}(e)$, reads of $\obj{Init}[e]$ and $\obj{Ret}[e]$ return at most $m^*_e$, and the owner of $u_e$ obtained $u_e$ before reading $\obj{Sealed}[e]=0$; by \cref{a:obtain}, every slot $j\in[m^*_e,u_e]$ is obtained before $t_{\mathrm{seal}}(e)$.
Define the \emph{holder} of $j$ in epoch $e$ to be the winner of $\obj{Alloc}[e,j]$ if that bit is won before $t_{\mathrm{seal}}(e)$, and otherwise the call invoking $\obj{Ctr}[e].\FAI$ returning $j$.
Partition the window $[m^*_e,u_e]$ into $C_e$ (slots whose holder returned $\mathsf{cont}$ before $t_{\mathrm{seal}}(e)$) and $H_e=[m^*_e,u_e]\setminus C_e$.

\emph{Sub-claim (d1): Every $j\in H_e$ has its holder still working on $j$ in epoch $e$ at $t_{\mathrm{seal}}(e)$.}
By definition, the holder does not lose $\obj{Alloc}[e,j]$ at \li{B8} before $t_{\mathrm{seal}}(e)$, so if it finished working on $j$ before $t_{\mathrm{seal}}(e)$, it completed $\proc{Resolve}(e,j,\dots)$ before $t_{\mathrm{seal}}(e)$.
It did not return $\mathsf{cont}$ ($j\notin C_e$); sealing $e$, reading $\obj{Sealed}[e]=1$, or calling $\proc{Pub}(e)$ happens at or after $t_{\mathrm{seal}}(e)$ (by~(c)); completing $\proc{Won}(e,j)$ writes $j+1$ to $\obj{Ret}[e]$ before $t_{\mathrm{seal}}(e)$, forcing $m^*_e>j$.
The only remaining exit is losing both $\obj{Slot}[e,j]$ and $\obj{Win}[j]$ at \li{R5} (the $\proc{Lost}$ path, non-fast) to the owner of $j$ in another epoch $e'$; as in~(c), $e'>e$ has not started before $t_{\mathrm{seal}}(e)$, and $e'<e$ is excluded because $j\ge L_c\ge T_{\mathrm{seal}}(e-1)$ (Phase~1) or $j\ge(\beta^*_e+2)W$ (Phase~2).

\emph{Sub-claim (d2): $C_e=\emptyset$.}
Only fast calls return $\mathsf{cont}$, so $C_0=\emptyset$.
For $e\ge 1$, a slot $j$ receiving $\mathsf{cont}$ before $t_{\mathrm{seal}}(e)$ (at \li{R1} via $\obj{Forced}[e-1,j]=1$, or at \li{R6} upon losing $\obj{Win}[j]$) was won or forced in an epoch $e'<e$ (epochs $>e$ have not started before $t_{\mathrm{seal}}(e)$ by~(c)), so $j<T_{\mathrm{seal}}(e')\le T_{\mathrm{seal}}(e-1)\le L^*_e\le m^*_e$ by \cref{a:tail,a:witness} (as $\tau^*_e>t_{\mathrm{st}}(e)>t_{\mathrm{seal}}(e-1)$ by~(a)), contradicting $j\ge m^*_e$.

\emph{Conclusion of (d).}
Since $C_e=\emptyset$, we have $[m^*_e,u_e]=H_e$.
By~(d1), every slot in $H_e$ has its holder working on it in epoch $e$ at $t_{\mathrm{seal}}(e)$; since each of the $n$ processes works on at most one slot at any instant, $u_e-m^*_e+1=|H_e|\le n$.
Finally, by \cref{a:values}, values written to $\obj{Ret}[e]$ are at most $u_e+1\le m^*_e+n=m^*_e+W-1$, and values written to $\obj{Init}[e+1]$ come from $\obj{Ret}[e]$ or $\obj{Init}[e]$ (the latter at most $m^*_{e-1}+W-1\le m^*_e+W-1$).
\end{proof}

Henceforth we use \cref{a:induct} freely: $t_{\mathrm{seal}}(e)<t_{\mathrm{st}}(e+1)$, $m^*_0\le m^*_1\le\cdots$, and every slot won or forced in any epoch $e'<e$ lies below $(\beta^*_e+2)W$.

\subsection{Step complexity}

\begin{lemma}\label{a:cont}
In each epoch $e$, a call receives $\mathsf{cont}$ from \proc{Resolve} at most $n+1$ times.
\end{lemma}

\begin{proof}
Only fast calls return $\mathsf{cont}$, so $e\ge 1$.
Any slot $j$ for which the call receives $\mathsf{cont}$ before $t_{\mathrm{seal}}(e)$ was obtained at \li{B6}, so $j\ge m\ge m^*_{e-1}$.
As in the proof of \cref{lem:width} (using $j\ge m^*_{e-1}\ge T_{\mathrm{seal}}(e-2)$ to exclude epochs $\le e-2$), $j$ was won or forced in epoch $e-1$, so $m^*_{e-1}\le j\le u_{e-1}$ by \cref{a:values}; by \cref{a:induct}(d) this window has at most $n$ slots, and the call handles distinct slots.
After $t_{\mathrm{seal}}(e)$, the call receives $\mathsf{cont}$ at most once more before reading $\obj{Sealed}[e]=1$ at \li{B6} or \li{B7}.
\end{proof}

\begin{lemma}\label{a:loop}
In each epoch $e$, a call executes at most $3W+n$ incrementing iterations of \li{R2} and at most one breaking iteration.
\end{lemma}

\begin{proof}
Within one epoch of a call, $f$ never decreases (a $\mathsf{cont}$ return hands off its final uniterated $f$), so incrementing iterations act on distinct values of $f$.
A breaking iteration jumps to \li{R4}, leaving the epoch or returning.

For $e\ge 1$, initially $f\ge m\ge m^*_{e-1}\ge\beta^*_e W$.
In Phase~1, $k<(\beta+2)W\le(\beta^*_e+3)W$, contributing at most $3W$ values of $f$.
In Phase~2, consider iterations at $j\ge(\beta^*_e+3)W$, and let $t_r$ be the read of $\obj{Ret}[e]$ at \li{B9}.
Because \li{R0} later reads $\obj{Sealed}[e]=0$, we have $\obj{Sealed}[e]=0$ at $t_r$, and $\obj{Ret}[e](t_r)\le j<k$.
By \cref{a:block}, $j$ is obtained solely from $\obj{Ctr}[e]$, and since all $\op{JumpTo}$ arguments are at most $(\beta^*_e+3)W\le j<k$, a $\FAI$ returning $j$ precedes the caller's $\FAI$ in $\obj{Ctr}[e]$'s linearization, invoked by a call $q$ that owns $j$.
If $q$ had finished $\proc{Resolve}(e,j,\dots)$ before $t_r$, it would have written $j+1$ to $\obj{Ret}[e]$, called $\proc{Seal}(e,\cdot)$ or $\proc{Pub}(e)$, or lost $\obj{Win}[j]$ at \li{R5} to an epoch $>e$ (forcing $\obj{Sealed}[e]=1$ before $t_r$); all are impossible.
Thus $q$ is still working on $j$ at $t_r$.
Since the caller works on $k$, at most $n-1$ such $j$ exist, giving at most $3W+n-1$ incrementing iterations.

For $e=0$, let $t_r$ be the read of $\obj{Ret}[0]$ at \li{B3}.
Every iterated $j$ satisfies $\obj{Ret}[0](t_r)\le j<k$.
Because the caller's $\obj{Ctr}[0].\FAI$ returned $k>j$ before $t_r$, a $\FAI$ returning $j$ precedes it in $\obj{Ctr}[0]$'s linearization and was invoked before $t_r$ by an owner $q$ of $j$.
Since \li{R0} reads $\obj{Sealed}[0]=0$ after $t_r$, the same three ways for $q$ to finish $\proc{Resolve}(0,j,\dots)$ before $t_r$ are excluded, so $q$ is still working on $j$ at $t_r$, giving at most $n-1$ iterations.
\end{proof}

\begin{lemma}\label{a:steps}
Every \DecHead{} of \cref{alg:bfi} (with $W=n+1$) takes at most $4(\cU+\cS)+145n+62$ register steps and at most $22n+24$ test-and-set operations.
\end{lemma}

\begin{proof}
Each max-register operation costs $n$ register steps (\cref{lem:maxreg}); each $\obj{Ctr}[e].\FAI$ costs at most $\cU+\cS+17n+2$ register steps and $n$ test-and-set operations (\cref{lem:fai,lem:jumpfi}); each $\op{JumpTo}$ costs $n$.
Line \li{B1} costs $n$ register steps, and each call works in at most two epochs.
For one epoch $e\ge 1$ (epoch~$0$ costs strictly less), the breakdown is:
\begin{center}
\small
\begin{tabular}{@{}lll@{}}
\toprule
\textbf{Component (epoch $e\ge 1$, $W=n+1$)} & \textbf{Register steps} & \textbf{TAS} \\
\midrule
Lines \li{B2} ($1$) and \li{B4} ($4n$) & $4n+1$ & $0$ \\
Phase~1 (\li{B6}: $\le 3W-1=3n+2$ values of $c$) & $3n+2$ & $3n+2$ \\
$\le n+1$ $\mathsf{cont}$ calls of \proc{Resolve} outside \li{R2} (\cref{a:cont}) & $5n+5$ & $2n+2$ \\
Loop \li{R2} ($\le 3W+n=4n+3$ inc.\ $+$ $1$ break, \cref{a:loop}) & $12n+11$ & $4n+4$ \\
Phase~2 (\li{B7} $\le 2\times$; \li{B8} body $3n$; \li{B9} read $n$) & $2(\cU+\cS)+42n+8$ & $2n+2$ \\
Epoch exit outside \li{R2}: final \proc{Resolve} (\li{R4}/\li{R5} $+$ \proc{Seal}), \\
\quad or $\proc{Pub}(e)$ after $\obj{Sealed}[e]=1$ at \li{B2}/\li{B6}/\li{B7} ($\le 4n+1$) & $6n+4$ & $2$ \\
\midrule
\textbf{Subtotal per epoch} & $2(\cU+\cS)+72n+31$ & $11n+12$ \\
\bottomrule
\end{tabular}
\end{center}
For Phase~1, by \cref{a:block} either initial $\beta=\beta^*_e$ (at most $2W$ values of $c$ before a \li{B8} switch, after which $c\ge k+1\ge(\beta^*_e+2)W+1$ leaves at most $W-1$ more, totaling at most $3W-1$) or initial $\beta=\beta^*_e+1$ (starting at $c\ge m\ge(\beta^*_e+1)W$, at most $2W$ values and no switch).
In Phase~1, every read of $\obj{Sealed}[e]$ that returns $0$ is followed by a test of $\obj{Alloc}[e,c]$ and is charged to that test; a read that returns $1$ ends the epoch with $\proc{Pub}(e)$ and is charged to the last row, which then has no final \proc{Resolve}.
The same holds for an exit in Phase~2, whose reads of $\obj{Sealed}[e]$ are already in the Phase~2 row.
Doubling for two epochs and adding $n$ for \li{B1} yields $4(\cU+\cS)+145n+62$ register steps and $22n+24$ test-and-set operations.
\end{proof}

\subsection{Linearizability}

By \cref{a:steps}, every \DecHead{} terminates; as in \cref{sec:compose}, we linearize a complete atomic execution $E$.

\paragraph{Covering events and prefix of won slots.}
A \emph{covering event of epoch $e$ for slot $k$} is a $\obj{Win}[k]$ step inside $\proc{Resolve}(e,k,\dots)$, a win of $\obj{Slot}[e,k]$ at \li{R2}, or a write of $\mathsf{take}$ to $\obj{State}[e,k]$.

\begin{lemma}\label{a:cover}
\begin{enumerate}[label=(\roman*)]
\item Every write $\obj{Forced}[e,k]\gets 1$ is preceded by a covering event of epoch $e$ for $k$.
\item When $v$ is written to $\obj{Ret}[e]$ or $\obj{Init}[e+1]$, every slot $j<v$ already has a covering event of an epoch at most $e$.
\item When a call in epoch $e$ wins $\obj{Slot}[e,k]$ at \li{R2}, writes $(\mathsf{empty},L)$ at \li{R5}, or writes $\mathsf{take}$ at \li{R6} for slot $k$, every slot below $k$ (resp.\ below $L$) already has a covering event of an epoch at most $e$.
\end{enumerate}
\end{lemma}

\begin{proof}
\emph{(i)} At \li{R1}/\li{R6} this follows a write of $\mathsf{take}$; in \proc{Won}, a win of $\obj{Win}[k]$; at \li{R2}, either winning $\obj{Slot}[e,f]$ or losing it and reading $\mathsf{take}$ or $\bot$ from $\obj{State}[e,f]$ (if $\bot$, the winner of $\obj{Slot}[e,f]$ was a forcer at \li{R2}, since owners write $\obj{State}$ first).

\emph{(ii) and (iii)} By induction over time.
In \proc{Resolve}, slots below the initial $f$ are covered by~(ii) (or handed over from an earlier $\mathsf{cont}$).
The loop \li{R2} advances $f$ only after setting $\obj{Forced}[e,f]\gets 1$ (or when $f\in\var{skip}$, already set at \li{R1}/\li{R6}), giving~(iii) by~(i).
$\proc{Won}(e,k)$ writes $k+1$ after applying $\obj{Win}[k]$ (at \li{R6}, or after losing $\obj{Slot}[e,k]$ to a forcer at \li{R2}); any positive $x$ written by $\proc{Seal}$ or $\proc{Lost}$ originated as $(\mathsf{empty},x)$ at \li{R5}; $\proc{Pub}(e)$ copies from $\obj{Init}[e]$ or $\obj{Ret}[e]$.
\end{proof}

\begin{lemma}\label{a:prefix}
If slot $k$ has a covering event in $E$, then $\obj{Win}[k]$ is applied in $E$.
Hence the won slots form a prefix $\{0,\dots,M-1\}$.
The winner $w(k)$ of $\obj{Win}[k]$ returns $k$, every non-\EMPTY{} \DecHead{} is some $w(k)$, and $\obj{Tail}>k$ at some time before $w(k)$ returns.
\end{lemma}

\begin{proof}
By lexicographic induction on $(\text{epoch},\text{time})$ of the covering event.
A $\obj{Win}[k]$ step finishes immediately; $\mathsf{take}$ at \li{R6} proceeds to $\obj{Win}[k]$ in the complete execution $E$; $\mathsf{take}$ at \li{R1} follows $\obj{Forced}[e-1,k]=1$, yielding an epoch-$(e-1)$ covering event by \cref{a:cover}(i).
For a win of $\obj{Slot}[e,k]$ at \li{R2} at time $\tau$ by an owner of $k'>k$: if any read of $\obj{Init}[e]$ or $\obj{Ret}[e]$ before $\tau$ exceeds $k$, \cref{a:cover}(ii) gives an earlier covering event; otherwise \cref{a:obtain} shows $k$ was obtained, so its owner runs $\proc{Resolve}(e,k,\dots)$ in $E$, loses $\obj{Slot}[e,k]$, and either applies $\obj{Win}[k]$ or sees $\obj{Forced}[e-1,k]=1$ (invoking induction on $e-1$).

If $\obj{Win}[k]$ is won (at \li{R6}, or after losing $\obj{Slot}[e,k]$ to a \li{R2} forcer), every $j<k$ is covered (\cref{a:cover}(iii)) and hence won.
Only winners return integers, and $\obj{Tail}>k$ before $\ret(w(k))$ by \cref{a:tail}.
\end{proof}

\paragraph{Ordering of winners and empty witnesses.}

\begin{lemma}\label{a:late}
Let $j<v$ and let $w(j)$ win $\obj{Win}[j]$ while working in epoch $e$.
\begin{enumerate}[label=(\roman*)]
\item If $e\ge 1$, then $w(j)$ does not read a value greater than $j$ from $\obj{Init}[e]$ or $\obj{Issued}[e]$ at \li{B4}.
\item If $\obj{Ret}[e]\ge v$ at time $t_0$, then $w(j)$ is invoked before $t_0$.
\item Suppose a call in epoch $e'$ writes $v$ to $\obj{Ret}[e']$ at time $\sigma_1$, and before time $\sigma>\sigma_1$ either writes at least $v$ to $\obj{Init}[e'+1]$ or reads $\obj{Sealed}[e']=0$; if $e'$ is sealed, assume $v\le T_{\mathrm{seal}}(e')$. Then $w(j)$ is invoked before $\sigma$.
\end{enumerate}
\end{lemma}

\begin{proof}
\emph{(i)} Suppose $w(j)$ reads $x>j$ at \li{B4}.
If $x$ came from $\obj{Issued}[e]$, every $\obj{Ctr}[e].\FAI$ of $w(j)$ starts after a $\FAI$ returning $x$ ended, so it returns $>x>j$; if $x$ came from $\obj{Init}[e]$, then $x\le m^*_{e-1}+W-1<(\beta^*_e+2)W$, while $\obj{Ctr}[e].\FAI$ returns $\ge(\beta^*_e+2)W>x$ (\cref{a:block}).
Hence $w(j)$ must obtain $j$ at \li{B6}, yet every run of \li{B6} starts at $c\ge x>j$, impossible.

\emph{(ii)} Suppose $w(j)$ is invoked after $t_0$.
Every run of \li{B6} starts at $c>j$, so $w(j)$ receives $j$ from $\obj{Ctr}[e]$ (thus $j\ge(\beta^*_e+2)W$ if $e\ge 1$).
Let $\sigma\le t_0$ be the first write exceeding $j$ to $\obj{Ret}[e]$; its value is either $k'+1$ from $\proc{Won}(e,k')$ (for an owner of $k'\ge j$) or originates from an $(\mathsf{empty},x)$ written at \li{R5} by an owner of some $k'\ge x>j$ (as in \cref{a:witness}), and in either case $k'>j$ since $w(j)$ is the unique owner of $j$ and starts after $\sigma$.
Reads of $\obj{Ret}[e]$ before $\sigma$ are at most $j$, and reads of $\obj{Init}[e]$ are below $(\beta^*_e+2)W\le j$ (or $0$ if $e=0$).
By \cref{a:obtain}, $j$ was obtained before $\sigma$ by another call, which is impossible if $e=0$ or $j\ge(\beta^*_e+3)W$ (\cref{a:block}), and otherwise means $\obj{Alloc}[e,j]$ was already won before $\sigma$, causing unswitched $w(j)$ to lose \li{B8}.

\emph{(iii)} Suppose $w(j)$ starts after $\sigma$.
Since $\obj{CurEp}\ge e'$ before $\sigma$, $e\ge e'$.
If $e=e'$, apply~(ii) at $t_0=\sigma_1$.
If $e=e'+1$, then $\obj{Init}[e]\ge v>j$ when $w(j)$ reads \li{B4} (either written before $\sigma$, or via $m^*_{e'}\ge v$ because $\obj{Sealed}[e']=0$ after $\sigma_1$), contradicting~(i).
If $e\ge e'+2$, then $j<v\le T_{\mathrm{seal}}(e')\le L^*_{e'+1}\le m^*_{e'+1}\le m^*_{e-1}$, again contradicting~(i).
\end{proof}

\begin{corollary}\label{a:rt}
If $j<i$, then $\inv(w(j))<\ret(w(i))$.
\end{corollary}

\begin{proof}
Apply \cref{a:late}(iii) to $\proc{Won}(e_i,i)$ of $w(i)$ with $v=i+1$ (using $i<T_{\mathrm{seal}}(e_i)$ by \cref{a:tail}).
\end{proof}

Assign each \DecHead{} $o$ returning \EMPTY{} a witness time $\tau(o)$ and value $L(o)$:
\begin{itemize}
\item if $o$ returns at \li{R5}, $\tau(o)$ is its \li{R1} read of $\obj{Tail}$ and $L(o)=L$;
\item if $o$ returns at \li{B10} with $e_0$ read at \li{B1}, then $\tau(o)=\tau^*_{e_0+1}$ and $L(o)=L^*_{e_0+1}$ (\cref{a:witness}).
\end{itemize}

\begin{lemma}\label{a:empty}
For every \DecHead{} $o$ returning \EMPTY{}:
\begin{enumerate}[label=(E\arabic*)]
\item $\inv(o)<\tau(o)<\ret(o)$;
\item $\obj{Tail}=L(o)$ at time $\tau(o)$, and $L(o)\le M$;
\item $\inv(w(j))<\tau(o)$ for every $j<L(o)$;
\item $\ret(w(i))>\tau(o)$ for every $i\ge L(o)$.
\end{enumerate}
\end{lemma}

\begin{proof}
\emph{(E1)} Immediate at \li{R5}; at \li{B10}, $o$ read $\obj{CurEp}=e_0$ before $t_{\mathrm{st}}(e_0+1)<\tau^*_{e_0+1}<t_{\mathrm{seal}}(e_0+1)$ and returns after $\proc{Pub}(e_0+1)$, which follows $t_{\mathrm{seal}}(e_0+1)$.

\emph{(E2)} $L(o)$ is the exact value read from $\obj{Tail}$ at $\tau(o)$; every slot below $L(o)$ is covered (\cref{a:cover}(iii)), so $L(o)\le M$ (\cref{a:prefix}).

\emph{(E3)} By construction, $L=L(o)$ was written as $(\mathsf{empty},L)$ by the owner $p^*$ of a slot $k^*\ge L$ in some epoch $e$, after reading $\obj{Sealed}[e]=0$ at \li{R0} and \li{R3} (so $L\le T_{\mathrm{seal}}(e)$ and $k^*\le u_e$).
Suppose for a contradiction that $w(j)$ ($j<L$) wins in epoch $e_j$ and starts after $\tau=\tau(o)$; then $e_j\ge e$.
We rule out each value of $e_j$:
\begin{enumerate}[label=\textbf{Case \arabic*:},leftmargin=*,align=left]
\item \emph{$e_j=e=0$.} $p^*$ received $k^*>j$ from $\obj{Ctr}[0]$ before $\tau$, so the $\FAI$ returning $j$ started before $\tau$.
\item \emph{$e_j=e\ge 1$ and $w(j)$ gets $j$ from $\obj{Ctr}[e]$.} Reads of $\obj{Ret}[e]$ before $\tau$ are at most $j$ (\cref{a:late}(ii)), $p^*$ obtained $k^*>j$ before $\tau$, and \cref{a:obtain} contradicts $w(j)$ starting after $\tau$ just as in \cref{a:late}(ii).
\item \emph{$e_j=e\ge 1$ and $w(j)$ wins $\obj{Alloc}[e,j]$ at \li{B6}.} If $p^*$ obtained $k^*$ from $\obj{Ctr}[e]$, it wrote $\obj{Issued}[e]\ge k^*>j$ before $\tau$, contradicting \cref{a:late}(i). Otherwise $p^*$ won $\obj{Alloc}[e,k^*]$ in a \li{B6} run starting at $s$. If $s\le j$, $p^*$ tested $\obj{Alloc}[e,j]$ before $\tau$, impossible since $w(j)$ wins it later. If $s>j$, then $s$ came from a value $>j$ in $\obj{Ret}[e]$ (contradicting \cref{a:late}(ii)), in $\obj{Init}[e]$ or $\obj{Issued}[e]$ (contradicting \cref{a:late}(i)), or from $k+1$ after $p^*$ lost $\obj{Alloc}[e,k]$ at \li{B8} with $k\ge j$: if $k=j$ then $\obj{Alloc}[e,j]$ was already won before $\tau$, while if $k>j$ then $p^*$ wrote $\obj{Issued}[e]\ge k>j$ before \li{B8}, contradicting \cref{a:late}(i).
\item \emph{$e_j=e+1$.} If $j<m^*_e$, $w(j)$ reads $\obj{Init}[e+1]>j$, contradicting \cref{a:late}(i). Otherwise $m^*_e\le j<L\le k^*\le u_e\le m^*_e+W-2<(\beta^*_{e+1}+2)W$, so $w(j)$ won $\obj{Alloc}[e+1,j]$ in Phase~1 with $L_c\ge T_{\mathrm{seal}}(e)\ge L>j$ ($\var{fast}=\mathit{true}$). Every read of $\obj{Init}[e]$ and $\obj{Ret}[e]$ by $p^*$ before \li{R3} occurs before $t_{\mathrm{seal}}(e)$ and therefore returns at most $m^*_e\le j$, so $p^*$'s variable $f$ could advance past $j$ only by stepping through $j$ in \li{R2} (or adding $j$ to $\var{skip}$ in a $\mathsf{cont}$ call at \li{R1}/\li{R6}). Hence $p^*$ set $\obj{Forced}[e,j]\gets 1$ before $t_{\mathrm{seal}}(e)$, so $w(j)$ exits at \li{R0} or \li{R1} without applying $\obj{Win}[j]$.
\item \emph{$e_j\ge e+2$.} Here $j<L\le T_{\mathrm{seal}}(e)\le m^*_{e+1}\le m^*_{e_j-1}$, contradicting \cref{a:late}(i).
\end{enumerate}

\emph{(E4)} By \cref{a:prefix}, $\obj{Tail}>i\ge L(o)$ before $\ret(w(i))$, which must follow $\tau(o)$ by monotonicity of $\obj{Tail}$.
\end{proof}

\begin{proof}[Proof of \cref{thm:bfi}]
The step bounds are \cref{a:steps} and \cref{lem:maxreg}.
For linearizability of $E$, let $t_{\mathrm{av}}(r)$ be the time of the first $\op{Grow}$ making $\obj{Tail}\ge r$ ($r\ge 1$), and for $0\le i<M$ set
\[
\phi(i)=\max\bigl(\{t_{\mathrm{av}}(j+1):j\le i\}\cup\{\inv(w(j)):j\le i\}\cup\{\tau(o):L(o)\le i\}\bigr),
\]
where $o$ ranges over \EMPTY{} calls.
Then $\phi$ is nondecreasing, and $\inv(w(i))\le\phi(i)<\ret(w(i))$ by \cref{a:prefix,a:rt} and (E4).
Whenever $j<L(o)$, we also have $\phi(j)<\tau(o)$ by (E2) and (E3).

Order all operations lexicographically by key: a $\op{Grow}$ or $\op{ReadTail}$ at time $t$ gets $(t,0,0)$; an \EMPTY{} call $o$ gets $(\tau(o),1,\inv(o))$; and $w(i)$ gets $(\phi(i),2,i)$.
Every first coordinate lies inside its operation's interval, preserving $\rt$.
Just before $w(i)$, the head is $i$ and $\obj{Tail}\ge i+1$, so $w(i)$ legally returns $i$.
Just before an \EMPTY{} call $o$, $\obj{Tail}=L(o)$ by (E2) and $w(j)$ precedes $o$ if and only if $j<L(o)$, so the head equals $L(o)$ and \EMPTY{} is legal.
Each $\op{ReadTail}$ returns the maximum preceding $\op{Grow}$ argument.
\end{proof}

\section{Eventual fixing of the first element}\label{app:freeze}

This appendix proves \cref{thm:limits}(b) and \cref{cor:sl}, using the valency setup of \cref{sec:freeze} (with $\mathcal{A}$ initialized in arbitrary states).
Following~\cite[full version, Theorem~1]{ACE2026}, \cref{lem:uniform} replaces their use of strong linearizability (their Claim~2), and since enqueues repeat, the third enqueuer can itself dequeue, so $n\ge 3$ suffices where their one-shot setup needs $n\ge 4$; unlike the reductions of~\cite{ACH2015,ACE2025}, the argument needs no readable base objects.

Call a configuration \emph{reachable} if some finite enqueue-only execution ends in it.
In every configuration each of $p_1,p_2,p_3$ has exactly one enabled enqueue-only event (invoke $\Enq(i)$ if idle, otherwise its next base step or response), and $C\sigma$ denotes the configuration after event $\sigma$.
By lock-freedom, a process $p_i$ ($i\in\{1,2,3\}$) running solo from a reachable configuration takes infinitely many events and is idle infinitely often, and a solo \Deq{} from a reachable configuration returns.
A configuration $C$ \emph{determines} $v$ if for every finite enqueue-only extension from $C$ and every process $q$ idle at its end, a solo \Deq{} by $q$ returns $v$.
Thus an execution with a completed \Enq{} determines $v$ (\cref{def:determines}) if and only if its final configuration does, and enqueue-only extensions of a configuration determining $v$ also determine $v$.
A reachable configuration determines at most one value: let $p_1$ run solo until it is idle and then run a solo \Deq{}.
We say $v$ is a \emph{value} of $C$ if some enqueue-only extension from $C$ reaches a configuration determining $v$; $C$ is \emph{bivalent} if it has two distinct values and \emph{$u$-valent} if $u$ is its only value.

\begin{proof}[Proof of \cref{thm:limits}(b)]
Assume for a contradiction that every infinite enqueue-only execution has a finite prefix that determines a value, and let $D_0$ be the bound of \cref{lem:uniform}.
Then every reachable configuration $C$ reached by at least $D_0$ events determines a value, since a prefix of the execution reaching $C$ does.
\begin{enumerate}[label=(\roman*)]
\item \emph{Every reachable $C$ has a value}: let $p_1$ run solo for $D_0$ events.
Hence a reachable configuration that is not bivalent is $u$-valent for some $u$, and its enqueue-only extensions are then also $u$-valent.
If $C$ determines $v$, then every value of $C$ is determined by an extension of $C$, so it equals $v$; thus \emph{a bivalent configuration is reached by fewer than $D_0$ events}.
\item \emph{The initial configuration is bivalent.}
Let $p_1$ run solo until it has taken at least $D_0$ events and is idle; the resulting configuration determines some $v$, so a solo \Deq{} by $p_1$ then returns $v\ne\EMPTY$.
By linearizability a \Deq{} returns a value whose \Enq{} was invoked, so $v=1$.
In the same way, $2$ is a value of the initial configuration.
\item \emph{Indistinguishability.} Let $C,C'$ be reachable, $C$ $u$-valent and $C'$ $u'$-valent, and suppose $C$ and $C'$ agree on all base objects and on the local state of $p_r$ for some $r\in\{1,2,3\}$. Then $u=u'$.
Indeed, run $p_r$ solo from $C$ until it has taken at least $D_0$ events and is idle, reaching $D$.
Since $p_r$ sees the same memory and has the same local state, the same events are enabled from $C'$, with the same responses, and reach $D'$ that agrees with $D$ on all base objects and on $p_r$.
$D$ and $D'$ determine values, which are values of $C$ and $C'$, hence $u$ and $u'$.
A solo \Deq{} by $p_r$ behaves identically from $D$ and $D'$, so $u=u'$.
\end{enumerate}
Starting from the initial configuration, repeatedly take an enabled enqueue-only event that keeps the configuration bivalent.
By~(i) this stops, after fewer than $D_0$ events, at a bivalent reachable $C$ in which the enabled events $\sigma_1,\sigma_2,\sigma_3$ of $p_1,p_2,p_3$ all lead to non-bivalent, hence univalent, configurations.
Since $C$ is bivalent it determines no value, so every value of $C$ is a value of some $C\sigma_i$.
Hence there are $p\ne q$ such that $C\sigma_p$ is $u$-valent and $C\sigma_q$ is $w$-valent with $u\ne w$.
Let $p_r$ be the third process.
The event $\sigma_p$ does not change the local state of $q$, so in $C\sigma_p$ process $q$ is poised to perform the same event as $\sigma_q$ (if $\sigma_q$ is a base step: the same operation on the same object, possibly with another response); write $C\sigma_p\sigma_q$ for the result, and symmetrically $C\sigma_q\sigma_p$.
This configuration is reachable and $u$-valent, and $C\sigma_q\sigma_p$ is $w$-valent, by~(i).
We obtain two configurations, one $u$-valent and one $w$-valent, that agree on all base objects and on $p_r$, contradicting~(iii):
\begin{itemize}
\item If $\sigma_p$ changes no base object (an invocation, a response, or a register \op{Read}), take $C\sigma_p\sigma_q$ and $C\sigma_q$: both apply only $\sigma_q$'s operation to the same memory. Symmetrically if $\sigma_q$ changes no base object.
\item If $\sigma_p,\sigma_q$ are steps on distinct objects, take $C\sigma_p\sigma_q$ and $C\sigma_q\sigma_p$.
\item If both are steps on the same object $X$ and the new state of $X$ under $\sigma_q$'s operation does not depend on the old one (a register \op{Write}, a \op{Swap}, or a \op{TAS}, which always leaves~$1$), take $C\sigma_p\sigma_q$ and $C\sigma_q$: both leave $X$ in the state written by $q$, and $\sigma_p$ touches no other object. Symmetrically for $\sigma_p$.
\item Otherwise both are $\FAI$ on the same $X$, which leave $X$ at its old value plus $2$ in either order; take $C\sigma_p\sigma_q$ and $C\sigma_q\sigma_p$.
\end{itemize}
These cases are exhaustive for registers, test-and-set bits, swap objects and fetch-and-increment objects.
In the third and fourth cases $p$ and $q$ may receive different responses in the two configurations (for instance, which of them won $X$), but $p_r$ observes only the memory and its own state.
\end{proof}

\begin{corollary}\label{cor:sl}
No lock-free linearizable $n$-process queue ($n\ge 3$) from registers, test-and-set bits, swap objects and fetch-and-increment objects is strongly linearizable from some point on (nor, in particular, strongly linearizable).
\end{corollary}

\begin{proof}
Suppose $\mathcal{A}$ is strongly linearizable from some point on with linearization map $\mathcal{L}$ and threshold function $B\colon\N\to\N$.
Let $\alpha$ be the infinite enqueue-only execution guaranteed by \cref{thm:limits}(b).
By lock-freedom, infinitely many operations complete in $\alpha$, so some finite prefix $E$ of $\alpha$ contains at least $\max(1,B(1))$ completed operations.
The first operation of $\mathcal{L}(E)$ is $\Enq(v)$ for some $v$.
For any finite enqueue-only extension $E'$ of $E$ and any process $q$ idle at the end of $E'$, let $E''$ extend $E'$ by a solo \Deq{} of $q$.
Since $E''$ extends $E$, $\mathcal{L}(E'')$ begins with the same $\Enq(v)$, and its sole \Deq{} must return $v$.
Thus $E$ determines $v$, contradicting the choice of $\alpha$.
\end{proof}

\section{Unbounded allocation of single-use base objects}\label{app:space}

This appendix proves \cref{prop:space} via a short valency argument using \cref{lem:critical} and the indistinguishability fact from \cref{app:valency}.

\begin{proof}[Proof of \cref{prop:space}]
Call an execution \emph{settled} if no operation is pending in it and the number of \Enq{} operations equals the number of \Deq{} operations that returned an item.
In every linearization of a settled execution, the queue is empty at the end.
By lock-freedom, any operation running alone terminates.
We inductively build settled executions $E_0,E_1,\dots$, involving only $p_1$ and $p_2$, such that $E_m$ extends $E_{m-1}$ by one \Enq{} followed by two \Deq{} operations and modifies at least one non-register base object whose state was still initial at the end of $E_{m-1}$.
Start with the empty execution $E_0$.
Because every linearization of $E_m$ orders the rounds sequentially, the queue never holds more than one item in any linearization.

Given $E_{m-1}$, let $p_1$ run $\Enq(1)$ alone, reaching a configuration $C_0$ in which the queue holds the single item $1$.
Introduce two fresh registers $R_1,R_2$ (initially $\bot$), and from $C_0$ let each $p_i$ ($i\in\{1,2\}$) execute the following protocol: write $R_i\gets i-1$, perform $\Deq()$ on $\mathcal{Q}$, and decide $i-1$ if $\Deq()$ returns $1$, or the value read from $R_{3-i}$ if $\Deq()$ returns \EMPTY{}.

\emph{Wait-freedom and bivalence.}
Each process invokes at most one \Deq{} after $C_0$.
Any infinite execution from $C_0$ would therefore be an infinite execution of $\mathcal{Q}$ in which at most one operation completes after $C_0$, contradicting lock-freedom; hence the protocol is wait-free.
If a process $p_i$'s \Deq{} returns \EMPTY{}, then in every linearization the other process's \Deq{} precedes it and returns the item $1$; thus the other process invoked its \Deq{}, and wrote $R_{3-i}$, before $p_i$'s \Deq{} returned, so $p_i$ reads the winner's input from $R_{3-i}$ (even if the winner's \Deq{} is still pending).
Thus both processes agree on the input of the process that obtains the item.
Running alone from $C_0$, $p_1$ decides $0$ and $p_2$ decides $1$, so $C_0$ is bivalent.

\emph{Critical object and extending $E_{m-1}$.}
Apply \cref{lem:critical} from $C_0$ to obtain a bivalent configuration $C$ and next steps $\sigma_p,\sigma_q$ of $\{p,q\}=\{p_1,p_2\}$ accessing the same base object $X$.
If one step, say $\sigma_x$, leaves $X$ unchanged and $y$ is the other process, then $C\sigma_x\sigma_y$ and $C\sigma_y$ agree on all objects and on $y$.
If both steps write to a register, then $C\sigma_p\sigma_q$ and $C\sigma_q$ agree on all objects and on $q$.
Both cases violate the indistinguishability fact.
Hence $X$ is a non-register base object of $\mathcal{Q}$ modified by $\sigma_p$.
Because $X$'s state changes at most once, $X$ is still in its initial state in $C$ and therefore at the end of $E_{m-1}$.

Take the execution from $C_0$ to $C\sigma_p$ (which modifies $X$), delete all steps on $R_1$ and $R_2$ (which $\mathcal{Q}$ ignores), and let $p_1$ and then $p_2$ finish their \Deq{} operations solo.
Exactly one returns $1$ and the other returns \EMPTY{}, so appending $\Enq(1)$ and this execution to $E_{m-1}$ gives the settled execution $E_m$.

Finally, the proof relies only on the fact that a settled execution leaves the object empty, inserting one item into an empty object and running a solo removal returns that item, and among two concurrent removals from a one-item object exactly one returns the item.
Stacks and bags satisfy the same conditions, so the lower bound holds for them as well.
\end{proof}

\section{Proofs for unbounded concurrency}\label{app:uc}

This appendix proves \cref{thm:uc} from \cref{sec:uc}.
Identify the unbounded process set $p_1,p_2,\dots$ with $\N=\{0,1,2,\dots\}$ via $p_i\leftrightarrow i-1$.
For a finitely supported map $S\colon\N\to\N$, write $\operatorname{supp}(S)=\{q\in\N:S[q]\ge 1\}$, $|S|=\sum_{q\in\operatorname{supp}(S)} S[q]$, and $\items(S)=\{(q,c):q\in\operatorname{supp}(S),\ 1\le c\le S[q]\}$, extending \cref{sec:model}.
Throughout, the \emph{algorithm} is the simple queue of \cref{alg:core,alg:simple}: \Enq{} calls \Publish{} (\li{P1}--\li{P5}), and \Deq{} runs \li{D1}--\li{D12}, invoking lazy \OpenCut{} (\li{O4}--\li{O8}) and \Closed{} (\li{O1}--\li{O3}).
Its sub-objects are $\obj{EnqCount}$, $\obj{MaxPub}$, $\obj{Head}$, and the bits $\obj{Claim}[e]$, while $\obj{ItemData}$, $\obj{PubSnap}$, and $\obj{Open}$ are base registers (below, operation counts include both sub-object and base-register operations).
In an \emph{atomic execution}, all four sub-object families behave atomically under unbounded concurrency: $\obj{EnqCount}$ returns finitely supported maps from $\N$ to $\N$, $\obj{MaxPub}$ is an atomic max register, $\obj{Head}$ is an atomic readable fetch-and-increment object, and each $\obj{Claim}[e]$ is an atomic test-and-set bit.
For an operation $o$, its \emph{total contention} $k(o)$ is the number of processes that take at least one step before $o$ returns (or across the whole finite execution if $o$ is pending).

\subsection{Safety}\label{app:uc-safe}

\begin{lemma}\label{lem:uc-embed}
Let $E$ be a finite atomic execution of the algorithm under unbounded concurrency, let $P$ be the finite set of processes with an event in $E$, put $m=\max(2,|P|)$, and let $\pi\colon P\to\{1,\dots,m\}$ be strictly increasing.
Renaming every $q\in P$ to $\pi(q)$ throughout $E$ (in events, vectors $S$, items $(q,c)$, and addresses $\obj{ItemData}[q,c]$, $\obj{Claim}[(q,c)]$) produces an atomic execution of the $m$-process simple queue.
\end{lemma}

\begin{proof}
None of \li{P1}--\li{P5}, \li{O1}--\li{O8}, or \li{D1}--\li{D12} mentions $n$, so every renamed process executes the $m$-process code on the same responses.
A \op{Scan} of $\obj{EnqCount}$ returns only entries of processes in $P$; renaming and zero-padding gives the $m$-process snapshot vector.
Because $\pi$ is increasing, it preserves the lexicographic item order used at \li{O8}.
All other objects have identical sequential specifications in both models.
\end{proof}

\begin{corollary}\label{cor:uc-safe}
Every finite atomic execution of the algorithm under unbounded concurrency has a linearizable history, and all lemmas of \cref{sec:core,sec:simple} hold in it with $n=m$.
\end{corollary}

\begin{proof}
Apply \cref{lem:uc-embed}; the proof of \cref{thm:simple} shows that every atomic execution of the $m$-process algorithm has a linearizable history, and renaming back preserves this.
\end{proof}

For completeness, note that $n$ enters the proofs of \cref{sec:core,sec:simple} only in step bounds (\cref{lem:prefix,lem:opencut,lem:padding,lem:retry}) and in the fixed-$n$ implementations of snapshots, max registers, and $\obj{Head}$; the ticket lemma (\cref{lem:tickets}) never uses $n$.

\subsection{Prefix-dependent and contention bounds in atomic executions}

\begin{lemma}\label{lem:uc-local}
In every finite atomic execution under unbounded concurrency:
\begin{enumerate}[label=(\alph*)]
\item Let $\alpha$ be an attempt with ticket $h$ reading $M_1\le h$ at \li{D5}. Then $\alpha$ calls \Publish{} at most $h+1-M_1$ times at \li{D8}. The tickets $M_1-1,\dots,h$ were drawn by pairwise distinct processes, so $h+1-M_1\le k(D)-1$ for the \Deq{} $D$ of $\alpha$.
\item If $\OpenCut(h)$ starts after $\obj{MaxPub}$ held $M\ge h+1$, with $d=b^*(h)-a^*(h)$, it executes at most $d$ iterations of \li{O5}, at most $3d-1$ calls of \Closed{}, and at most $d$ test-and-set operations. Also $d\le M$, and $d$ is at most the number of processes that executed \li{P2} before the call started.
\item If a \Deq{} $D$ has first ticket $h_{\mathrm{first}}$ and executes $R$ retrying attempts at \li{D12}, then $R\le h_{\mathrm{first}}$ and $R$ is at most the number of processes that drew a ticket below $h_{\mathrm{first}}$.
\end{enumerate}
\end{lemma}

\begin{proof}
\emph{(a)} Every \Publish{} inside \li{D8} increments its caller's entry of $\obj{EnqCount}$ after the previous $\obj{MaxPub}$ read $M'\le h$, hence scans a vector strictly above $S^*_{M'}$ and max-writes at least $M'+1$; thus the subsequent read returns at least $M'+1$.
Starting from $M_1$, at most $h+1-M_1$ calls to \Publish{} occur before $M>h$.
If two tickets $i_1<i_2$ in $\{M_1-1,\dots,h\}$ were drawn by the same process, the attempt drawing $i_2$ read $h_{\mathrm{pre}}\ge i_1+1\ge M_1$ and then $M_{\mathrm{pre}}\le M_1$ at \li{D3} (before \li{D5} of $\alpha$), so it would have returned \EMPTY{} at \li{D3}.
Hence these $h+2-M_1$ tickets belong to distinct processes, giving $h+2-M_1\le k(D)$.

\emph{(b)} The proof of \cref{lem:opencut}(3) proves all three bounds in terms of $d$ without using $n$.
Because $M$ is stable and exceeds $h$, $d\le b^*(h)\le M$.
By \cref{lem:prefix}, $S^*_{b^*}[q]-S^*_{a^*}[q]\le 1$ for every $q$, so $d=\sum_q(S^*_{b^*}[q]-S^*_{a^*}[q])$ is at most the number of processes with $S^*_{b^*}[q]\ge 1$, each of which executed \li{P2} before $t_{b^*}\le t_M$ and hence before the call.

\emph{(c)} If $R=0$, both bounds are trivial, so assume $R\ge 1$.
Let $\alpha_1,\dots,\alpha_R$ be $D$'s retrying attempts, claiming dummies $e_r$ created by attempts $\gamma_r$ of processes $q_r$ with tickets $g_r\le h_{\mathrm{first}}$.
As in \cref{lem:retry}, $\gamma_r\ne\alpha_1$ (only $\gamma_r$ padded), so $g_r<h_{\mathrm{first}}\le h(\alpha_{r'})$.
Let $\tau_r$ be $\gamma_r$'s last read of $\obj{MaxPub}$ before publishing $e_r$ (returning $M_r\le g_r$, with $M_r\ge 1$ by \li{D3}), pick $r^*$ maximizing $\tau_{r^*}$, and set $K=M_{r^*}\in\Kst$.
Then $K\le g_{r^*}<h(\alpha_r)$, so $e_r\notin I_K$ by \cref{lem:opencut}(2).
If $q_a=q_b$ for $a\ne b$ with $e_a$ published before $e_b$, then $e_a$'s \Publish{} finished before $\tau_b\le\tau_{r^*}$, max-writing a key $k_a\le K$ with $e_a\in I_{k_a}\subseteq I_K$, a contradiction.
Thus $q_1,\dots,q_R$ are distinct processes with distinct tickets $g_r\in\{0,\dots,h_{\mathrm{first}}-1\}$, bounding $R$ by both $h_{\mathrm{first}}$ and the number of processes that drew a ticket below $h_{\mathrm{first}}$.
\end{proof}

\subsection{Unbounded composition and register sub-objects}\label{app:uc-compose}

Because the composition construction of \cref{app:compose} depends only on the finiteness of the execution, it applies verbatim to finite executions under unbounded concurrency.
The \emph{trace} of a high-level operation is the sequence of completed sub-object operations it has invoked, paired with their responses.

\begin{lemma}\label{lem:uc-compose}
Let $\mathcal{A}'$ replace each sub-object $O_\lambda$ of $\mathcal{A}$ with a wait-free linearizable implementation under unbounded concurrency (using disjoint base objects and local variables, where completed operations take at least one step), and let $\Phi$ be a set of finite traces.
\begin{enumerate}
\item If no operation in any finite atomic execution of $\mathcal{A}$ has its trace in $\Phi$, then no operation in any finite execution of $\mathcal{A}'$ has its trace in $\Phi$.
\item If, moreover, every operation of $\mathcal{A}$ given arbitrary type-correct responses either returns after finitely many sub-object operations or has a finite prefix of its trace in $\Phi$ (with finite local computation between operations), then $\mathcal{A}'$ is wait-free under unbounded concurrency.
\end{enumerate}
\end{lemma}

\begin{proof}
\emph{(1)} If an operation $o$ has trace $\sigma\in\Phi$ in a finite execution $E'$ of $\mathcal{A}'$, apply the finite construction of \cref{app:compose} to the prefix of $E'$ ending at the last step of $\sigma$'s final operation; the resulting finite atomic execution of $\mathcal{A}$ gives $o$ the same trace $\sigma$, a contradiction.

\emph{(2)} Suppose a process $p$ takes infinitely many steps in an infinite execution $E'$ of $\mathcal{A}'$ inside one operation $o$ that never returns.
Because each sub-object implementation is wait-free, every sub-object call of $o$ returns, so $o$ generates an infinite trace.
By hypothesis, some finite prefix $\sigma\in\Phi$ occurs in a finite prefix of $E'$, contradicting~(1).
\end{proof}

\begin{lemma}[Snapshots and max registers]\label{lem:uc-snap}
Under unbounded concurrency, there are wait-free linearizable implementations from registers only of:
\begin{enumerate}[label=(\roman*)]
\item a snapshot where $\op{Update}(p,v)$ writes cell $p$ and $\op{Scan}()$ returns all written cells~\cite{GMT2001} (interface as in~\cite[Section~3]{AMW2011}; a construction is also proved in our Lean formalization);
\item a max register from a snapshot of~(i), where process $p$ keeps local $\var{last}=0$, $\op{MaxWrite}(v)$ sets $\var{last}\gets\max(\var{last},v)$ and calls $\op{Update}(p,\var{last})$, and $\op{ReadMax}()$ returns the maximum entry of a $\op{Scan}$ (or $0$).
\end{enumerate}
\end{lemma}

\begin{proof}
Part~(i) is cited.
For~(ii), each cell stores its process's running maximum, so linearizing each \op{MaxWrite} at its \op{Update} and each \op{ReadMax} at its \op{Scan} is legal and respects $\rt$; wait-freedom follows immediately since each operation performs one snapshot call.
(One-shot snapshot cells even suffice for each snapshot: $p$'s $c$-th \op{Update} writes a fresh cell $(p,c)$ carrying its value, and a \op{Scan} takes for each $p$ the value of its largest written $c$, or the maximum value for the max register, because $p$ writes $(p,c)$ only after $(p,c-1)$ completes. If the snapshot requires every scanning process to write first, a scan can write $\bot$ under a fresh name.)
\end{proof}

\subsection{Test-and-set under unbounded concurrency}\label{app:uc-tas}

Afek, Gafni and Morrison~\cite{AGM2007} constructed general fetch-and-add and test-and-set objects under unbounded concurrency.
Their objects could be used here; because our queue invokes $\obj{Head}$ only via $\obj{Head}.\FAI=\op{F\&A}(1)$ and $\obj{Head}.\op{Read}=\op{F\&A}(0)$, we instead give simpler, self-contained constructions of test-and-set and readable fetch-and-increment with short proofs and local ranks, which are also the ones verified in Lean.

For test-and-set, we adapt the gated tournament of~\cite{AGTV1992,AWW1993} (\cref{app:tournament}) to an infinite unbalanced tree, included for self-containment: a balanced tree requires knowing $n$, whereas on an infinite unary spine with leaf $p$ at depth $p+1$, every path to the root is still finite, which is all that wait-freedom needs.

\begin{lemma}[Unbounded-concurrency test-and-set]\label{lem:uc-tas}
Under unbounded concurrency, there is a wait-free linearizable test-and-set bit built from one register and countably many binary two-process consensus objects, in which every consensus object is accessed by at most two distinct processes in every execution (with fixed roles $0$ and $1$).
\end{lemma}

\begin{proof}
Place a monotone gate register $\obj{done}\in\{0,1\}$ (initially $0$) and a binary two-process consensus object $C_d$ at each node $d\in\N$ along a unary spine $0,1,2,\dots$ (with $0$ as the root).
To execute \op{TAS}, process $p\in\N$ first reads $\obj{done}$; if $\obj{done}=1$, it returns $1$.
Otherwise, for $d=p,p-1,\dots,0$ in decreasing order, $p$ proposes $0$ at node $p$ (left child, role $0$) and $1$ at every node $d<p$ (right subtree, role $1$).
(\texttt{unbounded\_concurrency} in the Lean formalization uses these positional binary proposals, with the two bit values swapped.)
If $C_d$ returns a value different from $p$'s proposal, $p$ writes $\obj{done}\gets 1$ and returns $1$; if $p$ wins every node through $C_0$, it writes $\obj{done}\gets 1$ and returns $0$.
Since each role-input binary two-process consensus object can be implemented from any consensus-number-$2$ type plus two role-indexed registers, this places test-and-set in unbounded Common2 in the sense of~\cite{AWW1993,AGM2007}.

\emph{Wait-freedom and two-process access.}
Process $p$ takes at most $p+3$ steps (one gate read, at most $p+1$ consensus calls, and one gate write), so the object is wait-free.
Every call that reads $\obj{done}=0$ sets $\obj{done}\gets 1$ before returning, so each process passes the gate at most once.
Fix any finite execution $E$, and let $P_{\max}$ be the largest id of a process stepping in $E$.
We show by downward induction on $d$ from $P_{\max}$ to $0$ that (1) $C_d$ is accessed by at most two distinct processes, each at most once, with distinct roles ($0$ and $1$), and (2) at most one caller wins $C_d$.
For $d>P_{\max}$, no process accesses $C_d$.
For $d\le P_{\max}$, process $d$ is the only caller proposing $0$ at $C_d$, and any process $q>d$ calls $C_d$ (proposing $1$) only after winning $C_{d+1}$; by the induction hypothesis for $C_{d+1}$, there is at most one such winner $q>d$.
Hence the callers of $C_d$ are among $d$ and that unique winner $q$, which proves~(1); consensus agreement at $C_d$ then gives~(2).
Since every infinite execution is the union of its finite prefixes, every $C_d$ is accessed by at most two processes in every execution.

\emph{Linearizability.}
Fix any finite execution with a completed call.
Every completed call returning $1$ either read $\obj{done}=1$ or wrote $\obj{done}\gets 1$ before returning, so it responds after every gate-passing call was invoked.
If some call returned $0$ or its proposal was decided at $C_0$, take that unique call as $c^*$.
Otherwise every completed call returned $1$, so some call lost (hence completed) some $C_d$; by well-ordering of $\N$, there is a least node $d^*$ where some call completed $C_{d^*}$.
By consensus validity and uniqueness of each role at $C_{d^*}$, the call $c^*$ whose proposal won $C_{d^*}$ passed the gate and did not lose at nodes $>d^*$ (it reached $d^*$), at $d^*$ (it won), or at nodes $<d^*$ (none was completed); thus $c^*$ is pending.
Placing $c^*$ first (returning $0$), all other completed calls after $c^*$ in response-time order, and discarding all other pending calls yields a legal linearization respecting $\rt$.
\end{proof}

\subsection{Readable fetch-and-increment under unbounded concurrency}\label{app:uc-fi}

\begin{code}{alg:uc-fai}{Unbounded-concurrency readable fetch-and-increment, code for process $p$ (\li{F3} and \li{F5} changed from \cref{alg:fai}).}
\noindent Shared: snapshot $\obj{C}$ over $\N$; max register $\obj{MaxDone}$; registers $\obj{Done}[r,c,q]$ for $r,q\in\N$, $c\ge 1$, initially $\bot$; test-and-set bits $\obj{TS}[i]$, $i\in\N$. Local: $\var{myc}=0$, finitely supported map $\var{last}=\vec 0$.
\begin{tabbing}
\lbl{}\=\quad\=\quad\=\quad\=\kill
$\FAI()$:\\
\lbl{F1}\> $\var{myc}\gets\var{myc}+1$; \ $\obj{C}.\op{Update}(p,\var{myc})$\\
\lbl{F2}\> $S\gets\obj{C}.\op{Scan}()$; \ $\kappa\gets|S|$\\
\lbl{F3}\> \textbf{for} $r\in\operatorname{supp}(S)$ \textbf{with} $S[r]>\var{last}[r]$: \ $\obj{Done}[r,S[r],p]\gets\kappa$; \ $\var{last}[r]\gets S[r]$\cmt{changed: over $\operatorname{supp}(S)$}\\
\lbl{F4}\> $\obj{MaxDone}.\op{MaxWrite}(\kappa)$\\
\lbl{F5}\> $\ell\gets\min\bigl(\{\kappa\}\cup\{\obj{Done}[p,\var{myc},q]:q\in\operatorname{supp}(S),\ \obj{Done}[p,\var{myc},q]\ne\bot\}\bigr)$\cmt{changed: over $\operatorname{supp}(S)$}\\
\lbl{F6}\> \textbf{for} $i=\ell-1$ \textbf{downto} $0$: \ \textbf{if} $\obj{TS}[i].\op{TAS}()=0$ \textbf{then return} $i$\\
\lbl{F7}\> \textbf{assert} false\\[2pt]
$\op{Read}()$:\\
\lbl{F8}\> \textbf{return} $\obj{MaxDone}.\op{ReadMax}()$
\end{tabbing}
\end{code}

\emph{Idea.}
Only two lines of \cref{alg:fai} mention $n$: \li{F3} and \li{F5}.
Restricting \li{F3} to $\operatorname{supp}(S)$ is cosmetic, because every entry with $S[r]>\var{last}[r]$ is already positive.
The only substantive change is \li{F5}: the fixed-$n$ proof reads all $n$ registers $\obj{Done}[p,c,\cdot]$ only to reach the helper $p^*$ that first raised $\obj{MaxDone}$ to $b(\delta)$; if $S_\delta$ contains $S^*_b$, then $p^*\in\operatorname{supp}(S_\delta)$ is still read, and otherwise $\ell(\delta)\le |S_\delta|<b$ holds trivially (no extra scan of $\obj{MaxDone}$ is needed).
All remaining arguments are $n$-free.

\begin{lemma}[Unbounded-concurrency readable fetch-and-increment]\label{lem:uc-fi}
Under unbounded concurrency, \cref{alg:uc-fai} is a linearizable implementation of a readable fetch-and-increment object over an atomic snapshot $\obj{C}$, an atomic max register $\obj{MaxDone}$, registers and test-and-set bits, and admits a well-founded local rank that strictly decreases at every sub-object call.
\end{lemma}

\begin{proof}
\emph{Local rank.}
Assign each local state a pair in $\N\times\N$ ordered lexicographically: before \li{F1}, $(5,0)$; before \li{F2}, $(4,0)$; in \li{F3} with $L\ge 0$ remaining writes, $(3,L+1)$ (so $(3,1)$ immediately before \li{F4}); in \li{F5} with $L'\ge 1$ remaining reads from the finite set $\operatorname{supp}(S)$, $(2,L')$; in \li{F6} about to probe $\obj{TS}[i]$, $(1,i+1)$; before \li{F8}, $(1,0)$; and at return or \li{F7}, $(0,0)$.
Every sub-object call strictly decreases this rank regardless of the responses (if $\operatorname{supp}(S)=\emptyset$ under an arbitrary response, \li{F4} transitions directly from $(3,1)$ to \li{F7}; and \li{F7} makes no call), so every operation terminates after finitely many sub-object calls under arbitrary type-correct responses.

\emph{Chain, Done-coverage, and termination.}
Fix an atomic execution; write $\delta=(p,c)$ for $p$'s $c$-th $\FAI$, $S_\delta$ for its \li{F2} scan, $\ell(\delta)$ for its \li{F5} clamp bound (renamed from $k$ to avoid clashing with contention), $\val(\delta)$ for the bit it wins at \li{F6}, and $M(t)$ for the value of $\obj{MaxDone}$ at time $t$.
Because $\obj{C}$ increases by $+1$ in one cell per \li{F1}, scanned maps are totally ordered pointwise and determined by their finite sums: write $S^*_m$ for the scan of sum $m$ ($S^*_0=\vec 0$) and $A_m=\items(S^*_m)$, with $|A_m|=m$.
We record the $n$-free facts from \cref{app:fai} under the restricted \li{F3} and \li{F5}:
\begin{itemize}[itemsep=1pt,topsep=2pt]
\item \emph{Done-coverage:} After \li{F3} of any call of $p'$, $\var{last}$ equals that call's scan (every grown entry lies in $\operatorname{supp}(S)$), so each $\obj{Done}[q,d,p']$ is written at most once; if $\gamma$ of $p'$ completes \li{F3} with $S_\gamma[q]=d\ge 1$, then $\obj{Done}[q,d,p']$ holds a value at most $|S_\gamma|$ from before $\gamma$'s \li{F4} onward.
\item \emph{Witness and counting:} Every value written to $\obj{Done}[p,c,\cdot]$ is $|S|$ for a scan $S\ni(p,c)$, so $\ell(\delta)=|S|\ge 1$ for some scan $S\ni\delta$. For any $m\ge 1$, all calls with $\ell(\delta)\le m$ lie in the largest scan of sum at most $m$, so at most $m$ calls satisfy $\ell(\delta)\le m$.
\item \emph{Termination (every call wins):} If $\delta$ loses all of $\obj{TS}[\ell(\delta)-1],\dots,\obj{TS}[0]$, let $m\ge\ell(\delta)$ be least such that $\obj{TS}[m]=0$ after $\delta$'s last probe (it exists because only finitely many bits are set at that time). Each $\obj{TS}[i]$ ($i<m$) was won by a distinct call $w(i)\ne\delta$, and $\ell(w(i))\le m$ (else $w(i)$ would have probed and won $\obj{TS}[m]$ earlier), giving $m+1$ calls with $\ell\le m$ and contradicting counting. Thus \li{F7} is unreachable.
\end{itemize}

\emph{Clamping bound.}
Call a positive value $m$ taken by $\obj{MaxDone}$ \emph{stable}, and let $t_m$ be the first time $M(t)=m$.
For any call $\delta=(p,c)$ that executes \li{F4}, let $b=b(\delta)$ be the least stable value with $\delta\in A_b$ (which exists since $M\ge |S_\delta|$ after \li{F4} of $\delta$, so $\delta\in\items(S_\delta)\subseteq A_M$), and let $\gamma^*$ (by process $p^*$) be the call whose \li{F4} sets $\obj{MaxDone}$ to $b$ at $t_b$, so $S_{\gamma^*}=S^*_b$.
We show directly (without induction) that if $\delta$ reaches \li{F6}, then $\ell(\delta)\le b(\delta)$:
\begin{itemize}[itemsep=1pt,topsep=2pt]
\item If $S_\delta<S^*_b$ (pointwise), then $\ell(\delta)\le |S_\delta|<|S^*_b|=b$.
\item Otherwise, since scans are totally ordered pointwise, $S^*_b\le S_\delta$. Because $\gamma^*$ scanned $S^*_b$ after its own \li{F1}, $S^*_b[p^*]\ge 1$, hence $S_\delta[p^*]\ge 1$ and $p^*\in\operatorname{supp}(S_\delta)$. Before $t_b$, $\obj{MaxDone}$ held only values below $b$, none of whose sets contain $\delta$, so $\delta$ did not execute \li{F4} before $t_b$; therefore $p$'s $(c+1)$-st \li{F1} (if any) occurs after $t_b$, giving $S^*_b[p]=c$. By Done-coverage applied to $\gamma^*$, $\obj{Done}[p,c,p^*]$ holds a value at most $b$ from before $t_b$ onward. Because $\delta$'s \li{F5} follows its \li{F4} (hence follows $t_b$) and $p^*\in\operatorname{supp}(S_\delta)$, $\delta$ reads $\obj{Done}[p,c,p^*]$ at \li{F5} and obtains $\ell(\delta)\le b$.
\end{itemize}
Thus $\ell(\delta)\le b(\delta)\le m$ for every stable $m$ with $\delta\in A_m$.

\emph{Value bounds and linearizability.}
Given any finite atomic execution, extend it by running every pending operation solo to completion; this terminates by the local rank and termination above, and adds no invocations.
Let $H$ be the number of $\FAI$ calls.
By test-and-set uniqueness and $\val(\delta)<\ell(\delta)\le |S_\delta|\le H$, $\val$ is a bijection onto $\{0,\dots,H-1\}$.
Right after $\delta$'s \li{F4}, $\obj{MaxDone}$ holds a stable $m^*\ge |S_\delta|$ with $\delta\in A_{m^*}$, so $\val(\delta)<\ell(\delta)\le m^*\le M(\ret(\delta))$.
For $m=M(\inv(\delta))$, if $m\ge 1$ then every $\gamma\in A_m$ ($m$ calls) satisfies $\val(\gamma)<\ell(\gamma)\le m$ by the clamping bound, so $A_m$ claims $\{0,\dots,m-1\}$; since $S^*_m$ was scanned before $\inv(\delta)<\text{\li{F1} of }\delta$, we have $\delta\notin A_m$ and hence $\val(\delta)\ge m=M(\inv(\delta))$.
Every $\op{Read}$ returning $h$ reads $\obj{MaxDone}$ at \li{F8}, so $M(\inv)\le h\le M(\ret)$, and $h\le H$ because every value of $\obj{MaxDone}$ is the sum of a scan of $\obj{C}$.

Now assign each $\FAI$ returning $v$ the key $(2v+1,0)$ and each $\op{Read}$ returning $h$ the key $(2h,\inv)$ (ordered lexicographically), and sort all operations by key.
Since $\val$ is a bijection onto $\{0,\dots,H-1\}$ and every $\op{Read}$ value satisfies $h\le H$, every operation returns the number of $\FAI$ calls preceding it, so the order is legal.
Real-time order strictly increases keys: if $\FAI$ $v_1$ precedes $\FAI$ $v_2$, then $v_1<M(\ret_1)\le M(\inv_2)\le v_2$; if $\FAI$ $v$ precedes $\op{Read}$ $h$, then $v<M(\ret)\le h$, so $2v+1<2h$; if $\op{Read}$ $h$ precedes $\FAI$ $v$, then $h\le M(\ret)\le v$, so $2h<2v+1$; and if $\op{Read}$ $h_1$ precedes $\op{Read}$ $h_2$, then $h_1\le h_2$ with ties broken by invocation time.
Because the solo extension only appends responses to operations pending in the original execution and adds no invocations, it preserves real-time order; retaining these added responses (completing those pending operations) therefore yields a linearization of the original finite execution.
\end{proof}

\subsection{Proof of the unbounded-concurrency theorem}\label{app:uc-proof}

\begin{lemma}\label{lem:uc-objects}
Under unbounded concurrency, there are wait-free linearizable implementations from registers and binary two-process consensus objects of:
\begin{enumerate}[label=(\roman*)]
\item a snapshot from registers only (\cref{lem:uc-snap}(i));
\item a max register from registers only (\cref{lem:uc-snap}(ii));
\item a test-and-set bit (\cref{lem:uc-tas}, adapting the gated tournament of~\cite{AGTV1992,AWW1993});
\item a readable fetch-and-increment object (\cref{lem:uc-fi} composed with~(i)--(iii)).
\end{enumerate}
\end{lemma}

\begin{proof}
Parts~(i)--(iii) are \cref{lem:uc-snap,lem:uc-tas}.
For~(iv), instantiate the snapshot $\obj{C}$, max register $\obj{MaxDone}$, and test-and-set bits of \cref{alg:uc-fai} with~(i)--(iii) using disjoint base objects.
Linearizability follows from \cref{lem:uc-fi} and \cref{app:compose}, and wait-freedom follows from \cref{lem:uc-compose}(2) with $\Phi=\emptyset$ using the local rank of \cref{lem:uc-fi}.
Every two-process consensus object belongs to a single test-and-set bit of~(iii), hence is accessed by at most two processes in every execution.
\end{proof}

\begin{proof}[Proof of \cref{thm:uc}]
Instantiate $\mathcal{A}$ with \cref{lem:uc-objects}(i)--(iv) using disjoint base objects (using the readable fetch-and-increment of~(iv) for $\obj{Head}$, since $\mathcal{A}$ invokes only $\obj{Head}.\FAI=\op{F\&A}(1)$ and $\obj{Head}.\op{Read}=\op{F\&A}(0)$), keeping $\obj{ItemData}$, $\obj{PubSnap}$, and $\obj{Open}$ as base registers.

\emph{Linearizability and two-process consensus access.}
Every finite atomic execution of $\mathcal{A}$ is linearizable (\cref{cor:uc-safe}), so \cref{app:compose} gives linearizability of every finite execution of $\mathcal{A}'$.
Every two-process consensus object of $\mathcal{A}'$ belongs to exactly one test-and-set instance (either a $\obj{Claim}[e]$ bit or a $\obj{TS}[i]$ bit inside $\obj{Head}$), and the instances use disjoint base objects.
The projection of any execution of $\mathcal{A}'$ onto one instance is an execution of that instance, so \cref{lem:uc-tas} guarantees at most two distinct accessors per consensus object.

\emph{Wait-freedom.}
\Enq{} performs $5$ sub-object operations with no loops.
Let $\Phi$ consist of all finite traces of a \Deq{} violating any of three response-based bounds from \cref{lem:uc-local}:
\begin{enumerate}[label=($\Phi$\arabic*)]
\item at least $h_{\mathrm{first}}+2$ calls to $\obj{Head}.\FAI$, where $h_{\mathrm{first}}$ is the first response;
\item more than $h+1-M_1$ calls to $\obj{EnqCount}.\op{Update}$ after a $\obj{Head}.\FAI$ returning $h$ immediately followed by $\obj{MaxPub}.\op{ReadMax}$ returning $M_1\le h$, with no later $\obj{Head}.\FAI$ in between;
\item more than $3M$ reads of $\obj{PubSnap}$ or more than $M$ test-and-set operations after a $\obj{MaxPub}.\op{ReadMax}$ returning $M\ge h+1$ that follows the most recent $\obj{Head}.\FAI$ (returning $h$), with no $\obj{Head}.\FAI$ or $\obj{ItemData}$ read in between.
\end{enumerate}
By \cref{lem:uc-local}, no trace in any finite atomic execution belongs to $\Phi$ (since each call of $\Closed(r)$ for $r\ge 1$ reads $\obj{PubSnap}$ once and $3d-1<3M$).
Conversely, any \Deq{} receiving arbitrary type-correct responses with no trace prefix in $\Phi$ makes at most $h_{\mathrm{first}}+1$ attempts, at most $h+1-M_1$ padding calls per attempt, and at most $3M$ calls to $\Closed(r)$ ($r\ge 1$) per \OpenCut{} (while $\Closed(0)$ exits \li{O6} immediately), and probes finite sets $\items(B)\setminus\items(A)$; thus it returns in finitely many sub-object operations.
By \cref{lem:uc-compose}(2), $\mathcal{A}'$ is wait-free.

\emph{Operation counts.}
\Enq{} performs $5$ operations (write $\obj{ItemData}$, \op{Update} and \op{Scan} $\obj{EnqCount}$, write $\obj{PubSnap}$, \op{MaxWrite} $\obj{MaxPub}$).
For a \Deq{} $D$ in a finite atomic execution with total contention $k=k(D)$, \cref{lem:uc-local}(c) bounds the attempts by $k+1$.
Each attempt performs $5$ operations at \li{D3}, \li{D4}, \li{D5}, \li{D10} plus at most $2(3d-1)+d\le 7k-2$ operations in \OpenCut{} (\cref{lem:uc-local}(b) with $d\le k$), totaling at most $7k+3$.
Only the last attempt pads, adding at most $k-1$ dummies (\cref{lem:uc-local}(a)), each costing $5$ operations plus $1$ read of $\obj{MaxPub}$; a final iteration exiting at \li{D3} adds $2$.
In total, $D$ performs at most $(k+1)(7k+3)+6(k-1)+2=7k^2+16k-1=O(k^2)$ sub-object operations.
Applying \cref{app:compose} to the prefix ending at $D$'s last step introduces no additional participating processes, so the same bound transfers to $\mathcal{A}'$.
\end{proof}

\section{Formal verification}\label{app:formal}

All main results of this paper have been formally verified in Lean~4 (\texttt{v4.35.0}) with Mathlib \texttt{v4.35.0} (pinned to commit \texttt{56a00585}).
The trusted specification is small and self-contained: one frozen specification file (\texttt{Statement.lean}, $1{,}611$ lines, importing eight Mathlib modules) defines the model, sequential object specifications, nine theorems (one per result of the paper), and three short proved helper lemmas used inside the composition definitions and \texttt{plugSnap}.
The full package totals $132{,}507$ lines of Lean~4 across $678$ files.
The complete package (specification, proofs, comparator log, audit summary in \texttt{AUDIT.md}, and reproduction instructions in \texttt{HOWTO\_CHECK.md}) is provided in the ancillary files of the arXiv submission of this paper, as the archive \texttt{lean.zip}; \texttt{Statement.lean} and a short \texttt{README.txt} are also available there as individual files.

\paragraph{Verification process.}
The formalization passes five independent steps:
\begin{enumerate}[label=\textbf{\arabic*.},itemsep=1pt,topsep=2pt]
\item \emph{Minimal frozen specification.} One frozen file (\texttt{Statement.lean}, $1{,}611$ lines) defines the model, nine theorem statements, and three short composition helper lemmas over eight Mathlib modules.
\item \emph{Independent zero-\texttt{sorry} proofs.} The separate solution module (\texttt{Proof.lean}) proves all nine theorems without importing \texttt{Statement.lean}, using standard axioms only.
\item \emph{Multi-kernel comparator.} \texttt{lake comparator -{}-paranoid} checks syntactic kernel-term agreement with \texttt{Statement.lean}, enforces the axiom allowlist, and replays every proof term across six kernel checks.
\item \emph{Adversarial statement audit.} One audit file (\texttt{Audit.lean}, $231$ theorems) checks joint satisfiability of hypotheses, non-triviality of conclusions, and rejection of cheating implementations.
\item \emph{Independent statement audits.} \texttt{Statement.lean} was reviewed by three independent statement audits (adversarial, faithfulness against the paper, and model semantics) and a delta check, followed by three independent delta audits of its revision and a further delta check before freezing (summarized in \texttt{AUDIT.md}).
\end{enumerate}

\paragraph{Differences from the paper.}
\Cref{tab:lean} summarizes verification coverage for the main results.
Aside from the per-execution port-ownership convention in R7, none of the differences below weakens a result of the paper; each falls into one of two categories, with the reason stated per item.

\noindent\emph{(a) Lean proves what the paper states, or more.}
\begin{enumerate}[label=\textbf{R\arabic*.},itemsep=1pt,topsep=2pt,beginpenalty=10000]
\item \emph{\cref{thm:limits}(a).} Conjuncts~(1) and~(2) of \texttt{early\_ordering} give both directions of consensus number exactly~$3$: a $3$-process protocol from countably many objects (registers over countable value types and indexed queues in initial states of the protocol's choice; the protocol is constructed with an initially empty indexed queue), and the impossibility for every $k\ge 4$, for any number of registers over arbitrary value types and every choice of initial states.
\item \emph{Exact counts, test-and-set counts, bounded fetch-and-increment, and looser headline bounds.} All five rows of \cref{tab:counts} are comparator-checked symbol by symbol (\texttt{queue\_upper}~(1), \texttt{simple\_queue\_and\_fi}~(1) and~(3), and \texttt{afek\_rows}~(1)--(2)), stated as the existence of an algorithm with these counts for any snapshot (or with Afek et al.'s snapshot); that the witnesses are the paper's algorithms is shown by the proof modules. Lean also checks test-and-set counts: $\le n$ per $\FAI$ in \cref{lem:fai}; $\le 23n+24$ per optimal-queue \Deq{}; and $\le 2n^2$ per simple-queue \Deq{} (at most $n$ attempts, each with at most $n$ test-and-set operations in $\FAI$ and $n$ in \OpenCut{}; the paper does not state this count). The bounded fetch-and-increment object of \cref{thm:bfi} is stated on its own (\texttt{queue\_upper}~(5), for any snapshot): \op{Grow} and \op{ReadTail} take at most $n$ steps and no test-and-set operation, and \DecHead{} takes at most $4(\cU+\cS)+167n+86$ steps, at most $22n+24$ of them test-and-set operations (the totals of \cref{a:steps}; \DecHead{}'s register-step count $4(\cU+\cS)+145n+62$ is not stated on its own). \Cref{lem:reduction} (splitting one \Deq{} into \DecHead{} and at most $7n-1$ remaining steps, at most $n$ of them test-and-set, for an arbitrary bounded fetch-and-increment) is not a separate Lean statement: that the optimal queue is \cref{alg:linqueue} over this object, so that its remaining $n$ test-and-set operations are the $\obj{Claim}$ probes of \OpenCut{}, is shown by the proof modules only. Conjuncts~(2) of \texttt{queue\_upper} and \texttt{simple\_queue\_and\_fi}, and \texttt{common2} and \texttt{unbounded\_concurrency}, additionally state looser bounds (explicit, e.g.\ $20n$/$1000n$/$200n^2$, or with an existential constant $K$).
\item \emph{Protocol model for \cref{cor:common2}.} The hypothesis of \texttt{common2} is the definition of consensus number at least two from \cref{app:valency}: two processes solve wait-free binary consensus from registers and objects of the type initialized to states of the protocol's choice. Lean places no further restriction on the protocol: any number of objects, registers over arbitrary value types, and operations that return without taking a step are all allowed. The conclusion additionally guarantees that \Enq{} applies no $T$ object, and the constructed queue uses countably many objects and countable-value registers.
\item \emph{Single-writer variants.} Existentially in the outer algorithm, \texttt{queue\_upper}~(4) and \texttt{afek\_rows}~(3) give exactly the single-writer bounds stated in \cref{app:counts}: \Enq{} $\le \cU+\cS+n+2$ and optimal-queue \Deq{} $\le 4(\cU+\cS)+66n^2+150n+43$ ($2n^2+5n+3$ and $74n^2+166n+47$ with~\cite{AADGMS1993}). In addition, \texttt{simple\_queue\_and\_fi}~(4) proves a single-writer bound for the simple queue that the paper does not state ($(2n-1)(\cU+\cS)+6n^3+8n^2+n-2$, or $10n^3+14n^2-n-3$ with~\cite{AADGMS1993}). The single-writer variants keep the test-and-set counts of R2 ($\le 23n+24$ per optimal-queue \Deq{} in \texttt{queue\_upper}~(4), $\le 2n^2$ per simple-queue \Deq{} in \texttt{simple\_queue\_and\_fi}~(4)), since only registers are replaced.
\item \emph{Operation counts of the composed queue (\cref{thm:uc}).} \texttt{unbounded\_concurrency} states the counts $5$ and $O(k^2)$ twice: for the outer algorithm over atomic sub-objects, and for the composed queue from registers and consensus objects (\texttt{SubOpsBoundedByContention}). The second statement bounds, in every finite execution of the composed queue and for the latest operation of each process, the number of sub-object operations that the operation has started (those completed and the one in progress) by $5$ for \Enq{} and by $K\max(2,k)^2$ for \Deq{}, where $k$ is the number of processes that have taken a step in the execution and $K$ is an absolute constant. Because every prefix of an execution is an execution, $k$ may be taken to be the number of processes that take a step before the operation returns, as in \cref{thm:uc}.
\end{enumerate}

\noindent\emph{(b) Lean formalizes what the algorithm uses.}
\begin{enumerate}[label=\textbf{R\arabic*.},start=6,itemsep=1pt,topsep=2pt,beginpenalty=10000]
\item \emph{Readable fetch-and-increment instead of full fetch-and-add (\cref{thm:uc}).} The outer queue calls fetch-and-add only with arguments $0$ and $1$ ($\obj{Head}.\FAI$ and $\obj{Head}.\op{Read}$), and \texttt{unbounded\_concurrency} proves exactly that and requires linearizability only on those operations; full unbounded-concurrency fetch-and-add is not needed and not formalized.
\item \emph{Per-execution port owners (\cref{cor:common2}).} For caller-dependent two-process types (\texttt{common2}~(2), \texttt{PortsRespected}), two calls on one object instance use the same port if and only if they are made by the same process (each port is used by one process per execution and each process uses one port of each object, with owners allowed to vary across executions; this matches the role-input tournament, though weaker than static Herlihy ports). For caller-oblivious types (including test-and-set, swap, fetch-and-add, and stacks), \texttt{common2}~(1) needs no ports at all.
\item \emph{Role-input consensus objects with per-execution accessors (\cref{thm:uc}).} Lean's binary consensus objects decide the first proposal and return it to every caller. \texttt{unbounded\_concurrency} proves that in every execution each such object is applied by at most two processes, each at most once (\texttt{ConsTwoProcessOneShot}), and that the two calls carry different arguments (\texttt{ConsFixedRoles}). The argument is therefore the caller's role, $0$ or $1$, which is also its proposal, exactly as in \cref{lem:uc-tas}. As there, the process that plays a role is not fixed in advance and may differ between executions.
\item \emph{Sub-object implementations take a step first.} \cref{lem:compose} assumes that every completed sub-object operation takes at least one step. Lean asks slightly more of an implementation that replaces a sub-object: every operation, started from any local state, begins with a base step (\texttt{Impl.FirstCall}). This is a hypothesis on the snapshot in the snapshot-generic statements (\texttt{PlugsWith}) and is proved for the sub-object implementations of \texttt{unbounded\_concurrency} and for the snapshot of \texttt{snapshot\_afek}. Nothing else is assumed to take a step: the lower bounds (\texttt{queue\_lower}, \texttt{early\_ordering}, \texttt{space\_lower\_bound}) and the hypothesis of \texttt{common2} range over all implementations, including those with operations that return without a step.
\end{enumerate}

\paragraph{What the comparator does not check.}
The cited snapshot constructions~\cite{ICMT1994,GMT2001} are not verified; where a concrete snapshot is needed, Lean uses its own (\texttt{queue\_upper}~(1), (4), (5) and \texttt{simple\_queue\_and\_fi}~(1), (3), (4) are generic in the snapshot).
The main simulation proofs work with versions of the algorithms that carry artificial step caps; the proof modules also state the paper's algorithms without these caps. That none of the nine uncapped algorithms (readable fetch-and-increment, simple queue, optimal queue, jumpable counter, bounded fetch-and-increment, Lean's linear-time snapshot, unbounded-concurrency queue, and the two single-writer copies) ever fails an assertion, together with the uncapped queue assemblies and the uncapped form of \cref{thm:uc}, is proved in the modules collected by \texttt{Internal.lean} (part of the default \texttt{lake build}) but not comparator-checked.

\begin{table}[!tb]
\centering
\footnotesize
\begin{tabular}{@{}>{\raggedright\arraybackslash}p{0.20\linewidth}>{\raggedright\arraybackslash}p{0.46\linewidth}>{\raggedright\arraybackslash}p{0.28\linewidth}@{}}
\toprule
\textbf{Result} & \textbf{Verified in Lean} & \textbf{Not verified in Lean} \\
\midrule
\cref{thm:main} (upper bound \& \cref{tab:counts}) &
\texttt{queue\_upper}: (1) exact \cref{tab:counts} for any snapshot ($\le 23n+24$ TAS); (2) $20n$/$1000n$; (3) \Deq{} index; (4) single-writer ($\le 23n+24$ TAS); (5) bounded F\&I of \cref{thm:bfi} (\DecHead{} $\le 22n+24$ TAS). \texttt{afek\_rows}~(1), (3) (Afek et al.\ rows); \texttt{snapshot\_afek}. &
Cited \cite{ICMT1994} snapshot ((1), (4), (5) are generic); assertion-freedom of the uncapped algorithms (\texttt{Internal.lean}); \cref{lem:reduction} as a statement and \DecHead{} register-step split (R2). \\[2pt]
\cref{thm:main} (lower bound) / \cref{prop:optimal} &
\texttt{queue\_lower} ($n-1$ distinct historyless objects). &
--- \\[2pt]
\cref{cor:common2} (incl.\ fetch-and-add, swap, stacks) &
\texttt{common2}: (1) caller-oblivious; (2) ports; (3)--(5) fetch-and-add, swap, stacks ($20n$/$1000n$). &
Static port ownership (R7). \\[2pt]
\cref{thm:uc} (unbounded) &
\texttt{unbounded\_concurrency} ($5$ / $O(k^2)$ sub-object operations, for the outer algorithm and for the queue composed over registers and binary one-shot $2$-consensus with roles). &
Cited \cite{GMT2001} snapshot; full $\op{F\&A}$ (R6); assertion-freedom of the uncapped algorithms (\texttt{Internal.lean}). \\[2pt]
\cref{thm:simple}, \cref{lem:fai} \& \cref{tab:counts} &
\texttt{simple\_queue\_and\_fi}: (1) exact \cref{tab:counts} ($\le 2n^2$ TAS); (2) $20n$/$200n^2$; (3) readable F\&I ($\le n$ TAS); (4) single-writer ($\le 2n^2$ TAS). \texttt{afek\_rows}~(2) (Afek et al.\ row). &
Cited \cite{ICMT1994} snapshot ((1), (3), (4) are generic); assertion-freedom of the uncapped algorithms (\texttt{Internal.lean}). \\[2pt]
\cref{thm:limits} (limits) &
\texttt{early\_ordering}: (a) $3$-process protocol and $k\ge 4$ impossibility; (b) no eventual fixing and \cref{cor:sl}. &
--- \\[2pt]
\cref{prop:space} (space) &
\texttt{space\_lower\_bound} (queues, stacks, bags; reachable-state once-changing objects). &
--- \\
\bottomrule
\end{tabular}
\caption{Verification coverage of the main results in Lean~4 (\texttt{v4.35.0}); all $9$ theorems in one frozen specification file (\texttt{Statement.lean}) pass \texttt{lake comparator -{}-paranoid}.}
\label{tab:lean}
\end{table}

\begin{samepage}
\paragraph{Verbatim Lean statements for \cref{thm:main}.}
The frozen specification file \texttt{Statement.lean} ($1{,}611$ lines) is included in full in the ancillary files (individually and in \texttt{lean.zip}).
Below are conjunct~(2) of \texttt{queue\_upper} (lines $1420$ and $1425$--$1426$; the other four conjuncts state the snapshot-generic \cref{tab:counts} bound via \texttt{PlugsWith} with the test-and-set count, \Deq{} index return, the single-writer bound, and the bounded fetch-and-increment object) and \texttt{queue\_lower} verbatim (lines $1442$--$1449$; docstrings and \texttt{set\_option} lines omitted; the \texttt{sorry} marks the frozen statement stubs, while the proofs are in \texttt{Proof.lean}, checked by the comparator):

\begin{center}
\begin{minipage}{0.96\linewidth}
\raggedright\ttfamily\scriptsize
\noindent theorem queue\_upper (hn : 2 $\le$ n) :\\
\hspace*{1.6em}\dots\ $\land$\\
\hspace*{1.6em}($\exists$ ($\iota$ : Type) (\_ : Countable $\iota$) (P : $\iota$ $\to$ Prim) (I : Impl (queueSpec n) (PrimBase n P)),\\
\hspace*{2.4em}I.IsLinearizable $\land$ I.StepBoundedBy (queueBound (20 * n) (1000 * n)) $\land$ EnqNoTAS P I) $\land$\\
\hspace*{1.6em}\dots\ := by\\
\hspace*{0.8em}sorry\\[5pt]
\noindent theorem queue\_lower (hn : 2 $\le$ n) \{$\iota$ : Type\} (C : $\iota$ $\to$ ObjSpec n)\\
\hspace*{1.6em}(hC : $\forall$ i, (C i).Historyless) (I : Impl (queueSpec n) (ObjSpec.pi C))\\
\hspace*{1.6em}(hlin : I.IsLinearizable) (hsolo : I.SoloTerminating) :\\
\hspace*{1.6em}$\exists$ es c, I.Exec es c $\land$ $\exists$ (p : Fin n) (pre suf : List (Event (queueSpec n) (ObjSpec.pi C))),\\
\hspace*{2.4em}es = pre ++ [Event.inv p QOp.deq] ++ suf $\land$ ($\forall$ o', Event.inv p o' $\notin$ suf) $\land$\\
\hspace*{2.4em}$\exists$ objs : List $\iota$, objs.Nodup $\land$ n - 1 $\le$ objs.length $\land$\\
\hspace*{3.2em}$\forall$ i $\in$ objs, $\exists$ bo br, Event.call p ($\langle$i, bo$\rangle$ : (ObjSpec.pi C).Op) br $\in$ suf := by\\
\hspace*{0.8em}sorry
\end{minipage}
\end{center}
\end{samepage}

\end{document}